\documentclass[%
 reprint,
nofootinbib,
 amsmath,amssymb,
 aps,
]{revtex4-2}

\usepackage{graphicx}%
\usepackage{dcolumn}%
\usepackage{bm}%
\usepackage{xcolor}
\usepackage{caption}
\usepackage{subcaption}
\usepackage{amsmath}
\usepackage{amsthm}
\usepackage{enumerate}
\usepackage{mathtools}
\usepackage{booktabs}
\usepackage{siunitx}
\usepackage{tikz}
\usepackage{float}
\usepackage{adjustbox}
\usepackage{xurl}
\usepackage[hidelinks]{hyperref}
\usepackage{cleveref}
\crefname{figure}{Fig.}{Figs.}\Crefname{figure}{Figure}{Figures}
\crefname{subfigure}{Fig.}{Figs.}\Crefname{subfigure}{Figure}{Figures}
\crefname{table}{Table}{Tables}\Crefname{table}{Table}{Tables}
\crefname{section}{Sec.}{Secs.}\Crefname{section}{Section}{Sections}
\crefname{subsection}{Sec.}{Secs.}\Crefname{subsection}{Section}{Sections}
\crefname{subsubsection}{Sec.}{Secs.}\Crefname{subsubsection}{Section}{Sections}
\crefname{appendix}{Appendix}{Appendices}\Crefname{appendix}{Appendix}{Appendices}
\crefname{equation}{Eq.}{Eqs.}\Crefname{equation}{Equation}{Equations}
\creflabelformat{equation}{#2(#1)#3}
\crefrangelabelformat{equation}{#3(#1)#4--#5(#2)#6}
\crefname{algorithm}{Alg.}{Algs.}\Crefname{algorithm}{Algorithm}{Algorithms}
\crefname{theorem}{Theorem}{Theorems}\Crefname{theorem}{Theorem}{Theorems}
\crefname{lemma}{Lemma}{Lemmas}\Crefname{lemma}{Lemma}{Lemmas}
\crefname{defn}{Definition}{Definitions}\Crefname{defn}{Definition}{Definitions}
\crefname{enumi}{step}{steps}\Crefname{enumi}{Step}{Steps}

\renewcommand{\thesubfigure}{(\alph{subfigure})}
\usepackage[font=small, justification=raggedright, 
singlelinecheck=false]{caption}
\makeatletter
\let\newfloat\newfloat@ltx
\makeatother
\usepackage{algorithm}
\makeatletter
\renewcommand{\fnum@algorithm}{\fname@algorithm~\thealgorithm}
\makeatother
\usepackage{algpseudocode}
\usepackage{pifont}
\newtheorem{defn}{Definition}[section] 
\newtheorem{lemma}{Lemma}[section]

\newtheorem{theorem}{Theorem}[section]

\usetikzlibrary{quantikz2}
\tikzset{
  nl/.style={xshift=-2pt},   %
  nr/.style={xshift=2pt}     %
}
\tikzset{commutative diagrams/cmpct/.style={row sep={0.6cm,between origins}, column sep=0.35cm}}

\graphicspath{{Figures/Diagrams/}}

\begin{document}

\title{Universal logic with the toric code}

\author{Kiran Amin}
\altaffiliation[]{These authors contributed equally.}
\affiliation{Riverlane, Cambridge, UK}
\author{Andrew Patterson}
\altaffiliation[]{These authors contributed equally.}
\affiliation{Riverlane, Cambridge, UK}
\author{Ophelia Crawford}
\affiliation{Riverlane, Cambridge, UK}
\author{Annie Ray}
\affiliation{Riverlane, Cambridge, UK}
\author{Daniel Sabsovich}
\affiliation{Riverlane, Cambridge, UK}

\date{\today}%

\begin{abstract}
In this work, we introduce a novel technique we call \emph{cylindrisation} to decouple the two logical qubits of the toric code during syndrome extraction, and present a unified framework for addressable logic with the toric code.
We report numerical simulations of our addressable transversal Clifford operations under $p=0.1\%$ circuit-level, uniform depolarising noise and find that they consistently outperform the corresponding logical operations on the rotated planar code, while being competitive with existing methods for addressable logic in the toric code.
Moreover, for a fixed target logical error probability at $p=0.1\%$, we find that the toric code is $1.3$--$5\times$ more qubit efficient than the rotated planar code for logic and memory.
We also introduce novel techniques for magic state cultivation in the toric code that outperform previous methods for cultivation in the planar code. 
In particular, we achieve a logical error probability of $\num{5.9e-7}$ per $\ket{T}$ state at an expected volume cost of $\num{1.6e3}$ qubit-rounds for $p=0.1\%$.
Combined with the known transversal global Clifford operations of the toric code, this allows fast and parallel teleportation of \textsc{T} gates into the toric code, including an addressable \textsc{S} correction as necessary.
We use our novel framework for addressable logic to present a universal gate set for the toric code enabling flexible, low-depth compilation that exploits the parallelisability as well as addressability of the toric code.
\end{abstract}

\maketitle

\section{\label{sec:Intro}Introduction}
Quantum error correction (QEC) is necessary to develop and operate large-scale fault-tolerant quantum computers (FTQC) for useful applications. 
An investigation of physical quantum systems that are inherently fault-tolerant 
led to the development of the field of topological quantum computation~\cite{Kitaev2003}.
The toric code was born of this approach to fault tolerance. 
As the name suggests, it was first conceived as a system of qubits on a Euclidean lattice embedded on the surface of a torus.
To simplify the implementation of the toric code on 2D planar hardware, the code was adapted for a 2D planar lattice with boundaries~\cite{Bravyi1998,Freedman2001}
and is now popularised as the \emph{planar surface code}.
The original proposal for the planar surface code as a quantum memory~\cite{dennis2002topological} presented a strategy for decoding its spacetime volume, along with arguments that established a threshold for the family of surface codes.
It also discussed methods to implement logical Clifford operations.
This was then augmented with magic state distillation~\cite{Bravyi2005},
to endow the planar surface code with a universal gate set for computation. 
Since then, several variants 
of the planar surface code have been proposed~\cite{Fowler2012,BombinMartinDelgado2007,BonillaAtaides2021} and experimentally demonstrated~\cite{Acharya2023a,GoogleQuantumAI2025},
of which the rotated planar code (RPC) is most popular due to its qubit efficiency~\cite{orourke2025compare}. 
The variants of the planar surface code and the fault-tolerant circuits required to encode logical information, extract syndrome information and to perform logical computation with them have been investigated in great detail~\cite{Fowler2012,Horsman2012a,Litinski2019,McEwen2023}.
\begin{figure}[h]
    \centering
    \includegraphics[width=\linewidth]{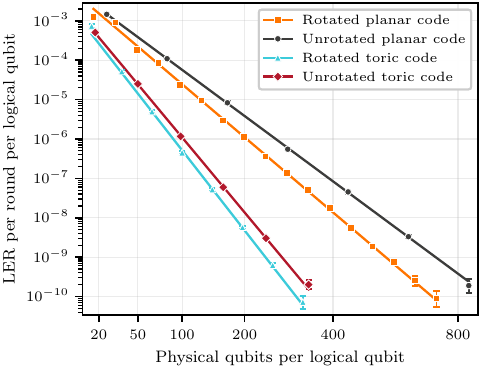}
    \caption{Qubit footprint of the planar and toric codes at physical error rate $p = 10^{-3}$ under a uniform depolarising noise model, decoded with PyMatching~\cite{Higgott2022d}.    }
    \label{plot: memory toric vs planar}
\end{figure}

\begin{figure*}[hbtp]
    \centering
    \includegraphics[width=\linewidth]{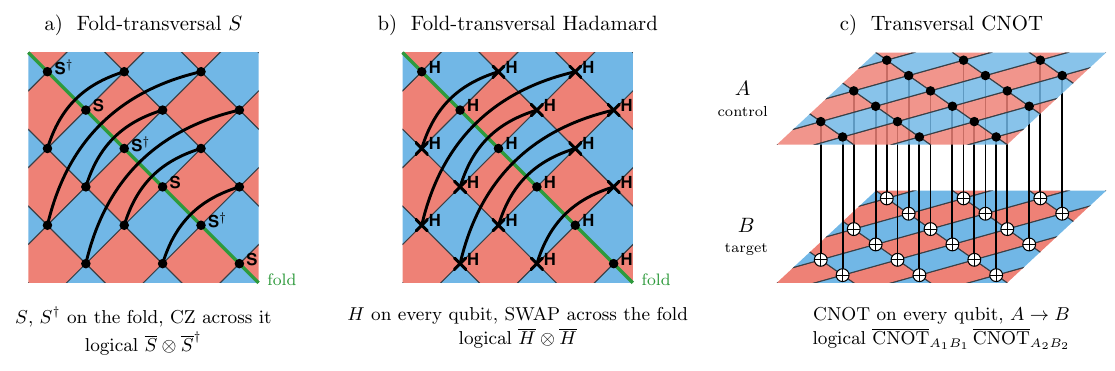}
    \caption{Transversal logical operations of the unrotated toric code. X- and Z-type stabilisers are denoted by red and blue faces respectively, acting on the qubits on their vertices.}
    \label{fig: transversal cliff ops}
\end{figure*}

The rise of modalities with movable qubits (such as neutral atoms~\cite{Bluvstein2023}, trapped ions~\cite{Pino2021,Malinowski2023}, and spin qubits~\cite{Langrock2023}) has removed the constraint of 2D planar architectures with local connectivity imposed by fixed-qubit hardware.
This permits us to reconsider the toric code~\cite{computing2026quantumerrorcorrectiontoric}, which encodes two logical qubits, originally proposed by Kitaev as a candidate for FTQC architecture. 
We compare the rotated, $[[d^2, 2, d]]$, and the unrotated, $[[2d^2, 2, d]]$, toric codes with the respective planar codes, $[[d^2, 1, d]]$ and $[[2d^2-2d+1, 1, d]]$.
From circuit-level numerical simulations (\cref{plot: memory toric vs planar}), we find that, for a given target logical error rate per logical qubit at a physical error rate of $p = 10^{-3}$, the toric codes require only about $40\%$ of the total physical qubits of their planar counterparts, and the unrotated toric code, on which our logic is built, requires about half as many as the RPC (see~\cref{app: Entropic arguments} for detailed entropic arguments that supplement this result).
Since excitations in the toric code appear in pairs, the code can be decoded by minimum-weight perfect matching~\cite{Edmonds1965,dennis2002topological,Higgott2022d}, leaving the decoding problem largely unchanged compared to the planar counterparts.
These two promising features motivate an investigation of the logical operations possible with the toric code.

\begin{figure*}[hbtp]
    \centering
    \includegraphics[width=\linewidth]{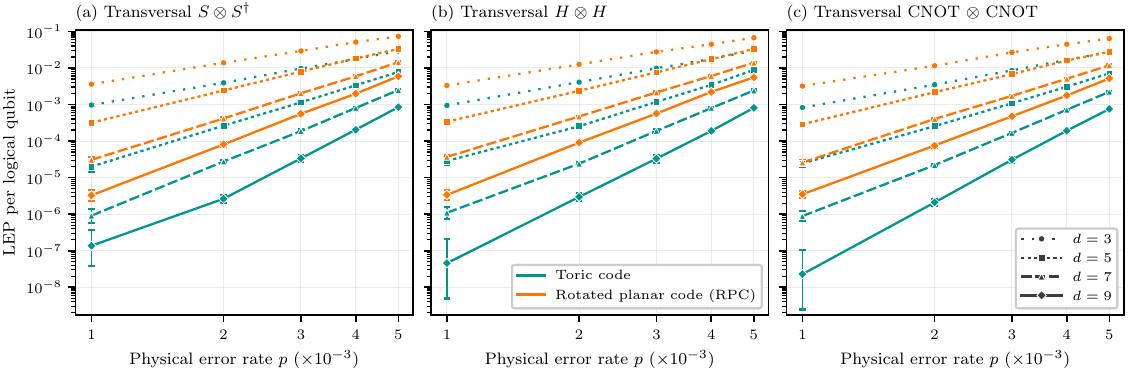}
    \caption{Logical error probability (LEP) per logical qubit versus physical error rate $p$ for the transversal logical operations of the toric code (\cref{fig: transversal cliff ops}): (a) $\textsc{S} \otimes \textsc{S}^\dagger$, (b) $\textsc{H} \otimes \textsc{H}$ and (c) $\textsc{Cnot}\otimes\textsc{Cnot}$. Each is compared with the same logical operation on an equal number of RPC patches: single-qubit gates on two patches in (a, b) and two transversal \textsc{Cnot}s on four patches in (c), with LEPs combined from independent patch simulations. All circuits have three noisy rounds and are decoded with a belief-propagation decoder (see \cref{app: Simulation details}). Legends in (b) and (c) apply to all panels; error bars show 95\% confidence intervals.}
    \label{fig: transLogToric}
\end{figure*}

The transversal logical Clifford gates---$\textsc{H} \otimes \textsc{H}, \textsc{S} \otimes \textsc{S}^{\dagger}, \textsc{Cnot}$---of the unrotated toric code are well known~\cite{breuckmann2024fold} (see \cref{fig: transversal cliff ops}, \cref{fig: transLogToric}).
The most non-trivial aspect of logic with the toric code, as with any code encoding multiple logical qubits, is addressing the encoded logical qubits separately. 
While previous works~\cite{sahay2026faulttolerant, Sahay2026, Holmes2026, Lavasani2019, breuckmann2017hyperbolic} have proposed methods to perform various addressable Clifford operations on the toric code, in this paper, we introduce a new technique we call \emph{cylindrisation} for decoupling the two logical qubits in the unrotated toric code, allowing us to present a unified framework for addressable logic.
We present novel circuits to demonstrate the full suite of distance-preserving addressable intra-code as well as inter-code Clifford logic, including \textsc{S}, $\sqrt{\textsc{X}}$, \textsc{H}, \textsc{Cnot}, \textsc{CZ}, and \textsc{Swap} on the unrotated toric code.
The decoupling of logical qubits via cylindrisation offers flexibility in logical compilation.
Typically, we might expect such a decoupling operation to reduce the distance of the code. 
However, we retain the original distance of the code by performing the decoupling of the logical qubits in the middle of the syndrome extraction cycle (in the mid-cycle~\cite{McEwen2023} state) of the unrotated toric code, where the logical information of the original code is encoded in a rotated toric code of double the distance.

We report numerical simulations of our addressable Clifford operations under circuit-level (uniform depolarising) noise and find that they consistently outperform the corresponding logical operations on the RPC.
Additionally, we find that our methods are competitive with prior strategies for addressable Clifford gates in the toric code.
We also introduce new methods for cultivating~\cite{gidney2024magicstatecultivationgrowing} magic states in the toric code, which involve preparing magic states in two RPC patches and then escaping into the toric code in parallel.
In particular, we propose two novel strategies for escaping into the toric code---the direct escape into the unrotated toric code and the cylindrised escape into the rotated toric code. 
We find that, at a physical error rate of $p = 10^{-3}$, our unrotated toric code cultivation outperforms fold-transversal cultivation~\cite{Sahay2026b} on the RPC, achieving a logical error probability per $\ket{T}$ state of $\num{5.9e-7}$ at an expected volume cost of $\num{1.6e3}$ qubit-rounds.

The remainder of this paper is organised as follows.
In \cref{sec:Cylinderise}, we present our novel cylindrisation technique for decoupling the logical qubits of the unrotated toric code. 
This technique is the crux of addressable logic in the unrotated toric code.
In \cref{sec:Cliff}, we detail the addressable Clifford logical operations made possible by cylindrisation, while in \cref{sec:nonCliff} we present novel strategies for magic state cultivation followed by escape into the toric code.
In \cref{sec:intraPar} we discuss an architecture based on the toric code, detailing the advantages of addressability when parallelising the operations on the two logical qubits of the toric code. 
We conclude in \cref{sec:conclusion} with a summary of our findings, and discuss possible future work, particularly the possibility of using graph-based approaches for decoding~\cite{Turner2026} the addressable logical operations implemented via cylindrisation. 

\section{\label{sec:Cylinderise}Decoupling the logical qubits of the toric code}
In this section, we demonstrate how to separate the two logical qubits of the toric code into disjoint cylindrical codes~\cite{GuernutVuillot2024} via a process we call \emph{cylindrisation}. We then show that each cylindrical code can be further mapped to an RPC, a process we call \emph{planarisation}. Both maps are implementable as a single layer of physical \textsc{Cnot} gates and, when performed in the middle of the toric code syndrome extraction, are distance-preserving. Together, they allow us to construct addressable logic on the unrotated toric code via logic on or between rotated cylindrical or planar codes.
\begin{figure*}
    \centering
    \includegraphics[width=0.75\linewidth]{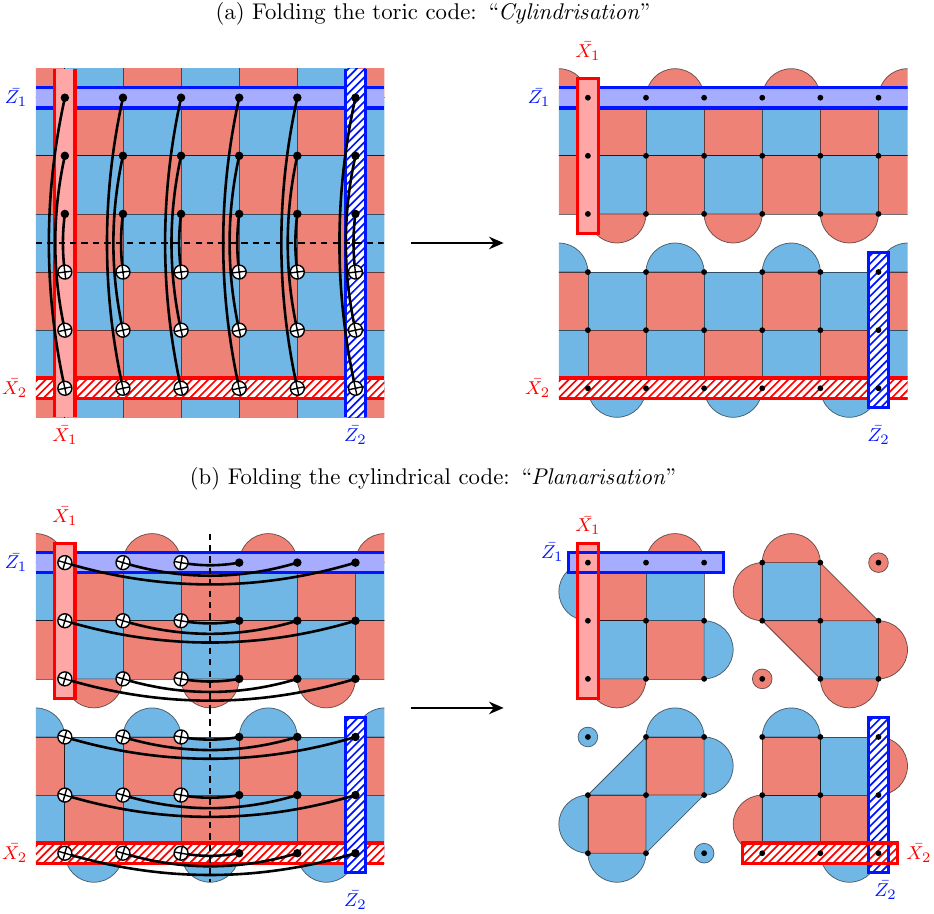}
    \caption{Cylindrisation and planarisation of a $d = 6$ rotated toric code as a single-layer \textsc{Cnot} map, and the resulting stabiliser groups. 
    The fold line is displayed as a dashed line. Logical operators are outlined in red (X) and blue (Z); solid tints are used for the first logical qubit and diagonal hatches for the second. (a) The fold-transversal \textsc{Cnot} map for the cylindrisation process and the resulting stabiliser group comprising two cylindrical codes of opposite boundary type. Logical representatives for each qubit can be found such that their support is contained in one cylindrical patch. (b) Fold-transversal \textsc{Cnot} maps for the planarisation of X-type and Z-type cylindrical codes resulting in one planar code patch and one stability code patch per cylinder. The boundary type of each stability patch matches the boundary type of the cylinder from which it originated.}
    \label{fig:cylindrisation}
\end{figure*}

The cylindrisation of a rotated toric code is shown in \cref{fig:cylindrisation}. 
We view the torus as a square with opposite edges identified.
A fold line parallel to the square edges partitions the torus into two halves, which we refer to as cylinders.  
Physical \textsc{Cnot} gates are applied between qubits that are reflections of each other across the fold\footnote{We remark that this fold is different from the notion of fold used in the fold-transversal operations in \cref{fig: transversal cliff ops}.}, with controls contained in one half and targets in the other. The fold line bisects stabilisers and the reflection maps each stabiliser to one of the same type.
Away from a fold line, the \textsc{Cnot} gates map each X stabiliser in the control cylinder to the product of itself with its mirror image, and preserve those in the target cylinder. Thus, the original stabilisers in the bulk remain in the new stabiliser group. Swapping the role of control and target sides gives a similar argument for the mapping of Z stabilisers. In contrast, stabilisers bisected by a fold line are reduced by the \textsc{Cnot}s to a weight-two stabiliser supported in one half only: X stabilisers end up in the control half and Z stabilisers in the target half. Thus, the rotated toric code is split into two disjoint cylindrical codes, each containing one logical qubit, as shown in \cref{fig:cylindrisation}, which have periodic boundary conditions along one axis, and weight-two boundaries along the other. We say a cylinder is of X-type if its non-periodic boundary consists of weight-two X-type stabilisers, and we similarly define a Z-type cylinder. Note that cylindrisation of a single toric code block always yields one X-type cylinder and one Z-type cylinder.

Cylindrisation is not distance-preserving on the rotated toric code. Logical representatives perpendicular to the fold line, such as $\bar{X}_1$ or $\bar{Z}_2$ in \cref{fig:cylindrisation}, consist entirely of pairs of qubits that are reflections of each other. Hence, the \textsc{Cnot} gates halve the weight of these logical operators. However, the full protocol remains distance-preserving using the fact that the mid-cycle code of a $d\times d$  toric code is a $2d\times 2d$ rotated toric code~\cite{McEwen2023}. Thus, we can perform logic on the toric code via cylindrisation as follows:
\begin{enumerate}
    \item Perform two \textsc{Cnot} layers of syndrome extraction on the $d\times d$ toric code to give the mid-cycle code, a rotated toric code of size $2d \times 2d$;
    \item Apply \textsc{Cnot} gates as shown in \cref{fig:cylindrisation} to give two cylindrical codes of size $2d \times d$; \label{step:cnot}
    \item Perform individually addressed logical gate(s) on the two cylindrical codes (see \cref{sec:Cliff} for the details of the possible gates);
    \item Apply the same layer of \textsc{Cnot} gates as in step~\ref{step:cnot} to return to the rotated toric code;
    \item Finish the round of syndrome extraction to return to the toric code and obtain a set of stabiliser measurements.
\end{enumerate}

The fold line can be chosen to be along either of the non-trivial cycles of the torus. This choice determines the boundary type of the cylinders into which each logical qubit is mapped; we use this flexibility during the compilation of some of the logical protocols discussed in \cref{sec:Cliff}.

By executing cylindrisation in parallel on two toric code blocks, we can perform two-qubit logical gates between any pair of logical qubits across the patches. Therefore, the problem of constructing addressable logic on the toric code reduces to determining all logical operations on, and between, cylindrical codes. For two-qubit gates, this may require a separate protocol for each of the four boundary type combinations.

Each cylindrical code can be folded further, using a similar \textsc{Cnot} layer to that used in cylindrisation, as shown in \cref{fig:cylindrisation}. This planarisation maps a $2d\times d$ cylindrical code to a $d\times d$ RPC and a $d\times d$ stability patch~\cite{Gidney2022e}. All the logical information is mapped into the RPC. Logical representatives perpendicular to the fold are halved in weight from $2d$ to $d$, but, like cylindrisation, this preserves the distance of the original toric code. Consequently, any logical gate on the RPC can be applied to a cylindrical code by planarising, applying the gate, and reapplying the same \textsc{Cnot} layer. However, as planarisation adds additional two-qubit gates, it is preferable to perform logic directly on cylindrical codes where possible.

To summarise, the combination of cylindrisation and planarisation allows us to promote any logic on the RPC, which is inherently addressable, to cylindrical codes and further to distance-preserving addressable logic on the toric code. The main ingredient of our construction is the fact that X and Z operators flow in different directions across \textsc{Cnot} gates. This allows us to add boundaries of a single Pauli type to the periodic cycles of the torus. It remains an open question whether similar maps that separate the logical qubits into disjoint blocks with favourable logical properties exist for other codes.

\section{\label{sec:Cliff}Toric code logic: Clifford logic}

In this section, we present a complete set of addressable logical Clifford gates for the toric code, each implementable within a single syndrome extraction round, and demonstrate that these gates outperform their counterparts on the RPC. We build upon the cylindrisation procedure of \cref{sec:Cylinderise} by constructing logical \textsc{S}, $\sqrt{\textsc{X}}$, and \textsc{H} gates on cylindrical codes and \textsc{Cnot}, \textsc{CZ} and \textsc{Swap} gates between cylinders. These gates are promoted via cylindrisation to addressable gates on and between toric code blocks, and then optimised to reduce entangling gate count and the number of gate layers. Additionally, we illustrate the flexibility of our procedures for efficiently compiling arbitrary logical Clifford circuits on all logical qubits of multiple toric code blocks; this is further discussed in \cref{app: logical two qubit circuits}. Every protocol has been verified to be distance-preserving up to distance $9$, over a three-round simulation circuit, using an ILP solver. Finally, we simulate a selection of our protocols and find that, in every case, the toric code significantly outperforms equivalently sized transversal logic protocols on the RPCs, and is competitive with other known toric code protocols~\cite{breuckmann2017hyperbolic,Lavasani2019,sahay2026faulttolerant, Sahay2026, Holmes2026}. We decode our circuits with a belief-propagation decoder based on ambiguity clustering~\cite{10821172} and use a circuit-level, uniform depolarising noise model, which assumes shuttling noise is negligible (see \cref{app: Simulation details}).

\subsection{\label{sec:SGate}An addressable S gate}
\begin{figure}[H]
    \centering
    \includegraphics[width=0.7\linewidth]{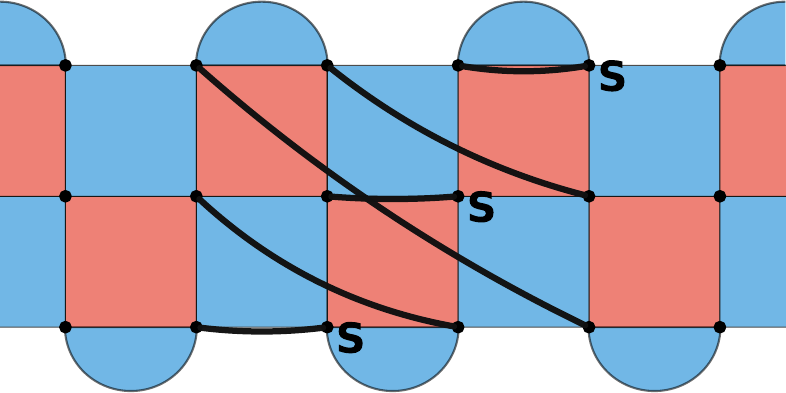}
    \caption{A logical \textsc{S} gate on a cylindrical code block; note that it can only be applied to a Z-type cylindrical code. This has a staircase-like fold structure of physical \textsc{CZ} and \textsc{S} gates.
    }
    \label{fig: S gate on cylinder}
\end{figure}

An \textsc{S} gate on a Z-type cylindrical code can be implemented via a fold-transversal gate on a subset of its physical qubits; see \cref{fig: S gate on cylinder}. This is similar to the \textsc{S} gate on the RPC, illustrated in Ref.~\cite{Ismail2026}, which exhibits the same staircase-like fold structure. A $\sqrt{\textsc{X}}$ gate can be performed in an analogous manner, on an X-type cylindrical code by replacing the \textsc{CZ} and \textsc{S} gates with XCX and $\sqrt{\textsc{X}}$ gates, respectively.

\begin{figure}
    \centering
    \begin{subfigure}[t]{0.42\linewidth}
        \centering
        \includegraphics[width=\linewidth]{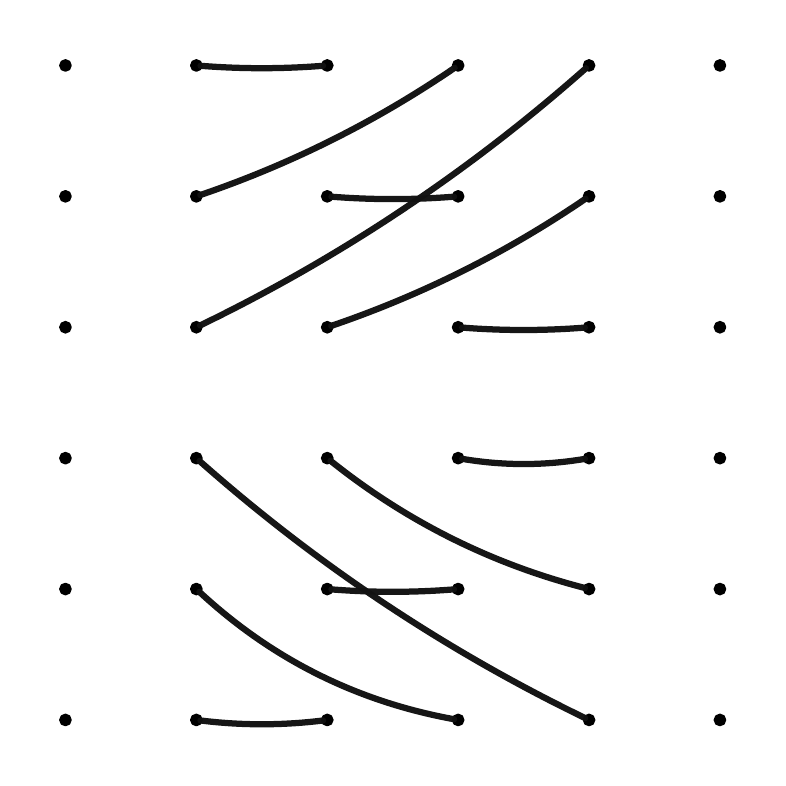}
        \caption{Layer 1}
        \label{fig:sub1}
    \end{subfigure}
    \hspace{0.01\linewidth} %
    \begin{subfigure}[t]{0.42\linewidth}
        \centering
        \includegraphics[width=\linewidth]{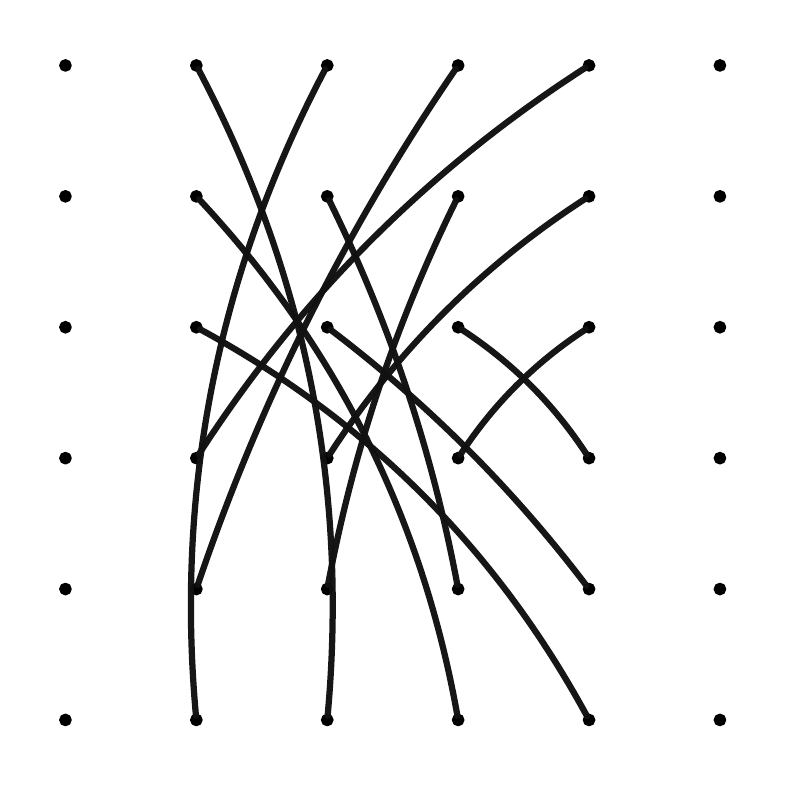}
        \caption{Layer 2}
        \label{fig:sub2}
    \end{subfigure}
    \hspace{0.01\linewidth} %
    \begin{subfigure}[t]{0.42\linewidth}
        \centering
        \includegraphics[width=\linewidth]{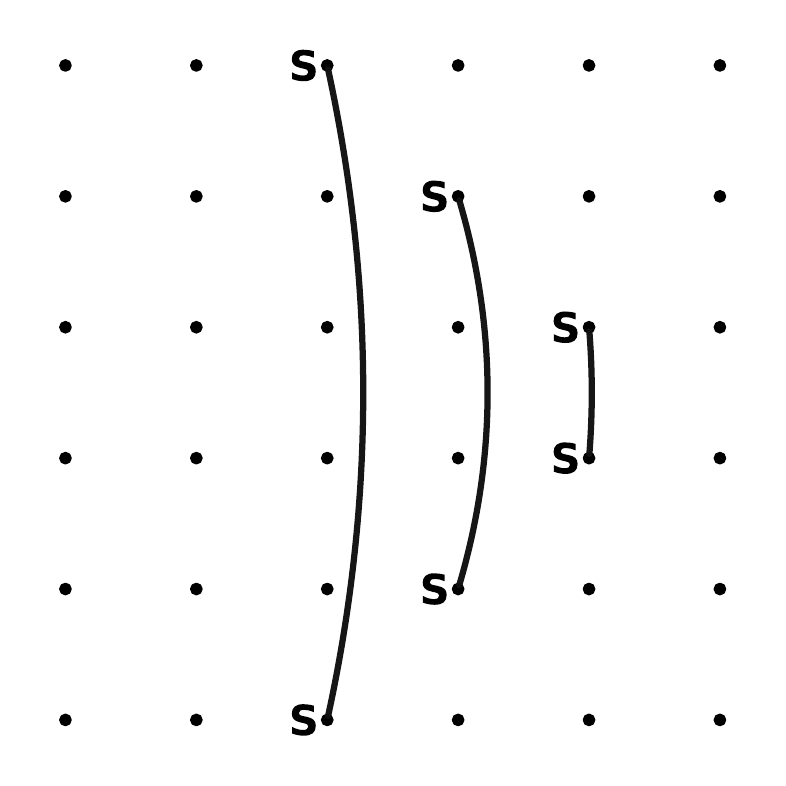}
        \caption{Layers 3 and 4}
        \label{fig:sub3}
    \end{subfigure}
    \caption{The optimised gate layers to implement an addressable \textsc{S} gate in the mid-cycle of a $d = 3$ toric code.}
    \label{fig: S gate optimised}
\end{figure}
This procedure reduces the distance by one in the periodic direction, due to the physical \textsc{CZ} gates along the staircase fold, but preserves it in the non-periodic direction. Since the periodic direction has distance $2d$, this distance reduction is not relevant. 

To perform an \textsc{S} gate on an X-type cylinder, we cannot apply the same procedure. With a combination of physical \textsc{CZ} and \textsc{S} gates, a weight-two boundary X stabiliser would be mapped to the product of itself with a weight-two Z stabiliser, which would be outside the initial stabiliser group. Instead, a possible procedure would be to fold the cylinder to a $d \times d$ RPC patch and a stability patch, as in \cref{fig:cylindrisation}. However, the RPC \textsc{S} gate is similarly distance-reducing. Therefore, we must ensure that we map our desired logical qubit into a Z-type cylinder.

So far, including cylindrisation, we have a four-layer gate sequence to apply in the toric code's mid-cycle composed of physical \textsc{Cnot}, \textsc{CZ}, \textsc{S} and \textsc{Cnot} gates, respectively. To reduce the number of gates and hence the number of correlated error mechanisms, we apply the following circuit identities:

\begin{equation}\label{eq: CZ circuit identity}
    \begin{quantikz}[cmpct, align equals at=2.5]
  \lstick{$c_1$} & \ctrl{1}  &            & \ctrl{1}  & \\
  \lstick{$t_1$} & \targ{}   & \ctrl{1}   & \targ{}   & \\
  \lstick{$t_2$} & \targ{}   & \control{} & \targ{}   & \\
  \lstick{$c_2$} & \ctrl{-1} &            & \ctrl{-1} &
\end{quantikz}
=
\begin{quantikz}[cmpct, align equals at=2.5]
  & \ctrl[style=nl,wire style=nr]{3} & \ctrl[style=nl,wire style=nr]{2} & \\
  & \ctrl[style=nr,wire style=nl]{1} & \ctrl[style=nr,wire style=nl]{2} & \\
  & \control[style=nr]{}             & \control[style=nl]{}             & \\
  & \control[style=nl]{}             & \control[style=nr]{}             &
\end{quantikz}
\end{equation}

\begin{equation}\label{eq: CZ + S circuit identity}
\begin{quantikz}[cmpct]
  \lstick{$c_1$} & \ctrl{1}  &            &          & \ctrl{1}  & \\
  \lstick{$t_1$} & \targ{}   & \ctrl{1}   &          & \targ{}   & \\
  \lstick{$t_2$} & \targ{}   & \control{} & \gate{S} & \targ{}   & \\
  \lstick{$c_2$} & \ctrl{-1} &            &          & \ctrl{-1} &
\end{quantikz}
=
\begin{quantikz}[cmpct]
  & \ctrl[style=nl,wire style=nr]{2} & \ctrl[style=nl,wire style=nr]{3} &            &          & \\
  & \ctrl[style=nr,wire style=nl]{2} & \ctrl[style=nr,wire style=nl]{1} &            &          & \\
  & \control[style=nl]{}             & \control[style=nr]{}             & \ctrl{1}   & \gate{S} & \\
  & \control[style=nr]{}             & \control[style=nl]{}             & \control{} & \gate{S} &
\end{quantikz}
\end{equation}
 
Here, the physical qubits $t_1$ and $t_2$ are in the same target X-type cylinder and $c_1$ and $c_2$ are their reflections in the Z-type control cylinder. These identities apply when $c_1$ and $c_2$ are connected by a \textsc{CZ} gate, and possibly an \textsc{S} gate, as demonstrated for the $d = 3$ case in \cref{fig: S gate on cylinder}. In other regions of the patch, consecutive physical \textsc{Cnot} gates cancel each other out. The optimised gate layers are exampled for the $d = 3$ toric code in \cref{fig: S gate optimised}. The optimised procedure still requires four gate layers, but significantly reduces the number of two-qubit gates required; this is detailed in \cref{tab: S gate counts}.

\begin{figure}
    \centering
    \includegraphics[width= 0.9\linewidth]{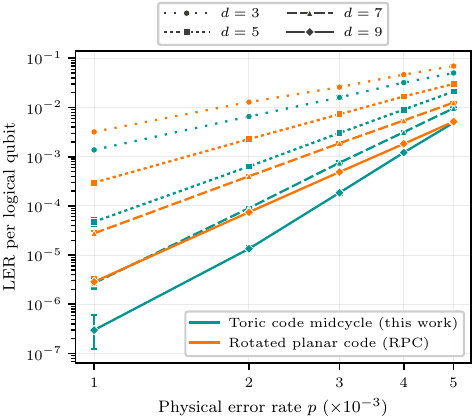}
    \caption{Logical error probability (LEP) per logical qubit versus physical error rate $p$ for the addressable \textsc{S} gate. The toric code protocol applies \textsc{S} to one of its two logical qubits and is compared with an RPC patch undergoing an \textsc{S} gate~\cite{Chen2026} alongside one idling patch. Simulated circuits have three noisy rounds and are decoded with a belief-propagation decoder based on ambiguity clustering (see \cref{app: Simulation details} for further details). Error bars show 95\% confidence intervals.}
    \label{plot: addressable gates LER}    
\end{figure}

\begin{table}[h]
  \centering
  \begin{tabular}{c | c c c}
    \toprule
    \textbf{Gate type} & \textbf{Cylindrisation} & \textbf{Optimisation} & \textbf{RPC} \\ 
    \midrule
    \textsc{Cnot}            & $4d^2$           & $0$         & $0$      \\
    \textsc{CZ}            & $d(d+1)/2$          & $2d^2 + 3d$           & $(d-1)^2$         \\
    \textsc{S}            & $d$         & $2d$           &   $2d-1$         \\
    \bottomrule
  \end{tabular}
  \caption{Physical gate counts required to implement a logical $\textsc{S}\otimes I$ compared across our toric cylindrisation method, its optimised variant and the equivalent protocol on RPCs~\cite{Chen2026}.}
  \label{tab: S gate counts}
\end{table}
In \cref{plot: addressable gates LER},  we report simulation results for the optimised addressable \textsc{S} gate protocol ($\textsc{S}\otimes I$) compared to two copies of the same-distance RPC, one performing an \textsc{S} gate in its mid-cycle code~\cite{Chen2026}, and the other idling. Note that the unrotated toric code requires a similar number of physical qubits (including ancillas) per logical qubit as the RPC. We see that, for a fixed logical error probability, the toric code protocol requires $\sim 60\%$ as many physical qubits as the corresponding RPC protocol at a physical error rate of $p = 10^{-3}$. This advantage is smaller than for memory, where the toric code requires half as many physical qubits for a fixed logical performance (\cref{plot: memory toric vs planar}) due to more gates (see \cref{tab: S gate counts}). Regardless, the toric code protocol still has substantially lower spatial overhead for fixed logical performance than the RPC. 

\subsection{\label{sec:HGate}An addressable Hadamard gate}
\begin{figure}[h]
    \centering
    \begin{subfigure}{\linewidth}
        \centering
        \includegraphics[width=0.7\linewidth]{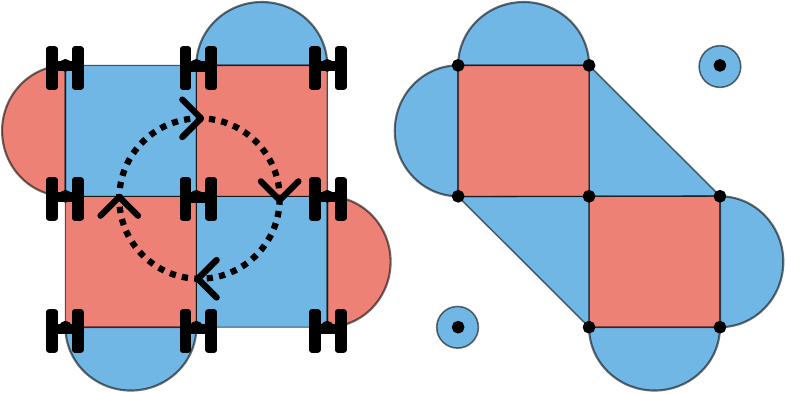}
        \caption{Logical \textsc{H} gate applied on the code obtained from cylindrising and then planarising a $d = 3$ toric code. Note that a Z-type cylinder was planarised for this example; if an X-type cylinder were to be planarised, then the stability patch would have X-type boundaries but the logical gadget would not change.}
        \label{fig: H gate}
    \end{subfigure}

    \vspace{2pt}

    \begin{subfigure}{\linewidth}
        \centering
        \includegraphics[width=0.9\linewidth]{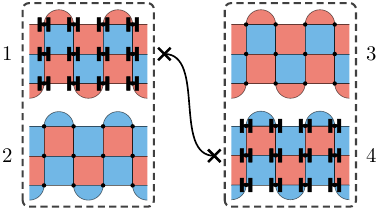}
        \caption{Logical $(\textsc{H}\otimes I \otimes I \otimes \textsc{H} )(\textsc{Swap}_{14})$, which we call a \textsc{Swap}-addressable Hadamard, on the code arising from cylindrisation of two $d = 3$ toric codes. Note that $(\textsc{H}\otimes I \otimes I \otimes \textsc{H} )(\textsc{Swap}_{23})$ can be implemented by swapping cylinders 2 and 3, and then re-cylindrising appropriately.}
        \label{fig: HH SWAP gate}
    \end{subfigure}
    \caption{Addressable Hadamard gate protocols to be applied in the middle of the cylindrisation process of the unrotated toric code.}
\end{figure}

To implement an addressable Hadamard gate, we cylindrise our toric code and then planarise the desired cylinder as in \cref{fig:cylindrisation}. On the resulting $d \times d$ RPC patch, we implement the usual logical Hadamard~\cite{Geher2024a}: apply Hadamard gates on every physical qubit, then rotate the patch by $\pi/2$ to restore the stabiliser group (see \cref{fig: H gate}). We assume this rotation can be performed by physically moving the qubits or by recording the rotation in software. 

As it is, this procedure requires five gate layers and a patch rotation to apply in the mid-cycle code. Beyond removing redundant \textsc{Cnot} gates and incorporating the patch rotation into the cylindrisation, we are not aware of a way to reduce the number of layers further using a standard set of implementable gates. This is because the physical unitary cannot be reduced to the product of unitaries only acting on small subsets of qubits. Therefore, we anticipate the logical error probability of this protocol to be significantly higher than other Clifford gates.

An alternative way to perform an addressable \textsc{H} gate is via the following identity: 
\begin{align*}
    \textsc{H} \otimes I & \propto (\textsc{S} \otimes I) (\sqrt{\textsc{X}} \otimes I) (\textsc{S} \otimes I).
\end{align*}
Since each addressable \textsc{S} and $\sqrt{\textsc{X}}$ gate requires four mid-cycle gate layers, it would be advisable to perform such a Hadamard gate across three syndrome extraction rounds, possibly with memory rounds in between.

However, addressable Hadamard gates, up to logical \textsc{Swap} gates, are possible to implement on two patches simultaneously (see \cref{fig: HH SWAP gate}): cylindrise both patches, apply physical \textsc{H} gates on two oppositely-typed cylinders and then swap these cylinders. We call this protocol a \emph{\textup{\textsc{Swap}}-addressable Hadamard}; see \cref{plot: overhead comparison clifford} for simulation results. 

\subsection{\label{sec:CNOTGate}Intra-code CNOT gates}

In this subsection, we consider the logical \textsc{Cnot} between the two logical qubits hosted in the same toric code block; we compare our approach to two known constructions of this gate that can be applied between syndrome extraction rounds. The first known construction is an instantaneous Dehn twist~\cite{breuckmann2017hyperbolic, Lavasani2019, MoylettJonnadula2025}, in which local physical \textsc{Cnot} gates are applied on all data qubits in one layer and these qubits then undergo a shear transformation on the torus in a second shuttling layer. This protocol relies heavily on the topological deformation of a single torus and so cannot be generalised to performing addressable \textsc{Cnot}s across two toric code blocks. The second is the intra-code construction of Ref.~\cite{Sahay2026}, obtained from the chain map formalism by taking an addressable inter-code \textsc{Cnot} and moving its control and target qubits into a single block, which yields a two-layer circuit of physical \textsc{Cnot}s. We introduce a third way of performing an intra-code \textsc{Cnot} via our cylindrisation procedure. Since we decouple the two logical qubits of the toric code block into separate cylinders, the procedures presented in this section can be repurposed for performing a \textsc{Cnot} between specific qubits belonging to different toric code blocks. The inter-code procedures are discussed in the next subsection.

\begin{figure}[h]
    \centering
    \includegraphics[width=0.6\linewidth]{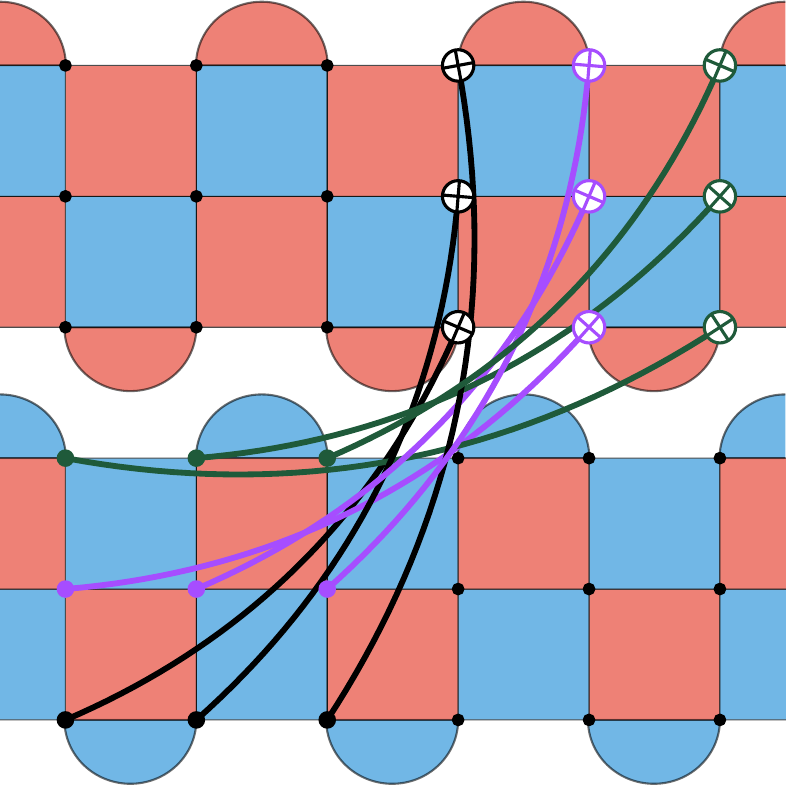}
    \caption{A logical \textsc{Cnot} gate between two cylindrical code blocks. Physical \textsc{Cnot} gates are applied transversally between $d\times d$ qubit subsets on each block. The transversal gate layer requires one subset to be rotated by an angle of $\pi/2$ with respect to the other as demonstrated via the colours. }
    \label{fig: CNOT between cylinders}
\end{figure}
Our intra-code \textsc{Cnot} builds on cylindrisation (\cref{sec:Cylinderise}), which turns a toric block into a Z-type cylinder and an X-type cylinder.
The gates to perform a logical \textsc{Cnot} gate controlled on a Z-type cylinder with X-type cylinder target are shown in~\cref{fig: CNOT between cylinders}.
Since the assignment of logical qubits to cylinders in cylindrisation is not fixed, we choose to perform the cylindrisation to enable the desired \textsc{Cnot} direction.

\begin{figure}
    \centering
    \begin{subfigure}[h]{0.48\linewidth}
        \centering
        \includegraphics[width=\linewidth]{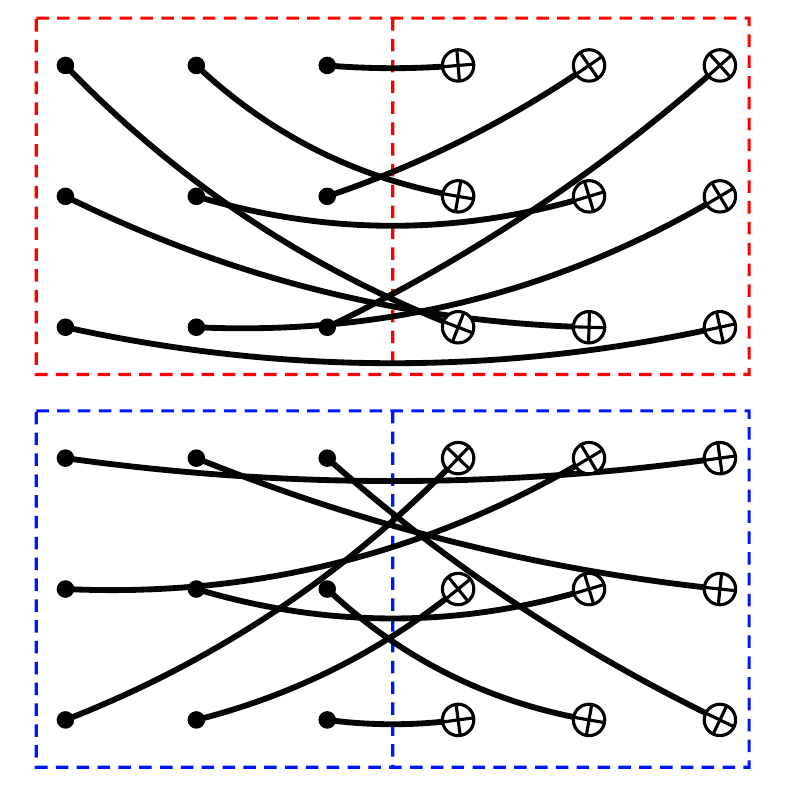}
        \caption{Layer 1}
        \label{fig: CNOT optimised layer 1}
    \end{subfigure}
    \hspace{0.01\linewidth}
   \begin{subfigure}[h]{0.48\linewidth}
        \centering
        \includegraphics[width=\linewidth]{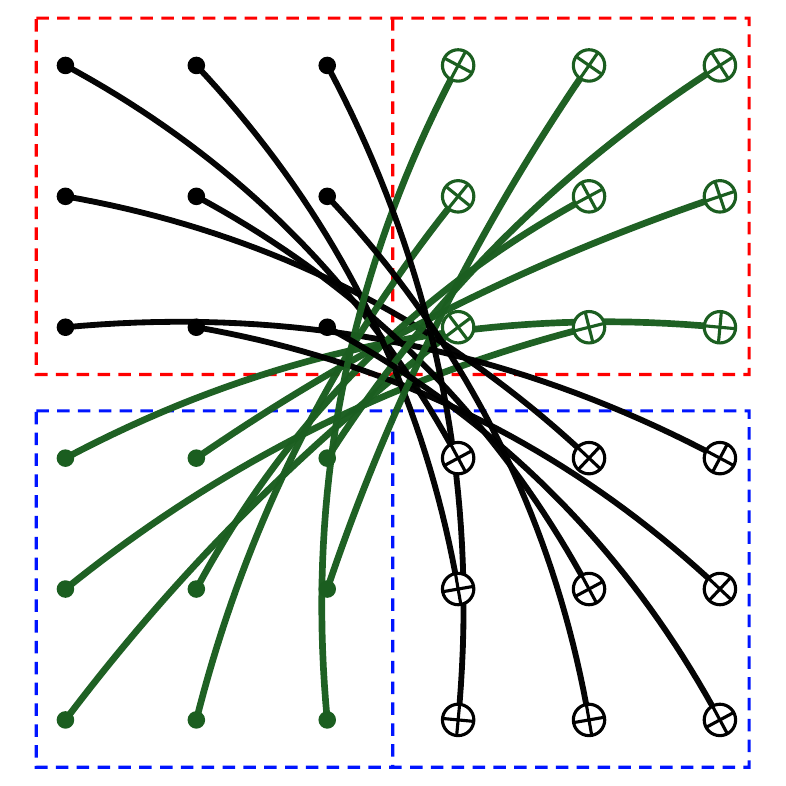}
        \caption{Layer 2}
        \label{fig: CNOT optimised layer 2}
    \end{subfigure}
    
    \caption{The optimised gate layers to implement a \textsc{Cnot} between the two logicals of the same toric code patch. Square sub-patches are illustrated with red and blue dotted lines. Qubits in a red (blue) box would be mapped into a cylinder with X-type (Z-type) boundaries if one were to apply the original cylindrisation protocol. Each layer can be implemented as transversal \textsc{Cnot}s between two pairs of $d\times d$ qubit sub-patches; \textsc{Cnot}s with controls in the bottom left patch in (b) are coloured green for clarity.}
    \label{fig: intra CNOT optimised}
\end{figure}

Currently, the mid-cycle unitary has three \textsc{Cnot} layers. This can be reduced to two physical \textsc{Cnot} layers via the following circuit identity:
\[
\begin{quantikz}[row sep={0.6cm,between origins}, column sep=0.35cm, align equals at=2.5]
  \lstick{$c_1$} & \ctrl{1} &          & \ctrl{1} & \\
  \lstick{$t_1$} & \targ{}  & \ctrl{1} & \targ{}  & \\
  \lstick{$c_2$} & \ctrl{1} & \targ{}  & \ctrl{1} & \\
  \lstick{$t_2$} & \targ{}  &          & \targ{}  &
\end{quantikz}
=
\begin{quantikz}[row sep={0.6cm,between origins}, column sep=0.35cm, align equals at=2.5]
  & \ctrl[style={xshift=-3pt}, wire style={xshift=3pt}]{2} & \ctrl[style={xshift=-3pt}, wire style={xshift=3pt}]{3} & \\
  & \ctrl[style={xshift=3pt}, wire style={xshift=-3pt}]{2} & \ctrl[style={xshift=3pt}, wire style={xshift=-3pt}]{1} & \\
  & \targ[style={xshift=-3pt}]{}                           & \targ[style={xshift=3pt}]{}                            & \\
  & \targ[style={xshift=3pt}]{}                            & \targ[style={xshift=-3pt}]{}                           &
\end{quantikz}
\]
Here, the four physical qubits are each hosted in a different $d\times d$ quadrant of the toric code patch, with $c_1$ and $c_2$ being in the same cylinder during cylindrisation. The resulting gate layers, shown in \cref{fig: intra CNOT optimised} for a $d = 6$ rotated toric code, can be implemented by applying \textsc{Cnot} gates transversally between pairs of quadrants, where the pairing changes in the second layer. For each such pairing, one quadrant should be rotated by $\pi/2$ with respect to the other. A summary of the gate counts for this protocol compared with the prior art~\cite{Lavasani2019, Sahay2026} is given in \cref{tab: CNOT protocol summary}.

\begin{figure*}
    \centering
    \includegraphics[width=0.8\linewidth]{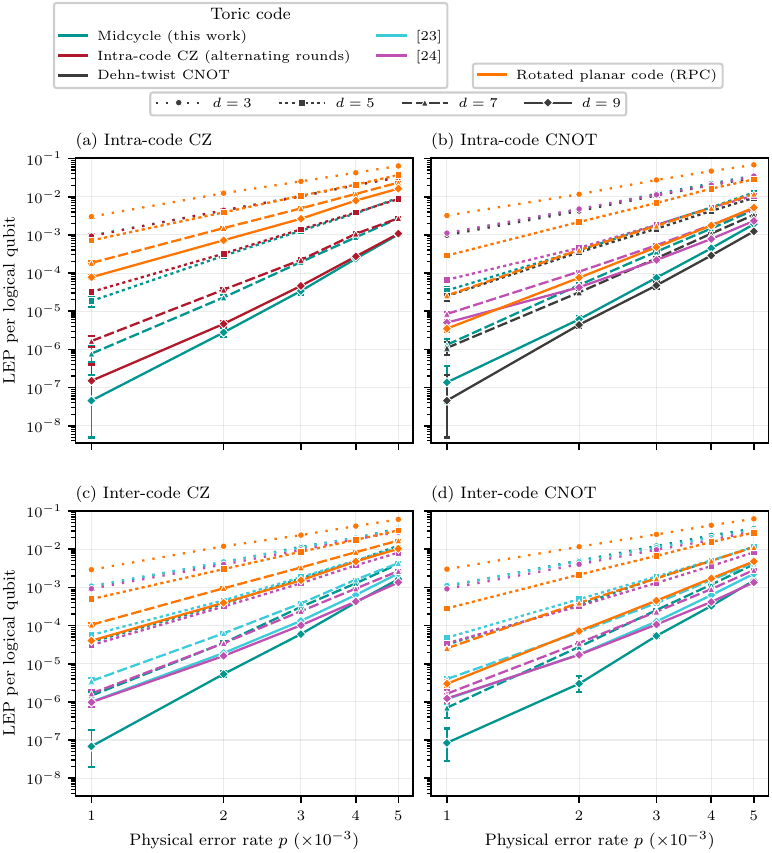}
    \caption{Logical error probability (LEP) per logical qubit versus physical error rate $p$ for (a) intra-code \textsc{CZ}, (b) intra-code \textsc{Cnot}, (c) inter-code \textsc{CZ} and (d) inter-code \textsc{Cnot} protocols, comparing our toric code protocols with pre-existing ones (\cite{Lavasani2019, Holmes2026, sahay2026faulttolerant, Sahay2026}) and with equivalent systems of RPC patches; all protocols other than the RPC are implemented on the toric code. Our intra-code \textsc{CZ} is the direct-folded protocol of \cref{fig: CZ scheme 3}, and our inter-code protocols are the optimised versions between cylinders of the same type. Full lists of \textsc{Cnot} and \textsc{CZ} protocols are presented in \cref{tab: CNOT protocol summary}. The intra-code \textsc{CZ} (alternating rounds) in (a) uses the gate layer of Ref.~\cite{Holmes2026} with a modified schedule that preserves the circuit distance; the intra-code \textsc{CZ} schemes of Refs.~\cite{sahay2026faulttolerant, Sahay2026} are not distance-preserving and so are not plotted. The RPC comparisons are a transversal gate between two patches in (a, b), and a transversal gate alongside two idling patches in (c, d). Error bars show 95\% confidence intervals; simulation details are given in \cref{app: Simulation details}.}
    \label{plot: CZs and CNOTs}
\end{figure*}

We simulated our optimised intra-code logical \textsc{Cnot} and compared it to the instantaneous Dehn twist protocol, the protocol of Ref.~\cite{Sahay2026} and the RPC transversal \textsc{Cnot} (see \cref{plot: CZs and CNOTs}). Both of the toric code protocols require roughly half as many qubits as the RPC protocol of the same logical performance (see \cref{plot: overhead comparison clifford} for overhead comparisons). This is comparable to the overhead advantage seen in the memory experiments (\cref{plot: memory toric vs planar}). For the decoder used, the protocol of Ref.~\cite{Sahay2026} shows weaker error suppression than ours with both decreasing noise and increasing distance. An investigation over a broad range of decoder parameters and hardware-realistic noise models would be required to compare properly our protocol to that of Ref.~\cite{Sahay2026}; this is left for future work. Additionally, we see that the Dehn twist method outperforms our intra-code \textsc{Cnot} protocol; this may be attributed to the reduced physical \textsc{Cnot} gate count (see \cref{tab: CNOT protocol summary}). Each protocol would require uniquely different qubit shuttling: the Dehn twist moves qubits in a shear pattern whereas our protocol requires transversal \textsc{Cnot} gates between sub-patches (\cref{fig: intra CNOT optimised}). The qubit shuttling requirement of our protocol changes when considering a double-folded layout of the torus. This is discussed in \cref{sec:intraPar}. Thus, further work would be required to see which \textsc{Cnot} protocol is preferable given a specific qubit layout and architecture. 

\subsection{Inter-code CNOT gates}
When performing logical \textsc{Cnot} gates between cylinders whose qubits originated in different toric code blocks, we encounter two cases. 

The first case is where we need to perform a logical \textsc{Cnot} between two cylinders of the same boundary type. In this case, physical \textsc{Cnot} gates can be applied transversally between the cylinders, ensuring that the respective boundary stabilisers are connected. This circuit can be optimised to use $4d^2$ physical \textsc{Cnot} gates over two gate layers via the following circuit identity:

\[
\begin{quantikz}[row sep={0.6cm,between origins}, column sep=0.35cm, align equals at=2.5]
  \lstick{$c_1$} & \ctrl{1}  &          & \ctrl{1}  & \\
  \lstick{$t_1$} & \targ{}   & \ctrl{1} & \targ{}   & \\
  \lstick{$t_2$} & \targ{}   & \targ{}  & \targ{}   & \\
  \lstick{$c_2$} & \ctrl{-1} &          & \ctrl{-1} &
\end{quantikz}
=
\begin{quantikz}[row sep={0.6cm,between origins}, column sep=0.35cm, align equals at=2.5]
  & \ctrl{2} &          & \\
  & \qw      & \ctrl{1} & \\
  & \targ{}  & \targ{}  & \\
  &          &          &
\end{quantikz}.
\]
Here, $c_1$ and $t_1$ are hosted on different halves of one toric code block, similarly for $c_2$ and $t_2$ on another. The optimised protocol can be viewed as applying transversal gates connecting $t_2$'s half patch to each half in turn of the first toric code block. The half containing $c_2$ is not acted upon here. The structure of this optimised procedure, a transversal gate on the rotated toric code, is similar to that on the unrotated toric code presented in Ref.~\cite{Sahay2026}. However, our unoptimised procedure can be used to implement arbitrary logical \textsc{Cnot} circuits in parallel across multiple toric code blocks in a single syndrome extraction circuit. Both our optimised procedure and the procedure in Ref.~\cite{Sahay2026} lack this flexibility since all qubits in one patch are acted upon during the two gate layers. This is described in more detail in \cref{app: logical two qubit circuits}.

The second inter-code \textsc{Cnot} case is where we need to perform a logical \textsc{Cnot} between two cylinders of differing boundary type. This can be implemented, and optimised, in the same way as the intra-code \textsc{Cnot} gate. Note that the optimised circuit requires $4d^2$ physical \textsc{Cnot} gates compared to the unoptimised inter-code \textsc{Cnot} which requires $9d^2$ such gates. Importantly, this method applies only to logical \textsc{Cnot} gates where the control logical qubit is hosted in a patch with Z-type boundaries, and the target logical qubit is hosted in a patch with X-type boundaries. For the other way around, note that we can fold each cylinder to planar patches and apply a transversal \textsc{Cnot} between these. We remark that this can also be optimised to $4d^2$ physical \textsc{Cnot} gates across two mid-cycle layers.

\begin{table*}
    \centering
\begin{tabular}{c|cccc}\toprule
     Protocol & Optimised? & No. layers & No. two-qubit gates & Gate layer support size\\
     \midrule
     \multicolumn{5}{l}{\textsc{Cnot}}\\
     \midrule
     Dehn twist (instantaneous)~\cite{Lavasani2019} & \textminus & 2 & $d^2$ & $2d^2$\\
     Intra-code~\cite{Sahay2026} & \textminus & 2 & $2d^2 - 2d + 1$ & $2d^2 - 2d + 1$\\
     Intra-code (this work) & $\times$ & 3 & $5d^2$ & $4d^2$\\
      & $\checkmark$ & 2 & $4d^2$ & $4d^2$\\
     Inter-code~\cite{Sahay2026} & \textminus & 2 & $2d^2 - d$ & $3d^2 - d$\\
     Inter-code~\cite{sahay2026faulttolerant} & \textminus & 3 & $5d^2 - 4d$ & $4d^2 - 2d$\\
     Inter-code same cylinders (this work) & $\times$ & 3 & $10d^2$ & $8d^2$\\
      & $\checkmark$ & 2 & $4d^2$ & $6d^2$\\
     Inter-code different cylinders, Z-type ctrl (this work) & $\times$ & 3 & $9d^2$ & $8d^2$\\
      & $\checkmark$ & 2 & $4d^2$ & $4d^2$\\
     Inter-code different cylinders, X-type ctrl (this work) & $\times$ & 5 & $13d^2$ & $8d^2$\\
      & $\checkmark$ & 2 & $4d^2$ & $4d^2$\\
     \midrule
     \multicolumn{5}{l}{\textsc{CZ}}\\
     \midrule
     Intra-code~\cite{Holmes2026} & \textminus & 2 & $d^2$ & $2d^2$\\
     Intra-code cylindrisation (this work) & \textminus & 3 & $6d^2$& $4d^2$\\
     Intra-code reflected-shifted (this work) & \textminus & 1 & $2d^2$ & $4d^2$\\
     Intra-code reflected-folded (this work) & \textminus & 1 & $2d^2$ & $4d^2$\\
     Intra-code direct-folded (this work) & \textminus & 1 & $2d^2 - 2d$ & $4d^2$\\
     Inter-code~\cite{Sahay2026} & \textminus & 2 & $2d^2 - d$ & $3d^2 - d$\\
     Inter-code~\cite{sahay2026faulttolerant} & \textminus & 3 & $5d^2 - 4d$ & $4d^2 - 2d$\\
     Inter-code different cylinders (this work) & $\times$ & 3 & $10d^2$ & $8d^2$\\
      & $\checkmark$ & 2 & $4d^2$ & $6d^2$\\
     Inter-code same cylinders, Z-type (this work) & $\times$ & 3 & $9d^2$ & $8d^2$\\
      & $\checkmark$ & 2 & $4d^2$ & $4d^2$\\
     Inter-code same cylinders, X-type (this work) & $\times$ & 5 & $13d^2$& $8d^2$\\
      & $\checkmark$ & 2 & $4d^2$ & $4d^2$\\
     \bottomrule
\end{tabular}
    \caption{Comparison of the distance-preserving toric code logical \textsc{Cnot} and \textsc{CZ} protocols to apply on a distance-$d$ unrotated toric code. An unoptimised circuit refers to cylindrising the mid-cycle rotated toric code, applying logical gate layers and then re-cylindrising. The two-qubit gate counts do not include gates necessary for syndrome extraction. The gate layer support size is the size of the set of qubits acted on by any of the gate layers during the procedure. In particular, a size of $8d^2$ indicates that all qubits across two toric code blocks are required and procedures with size $4d^2$ are restricted in support to a $2d \times d$ cylindrical patch on each toric code. Distances have been verified up to distance $9$ using an ILP. Note that the intra-code \textsc{CZ} protocol of Ref.~\cite{Holmes2026} is distance-preserving only when the schedule is reversed in the round after applying the transversal gate.}\label{tab: CNOT protocol summary}
\end{table*}

By using combinations of the above intra-code and inter-code procedures, summarised in \cref{tab: CNOT protocol summary}, we can compile any \textsc{Cnot} circuit acting on all logical qubits of an arbitrary number of toric code blocks in at most three physical \textsc{Cnot} layers via cylindrisation (see \cref{app: logical two qubit circuits}). Note that sometimes it would be required to use the unoptimised versions of the inter-code \textsc{Cnot} protocols for parallelisation. This is because the optimised versions of the protocols have a gate acting on every qubit of at least one of the two toric code blocks involved. This is the case for the example shown in \cref{fig: intra CNOT optimised}.  

In \cref{plot: CZs and CNOTs}, we report our inter-code \textsc{Cnot} protocols compared to a system of four RPC patches where two are idling and the remaining two have a transversal \textsc{Cnot} applied between them. Similarly to the intra-code logical \textsc{Cnot} protocols, we find that the toric code protocols need half as many qubits as the RPC transversal \textsc{Cnot} for a fixed logical performance. For the decoder we used, our inter-code \textsc{Cnot} achieves lower logical error probabilities and stronger error suppression with decreasing noise compared to the protocols of Refs.~\cite{sahay2026faulttolerant, Sahay2026}. Simulations over a greater range of decoder parameters and more realistic noise models are needed to properly compare all protocols here; this is left for future work.

\subsection{\label{sec:CZGate}Intra-code CZ gates}
One way of constructing an intra-code \textsc{CZ} gate is to cylindrise the toric code, align the boundary stabilisers, and then apply physical \textsc{CZ} gates between corresponding qubits. This can be compiled into three \textsc{CZ} layers using circuit identities similar to \cref{eq: CZ circuit identity}.

However, we can perform a logical \textsc{CZ} via a single layer of physical \textsc{CZ} gates as follows. First, note that the toric codes have logical $\bar{X}_1$ and $\bar{Z}_2$ representatives that are parallel, and similarly for the $\bar{Z}_1$ and $\bar{X}_2$ logicals. Exploiting this symmetry, we can construct logical \textsc{CZ} gates by ensuring that each row (column) of qubits is connected via \textsc{CZ} gates to another row (column), and that the qubits of each X-type stabiliser are connected via \textsc{CZ} gates to those of a Z-type stabiliser.
The first condition ensures that all logical operators are mapped correctly and the second condition ensures that the stabiliser group is preserved.

There are two cases; the first is where no row or column is mapped to itself, and the second is where at least one row or column is mapped to itself. 
\begin{figure*}
    \centering
    \begin{subfigure}[t]{0.3\textwidth}
        \centering
        \includegraphics[width=\linewidth]{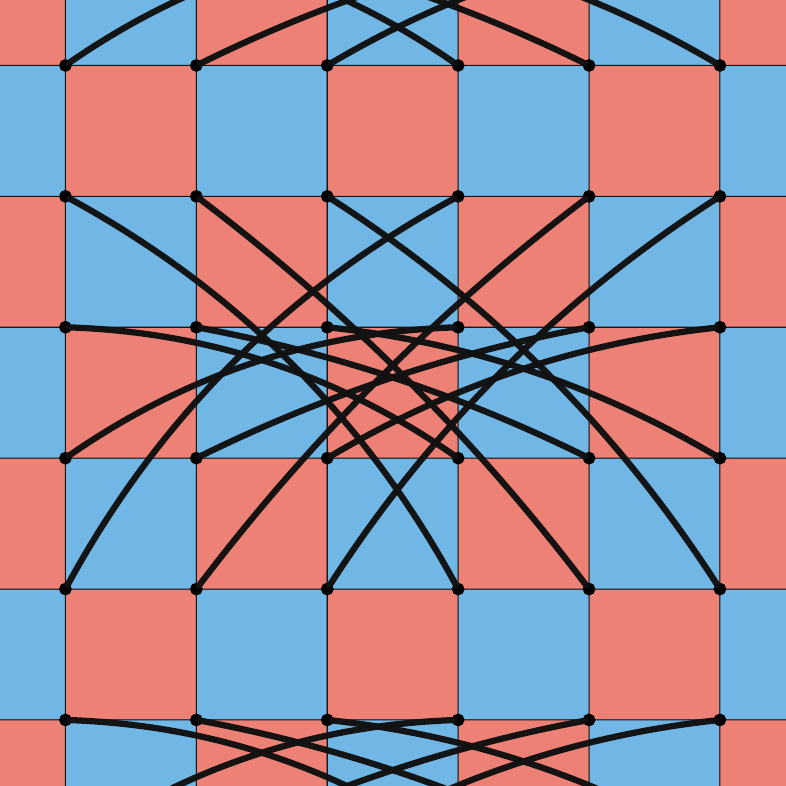}
        \caption{Reflected-shifted scheme}
        \label{fig: CZ scheme 1}
    \end{subfigure}
    \hfill
    \begin{subfigure}[t]{0.3\textwidth}
        \centering
        \includegraphics[width=\linewidth]{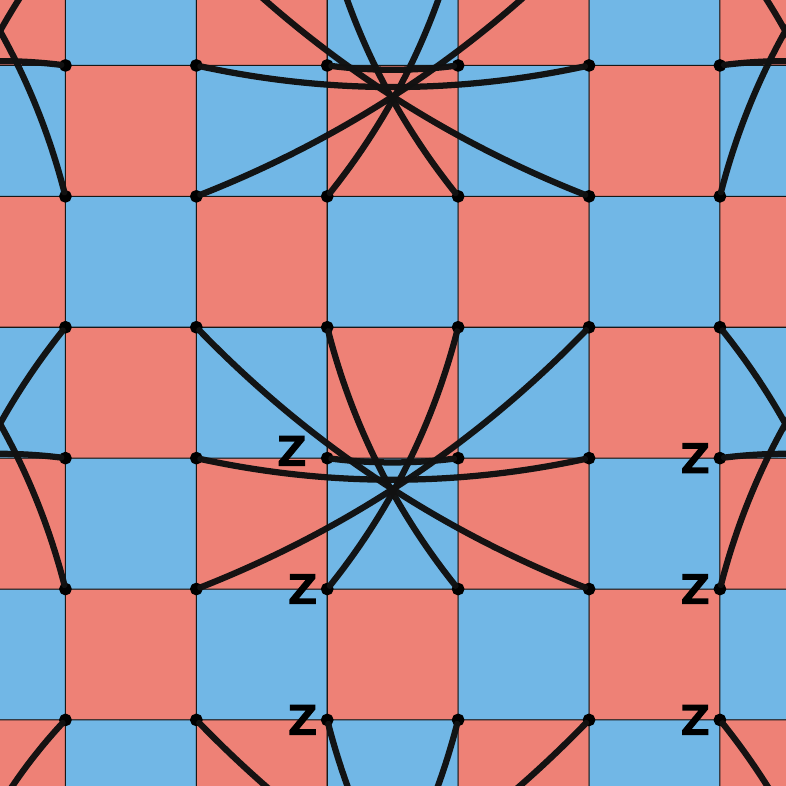}
        \caption{Reflected-folded scheme}
        \label{fig: CZ scheme 2}
    \end{subfigure}
    \hfill
    \begin{subfigure}[t]{0.3\textwidth}
        \centering
        \includegraphics[width=\linewidth]{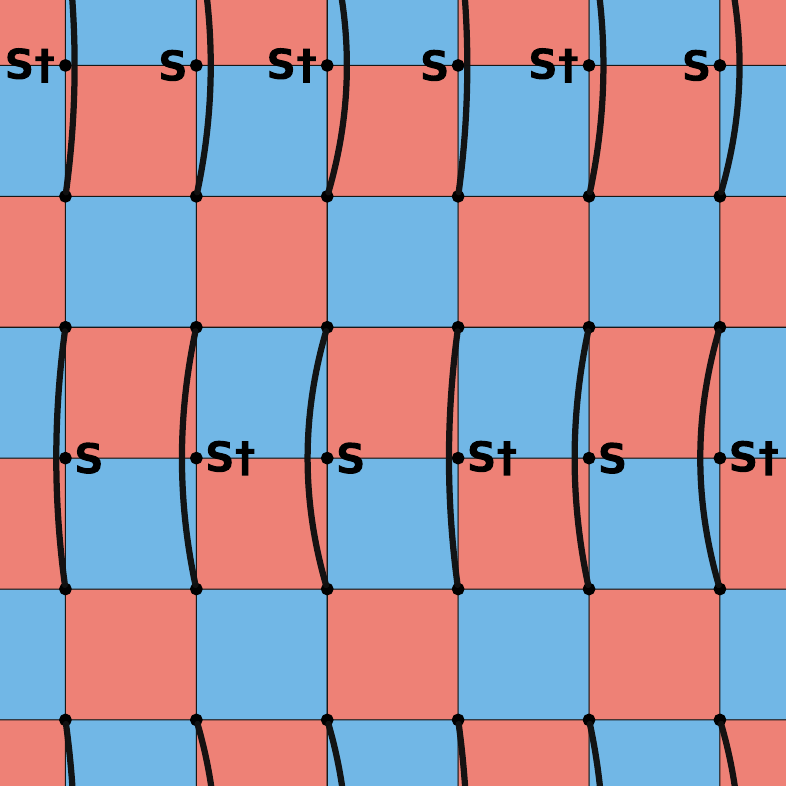}
        \caption{Direct-folded scheme}
        \label{fig: CZ scheme 3}
    \end{subfigure}

    \caption{Three novel schemes to implement the logical \textsc{CZ} gate on the $d = 6$ rotated toric code. Each scheme is distance-preserving when implemented in the mid-cycle of the $d = 3$ unrotated toric code.
    (a)~Reflected-shifted: \textsc{CZ} gates are applied between qubits related by a vertical reflection combined with a horizontal shift of half the patch width.
    (b)~Reflected-folded: \textsc{CZ} gates are applied between qubits related by a vertical and a horizontal reflection. The four $X$ stabilisers where the mirror lines intersect are flipped by the \textsc{CZ} gates; this can be corrected by applying $Z$ gates between pairs of these stabilisers or tracked in software.
    (c)~Direct-folded: \textsc{CZ} gates are applied across the fold lines of the rotated toric code, with \textsc{S} and $\textsc{S}^\dagger$ corrections on the fold lines. This scheme can be derived from the lifted product code construction of Ref.~\cite{Zheng2026}.}
    \label{fig: three CZ schemes}
\end{figure*}
Examples of the first case include our reflected-shifted scheme (\cref{fig: CZ scheme 1}) and our reflected-folded \textsc{CZ} scheme (\cref{fig: CZ scheme 2}). Examples of the second case include a folded construction with \textsc{S} gate corrections along the fold demonstrated in \cref{fig: CZ scheme 3}. Similar schemes to the latter exist on the unrotated toric code~\cite{Holmes2026, sahay2026faulttolerant, Sahay2026}, and more generally for lifted product codes~\cite{Zheng2026}, of which the toric code is an example. However, we observe that the unrotated toric code schemes of Refs.~\cite{Holmes2026, sahay2026faulttolerant, Sahay2026} are distance-reducing when the usual syndrome scheduling is applied; for instance, in each of these schemes, the $d = 7$ protocol has circuit-level distance $5$. One way of potentially increasing the circuit-level distance is by reversing the scheduling order in the syndrome extraction round immediately after the logical gadget is applied~\cite{gidney2024alternating,shaw2026optimising}. This trick of alternating rounds restores full distance for the protocol of Ref.~\cite{Holmes2026}, but not for the protocols in Refs.~\cite{sahay2026faulttolerant, Sahay2026}. Gate counts are detailed for all distance-preserving protocols in \cref{tab: CNOT protocol summary}.

We simulated our toric mid-cycle \textsc{CZ} protocols and compared them against the protocol of Ref.~\cite{Holmes2026}, with alternating rounds, and the RPC's transversal \textsc{CZ} gate (see \cref{plot: CZs and CNOTs}). We note that our three mid-cycle \textsc{CZ} protocols perform similarly 
and, for the decoder we used, slightly outperform the alternating rounds version of the end-cycle \textsc{CZ} of Ref.~\cite{Holmes2026}. They require approximately $5$ times fewer qubits than the RPC's transversal \textsc{CZ} (see \cref{plot: overhead comparison clifford}) for fixed logical performance. All compared procedures require one physical \textsc{CZ} gate layer, and the mid-cycle codes use twice as many physical \textsc{CZ} gates as the end-cycle version. Our results suggest a potential advantage when using the mid-cycle of the toric code for logic compared to the code's end-cycle. 

\subsection{Inter-code CZ gates}
Similarly to the inter-code \textsc{Cnot} gates, we can implement inter-code \textsc{CZ} gates by cylindrising both patches and applying physical \textsc{CZ} gates transversally between cylinders. The previous section describes the case where the cylinders have different boundary stabiliser types. In the inter-code case the cylindrisation and transversal \textsc{CZ} can be optimised using the following identity:
\[
\begin{quantikz}[row sep={0.6cm,between origins}, column sep=0.35cm, align equals at=2.5]
  \lstick{$c_1$} & \ctrl{1} &            & \ctrl{1} & \\
  \lstick{$t_1$} & \targ{}  & \ctrl{1}   & \targ{}  & \\
  \lstick{$c_2$} & \ctrl{1} & \control{} & \ctrl{1} & \\
  \lstick{$t_2$} & \targ{}  &            & \targ{}  &
\end{quantikz}
=
\begin{quantikz}[row sep={0.6cm,between origins}, column sep=0.35cm, align equals at=2.5]
  & \ctrl{2}   &            & \\
  &            & \ctrl{1}   & \\
  & \control{} & \control{} & \\
  &            &            &
\end{quantikz}.
\]
This optimised procedure requires two layers each containing $2d^2$ physical \textsc{CZ} gates. We note that the optimised gate, when applied across two toric code blocks, has the same gate pattern as that of the inter-code \textsc{Cnot} applied between cylinders of the same type. Additionally, the gate structure is similar to the distance-halving unrotated toric code \textsc{CZ} of Ref.~\cite{Sahay2026}. As noted with the inter-code \textsc{Cnot}, and discussed in \cref{app: logical two qubit circuits}, using our cylindrisation procedure allows us to efficiently compile arbitrary logical circuits.

A logical \textsc{CZ} between cylinders with Z-type boundary stabilisers can be performed similarly to the intra-code logical \textsc{Cnot}, demonstrated in \cref{fig: CNOT between cylinders}, replacing physical \textsc{Cnot} gates with \textsc{CZ} gates. This works since boundary Z-type stabilisers commute with \textsc{CZ} gates similarly to how boundary X-type stabilisers commute with the target end of the \textsc{Cnot}s applied in \cref{fig: CNOT between cylinders}.
By compiling the full mid-cycle circuit to use \textsc{CZ} gates only, via circuit identity \eqref{eq: CZ circuit identity}, we can implement this protocol in two layers of $2d^2$ physical \textsc{CZ} gates.

It is not possible to adapt this to perform a logical \textsc{CZ} between cylinders which both have X-type boundary stabilisers. For this case, we can instead fold each cylinder to form a planar code patch and a stability patch, as in \cref{fig:cylindrisation}. A transversal \textsc{CZ} can then be applied between the planar code patches before unfolding the codes back to cylinders. This would require four layers of \textsc{Cnot} gates and one layer of \textsc{CZ} gates to be applied in the code's mid-cycle. We leave optimising this circuit to future work.

We simulated our inter-code \textsc{CZ} protocol (see \cref{plot: CZs and CNOTs}) and see that it substantially outperforms the equivalent RPC system (a transversal \textsc{CZ} alongside two idling patches), requiring $\sim 1/4$ of the physical qubits for the same performance. Our protocol has better error suppression with noise and distance than Ref.~\cite{sahay2026faulttolerant}, which we attribute to fewer gate layers, and is competitive with Ref.~\cite{Sahay2026} up to distance $7$. Determining which protocol is best overall, for all the two-qubit gates of this section, will require a study across belief-propagation decoder parameters and hardware-realistic noise models, which we leave to future work. 

As with the logical \textsc{Cnot} gates, we can compile arbitrary logical \textsc{CZ} circuits onto toric codes using our cylindrisation technique. \Cref{tab: CNOT protocol summary} lists the various optimised and unoptimised procedures and summarises their overhead requirements. Note that we require use of the unoptimised, cylindrisation-based, protocols when compiling arbitrary logical \textsc{CZ} circuits, as in the logical \textsc{Cnot} cases. This is discussed further in \cref{app: logical two qubit circuits}, and is an advantage of our protocols over the pre-existing ones~\cite{sahay2026faulttolerant, Sahay2026} for use in a toric code architecture.
\subsection{\label{sec:SWAPGate}SWAP gates}
An intra-code logical \textsc{Swap} gate can be achieved on both the unrotated and rotated toric code by rotating the qubit patch by $\pi /2$, physically or in software. Logical \textsc{Swap} gates can be achieved between qubits in different patches by cylindrising each toric code, swapping cylindrical patches and re-cylindrising. For the re-cylindrisation to be possible, each cylinder with X-type boundaries must be paired with a Z-type boundary cylinder. Despite this constraint, it remains possible to perform arbitrary logical \textsc{Swap} circuits on an arbitrary number of toric code blocks by carefully choosing the initial cylindrisation. This is discussed in more detail in \cref{app: logical two qubit circuits}.

\section{\label{sec:nonCliff}Toric code logic: Non-Clifford logic}

\begin{figure*}
    \centering
    \includegraphics[width=\textwidth]{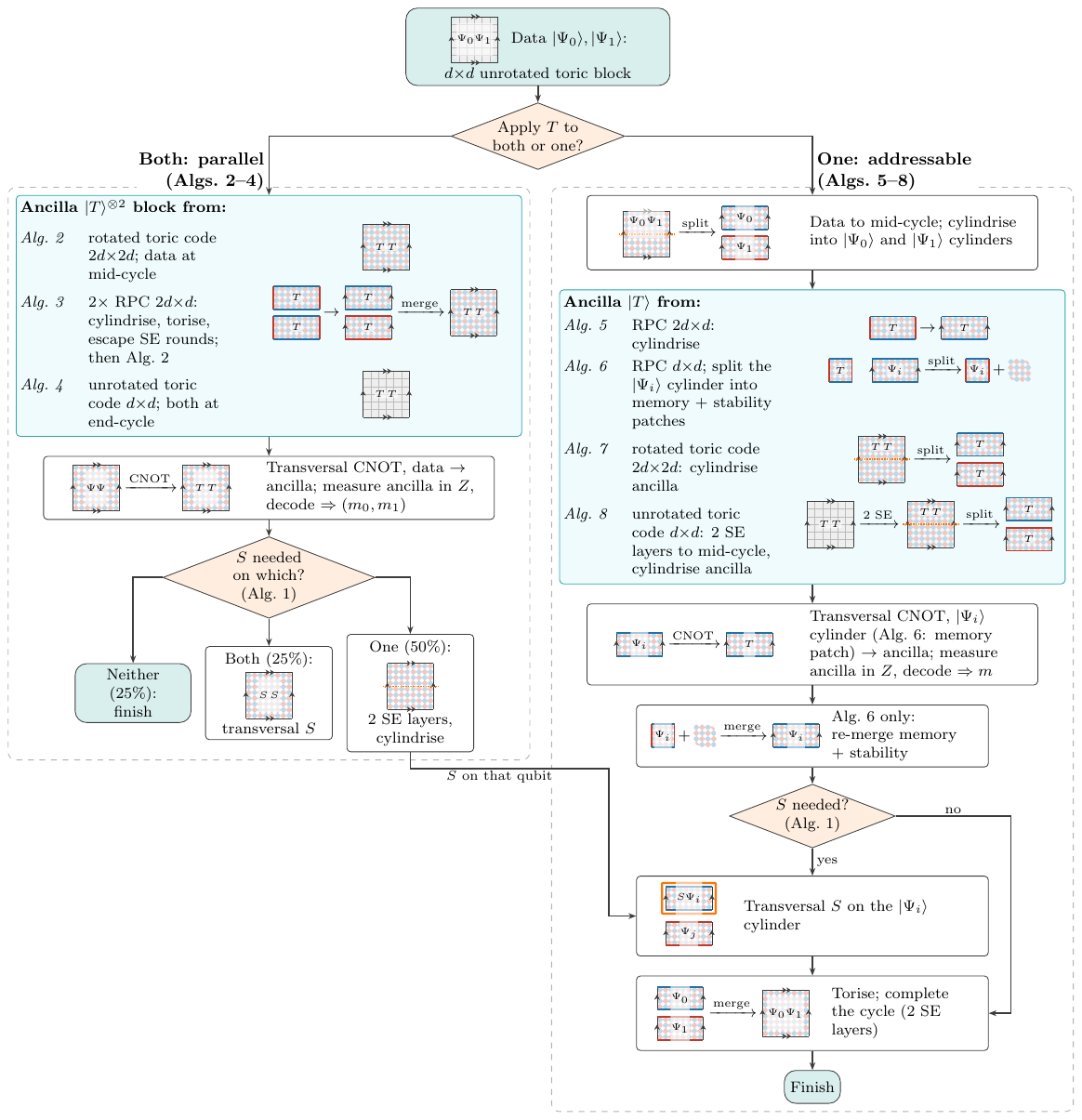}
    \caption{Decision flowchart for the \textsc{T} gate teleportation protocols of \crefrange{alg:SCorrection}{alg:AddrUnrotToric} (\cref{app:InjectionProtocols}). The data block is a $d\times d$ unrotated toric code. Left: parallel teleportation onto both logical qubits (\crefrange{alg:ParRotToric}{alg:ParUnrotToric}), which differ only in how the ancilla $\ket{T}^{\otimes 2}$ block is prepared. After the transversal \textsc{Cnot} and the $Z$-basis measurement of the ancilla, the \textsc{S} correction (\cref{alg:SCorrection}) either finishes the protocol with no correction (25\% of cases) or a transversal \textsc{S} on the whole block (25\%), or, for an \textsc{S} correction on exactly one qubit (50\%), joins the addressable branch's correction steps. Right: addressable teleportation onto one logical qubit (\crefrange{alg:AddrSurfaceCyl}{alg:AddrUnrotToric}), in which the data block is first split into its $\ket{\Psi}_1$ and $\ket{\Psi}_2$ cylinders and the algorithms differ in the ancilla prepared; the corrected cylinders are then re-merged (torised) and the syndrome extraction (SE) cycle is completed with two SE layers, returning to the $d\times d$ unrotated toric code.}
    \label{fig:injection_flowchart}
\end{figure*}

In \cref{sec:Cliff}, we developed a full suite of addressable Clifford gates for the toric code. To complete a universal gate set, we focus on the \textsc{T} gate via transversal teleportation. First, in \cref{sec:TgateTele} we describe a teleportation protocol between a cultivated $\ket{T}$ state encoded in a variant within the surface code family and a target qubit encoded in the toric code. Then, in \cref{sec:MagicStateCultiv} we discuss several approaches to magic state generation via cultivation, including two new methods that produce two $\ket{T}$ states encoded directly in the toric code, without surface code escape.

\subsection{\label{sec:TgateTele}T gate via teleportation}

\begin{figure*}[t]
    \centering
    \begin{subfigure}[b]{0.32\textwidth}
        \centering
        \includegraphics[width=\linewidth]{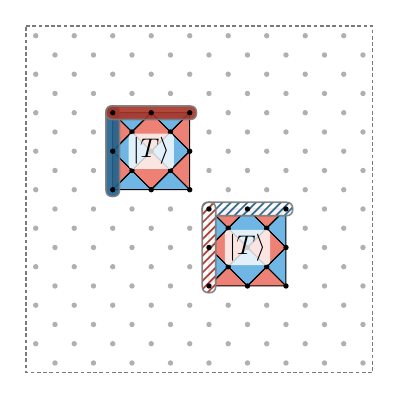}
        \caption{}
        \label{fig:direct_to_toric_diagram_patches}
    \end{subfigure}
    \hfill
    \begin{subfigure}[b]{0.32\textwidth}
        \centering
        \includegraphics[width=\linewidth]{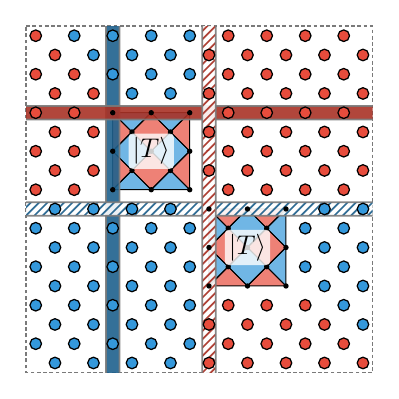}
        \caption{}
        \label{fig:direct_to_toric_diagram_initialisation}
    \end{subfigure}
    \hfill
    \begin{subfigure}[b]{0.32\textwidth}
        \centering
        \includegraphics[width=\linewidth]{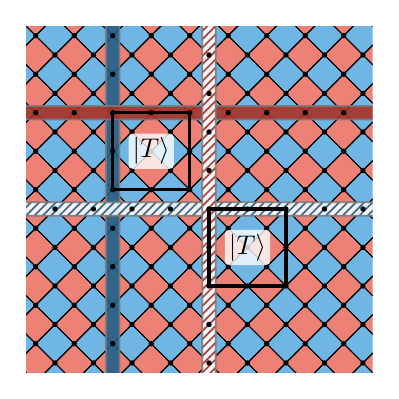}
        \caption{}
        \label{fig:direct_to_toric_diagram_toric}
    \end{subfigure}
    \caption{Unrotated toric code cultivation for $d_1 = 3$.
    Red (blue) plaquettes are $X$ ($Z$) stabilisers, and bars mark the $X$ ($Z$) logical operator of each $\ket{T}$ state, which cross at its injection qubit.
    (a) After fold-transversal cultivation, each $\ket{T}$ state is encoded in a $d = 3$ unrotated planar code.
    (b) Escape: every other data qubit of the toric code is initialised in a single layer, in $\ket{+}$ (red) or $\ket{0}$ (blue), so that each patch's $X$ ($Z$) logical extends through qubits initialised in its own basis.
    (c) The stabilisers of the final unrotated toric code are then measured.}
    \label{fig:direct_to_toric_diagram}
\end{figure*}

A popular proposal for teleporting \textsc{T} gates into code blocks encoding multiple logical qubits is to cultivate $\ket{T}$ states into $[[n,1,d]]$ code blocks~\cite{gidney2024magicstatecultivationgrowing, Sahay2026b, Vaknin2026, Chen2025}. In architectures based on high-rate codes, the approach to perform a \textsc{T} gate is to prepare a magic state in an auxiliary $[[n,1,d]]$ code and then teleport into the computational code block via surgery~\cite{Bravyi2024,Yoder2025,Cohen2022,Cross2025}. This reduces the qubit efficiency of the architecture, and commonly introduces an $\mathcal{O}(d)$ time overhead.

Transversal \textsc{T} gate teleportation has two variants (see \cref{fig:injection_flowchart}): (i) \emph{addressable teleportation} which uses existing cultivation schemes to prepare a $\ket{T}$ state in a planar code and teleports a \textsc{T} gate into a single logical qubit of the toric code in a transversal manner~\cite{GuernutVuillot2024}, or (ii) \emph{parallelised teleportation} which involves cultivating two $\ket{T}$ states directly into a toric code block via a dedicated protocol and teleporting two \textsc{T} gates to a second code block by applying a global transversal \textsc{Cnot}. 
Although the former is non-trivial because the two code blocks are of different codes, we propose a solution that exploits the cylindrisation technique discussed in \cref{sec:Cylinderise}. For the latter, we develop an efficient scheme to cultivate $\ket{T}$ states directly into the toric code, as presented in \cref{sec:MagicStateCultiv}. 
An optimal \textsc{T} gate protocol should minimise qubit overhead and circuit depth while maintaining strong logical performance.
The cylindrisation technique and the new cultivation schemes set two relevant design axes for optimal \textsc{T} gate teleportation.
The first design axis deals with the target of the teleportation processes, specifically whether the \textsc{T} gate is applied addressably or in parallel. 
The second design axis deals with the $\ket{T}$ state resource, and the code into which it is cultivated.
The protocols detailed in \cref{app:InjectionProtocols} use the novel cylindrisation technique along with our magic state cultivation methods to tune teleportation protocols along these two axes. 
We expand on these design considerations in the remainder of the section.

We start with the first design axis. We consider two operating modes for \textsc{T} gate performance in the toric code. In the \emph{addressable} mode, a single logical qubit in a toric block is acted upon while the other logical qubit idles. In the \emph{parallelised} mode, the two logical qubits are acted on simultaneously, so that a single teleportation step implements $\textsc{T}\otimes \textsc{T}$ on the two qubits. The parallelised mode is natural in toric architectures where the algorithmic compilation parallelises shots intra-code, i.e., both logical qubits in a block undergo the same circuit, since it reduces teleportation circuit depth by requiring a simpler synchronisation between logical qubits. The addressable mode trades this efficiency for additional flexibility when the algorithm requires applying \textsc{T} gates to only one of the two logical qubits. Additional discussion on the trade-offs in compilation can be found in \cref{sec:OverheadAndAlg}.

The second design axis is the encoding of the resource magic state. We consider three representative outputs: (i) a $\ket{T}$ state encoded in an RPC, (ii) two $\ket{T}$ states encoded directly in the two logical qubits of a toric code, and (iii) two $\ket{T}$ states encoded directly in the two logical qubits of a rotated toric code. These cultivation procedures differ in logical performance, spacetime overhead and decoding requirements. The protocols in \cref{app:InjectionProtocols} implement transversal \textsc{T} gate teleportation for each of these resource types, into one or two toric code target logical qubits, by matching code type and distance. The key ingredient, as discussed in depth in \cref{sec:Cylinderise}, is to use the fact that the rotated and unrotated versions of the surface and toric codes admit distinct but compatible \emph{end-cycle} and \emph{mid-cycle} descriptions~\cite{McEwen2023}. Specifically, by (i) splitting and merging code geometries using the approach of \cref{sec:Cylinderise} and (ii) synchronising the data block and ancilla resource so that the transversal entangling layer is applied when both are in compatible cycle phases, one can realise the required logical interaction with minimal disruption to ongoing syndrome extraction and with only a modest constant increase in circuit depth. We therefore circumvent the need for $\mathcal{O}(d)$ rounds from surgery-based teleportation.

From an architectural perspective, the resulting design space is therefore captured by two parameters: (i) addressable versus parallelised teleportation, and (ii) the factory's native encoding of the $\ket{T}$ resource. The protocols differ in circuit synchronisation constraints, stemming from the need to ensure code compatibility during the transversal entangling operation, but they share the same underlying structure as a standard gate teleportation circuit.

\subsection{\label{sec:MagicStateCultiv}Magic state cultivation}
\begin{figure*}[t]
    \centering
    \renewcommand{\thesubfigure}{\roman{subfigure}}
    (a) \textit{Without a stability patch}\\[2pt]
    \begin{subfigure}[b]{0.24\textwidth}
        \centering
        \includegraphics[width=\linewidth]{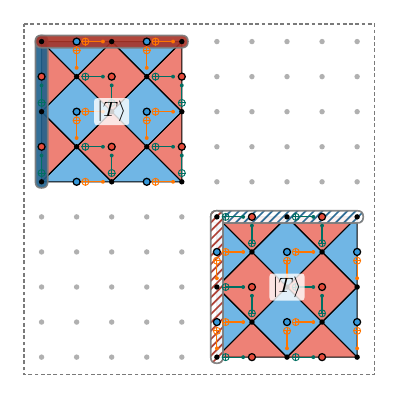}
        \caption{}
        \label{fig:torise_to_rotated_without_patch_diagram_patches}
    \end{subfigure}
    \hfill
    \begin{subfigure}[b]{0.24\textwidth}
        \centering
        \includegraphics[width=\linewidth]{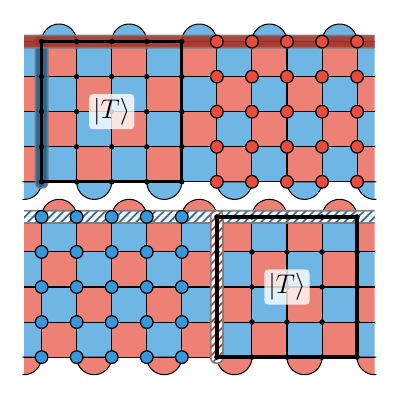}
        \caption{}
        \label{fig:torise_to_rotated_without_patch_diagram_cylinders}
    \end{subfigure}
    \hfill
    \begin{subfigure}[b]{0.24\textwidth}
        \centering
        \includegraphics[width=\linewidth]{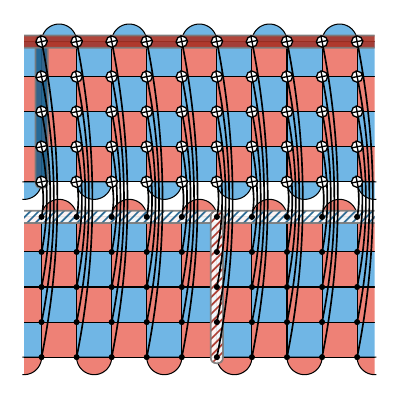}
        \caption{}
        \label{fig:torise_to_rotated_without_patch_diagram_torisation}
    \end{subfigure}
    \hfill
    \begin{subfigure}[b]{0.24\textwidth}
        \centering
        \includegraphics[width=\linewidth]{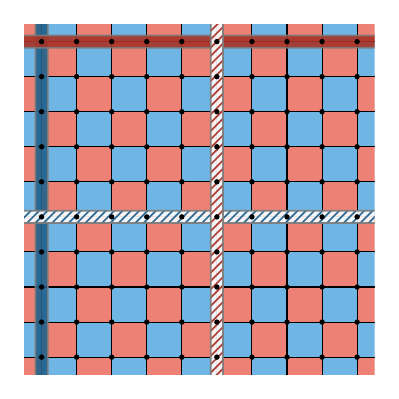}
        \caption{}
        \label{fig:torise_to_rotated_without_patch_diagram_toric}
    \end{subfigure}
    \\[6pt]
    (b) \textit{With a stability patch}\\[2pt]
    \setcounter{subfigure}{0}
    \begin{subfigure}[b]{0.24\textwidth}
        \centering
        \includegraphics[width=\linewidth]{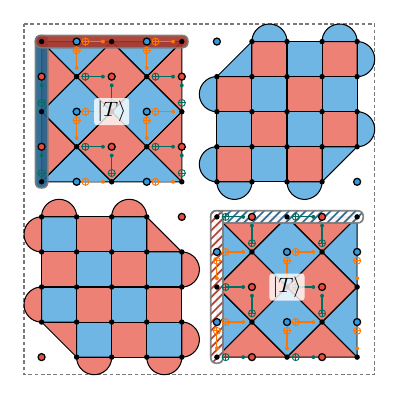}
        \caption{}
        \label{fig:torise_to_rotated_with_patch_diagram_patches}
    \end{subfigure}
    \hfill
    \begin{subfigure}[b]{0.24\textwidth}
        \centering
        \includegraphics[width=\linewidth]{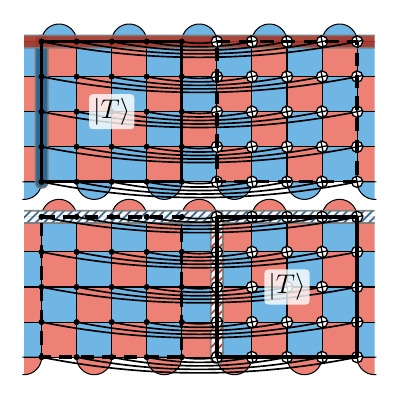}
        \caption{}
        \label{fig:torise_to_rotated_with_patch_diagram_cylinders}
    \end{subfigure}
    \hfill
    \begin{subfigure}[b]{0.24\textwidth}
        \centering
        \includegraphics[width=\linewidth]{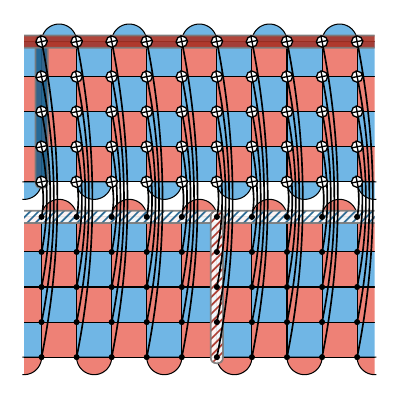}
        \caption{}
        \label{fig:torise_to_rotated_with_patch_diagram_torisation}
    \end{subfigure}
    \hfill
    \begin{subfigure}[b]{0.24\textwidth}
        \centering
        \includegraphics[width=\linewidth]{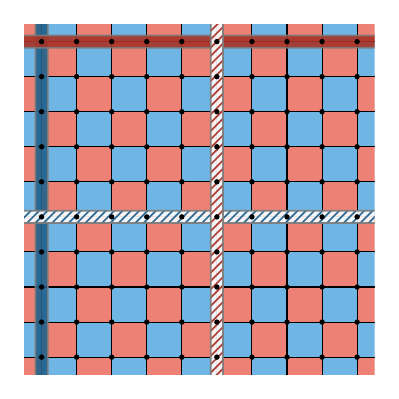}
        \caption{}
        \label{fig:torise_to_rotated_with_patch_diagram_toric}
    \end{subfigure}
    \caption{Rotated toric code cultivation for $d_1 = 3$, (a) without and (b) with a stability patch.
    (a.i) The two cultivated $d = 3$ unrotated planar codes sit in opposite quadrants of the footprint of the final $10 \times 10$ rotated toric code. Two syndrome extraction gates grow each patch unitarily into a $d = 5$ RPC.
    (a.ii) Each grown patch becomes part of a rotated cylindrical code, by initialising the cylinder's remaining data qubits as shown.
    (a.iii) The torisation layer applies a \textsc{Cnot} from the lower cylinder (control) to the upper cylinder.
    (a.iv) The final rotated toric code.
    (b.i) With a stability patch, two $d = 5$ rotated stability patches are measured for $2 d_{\textrm{UnRot}} = 10$ rounds alongside cultivation.
    (b.ii) A reflection-fold \textsc{Cnot} layer joins each grown patch to its stability patch, forming the two rotated cylindrical codes.
    (b.iii) Torisation and (b.iv) the final rotated toric code, as in (a.iii) and (a.iv).}
    \label{fig:torise_to_rotated_diagram}
\end{figure*}
\begin{figure*}[t]
    \centering
    \begin{subfigure}[t]{0.49\textwidth}
        \centering
        \includegraphics[width=\linewidth]{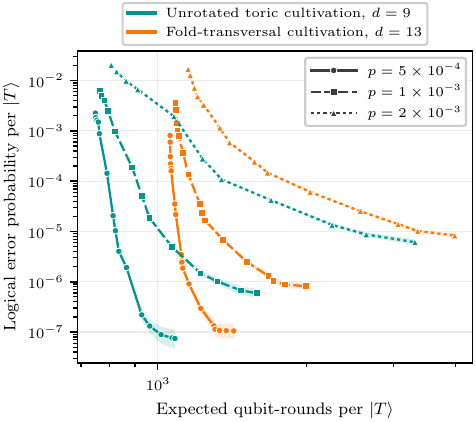}
        \caption{Unrotated toric code, $f = 3$}
        \label{fig:direct_to_toric_1_round}
    \end{subfigure}
    \hfill
    \begin{subfigure}[t]{0.49\textwidth}
        \centering
        \includegraphics[width=\linewidth]{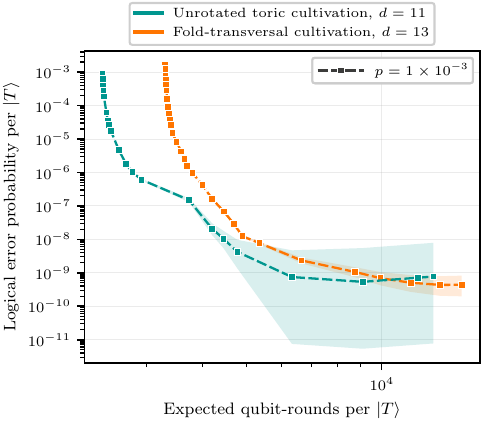}
        \caption{Unrotated toric code, $f = 5$}
        \label{fig:direct_to_toric_2_round}
    \end{subfigure}

    \vspace{0.5em}
    \begin{subfigure}[t]{0.49\textwidth}
        \centering
        \includegraphics[width=\linewidth]{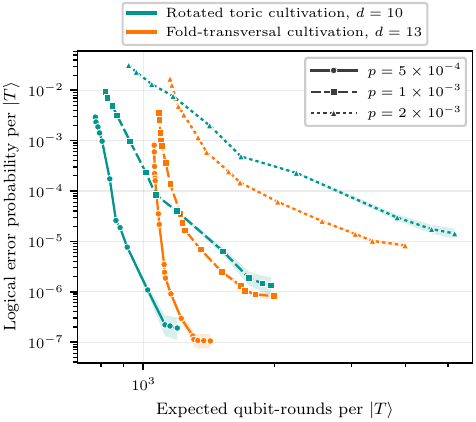}
        \caption{Rotated toric code, no stability patch, $f = 3$}
        \label{fig:torise_to_rotated_without_patch_1_round}
    \end{subfigure}
    \hfill
    \begin{subfigure}[t]{0.49\textwidth}
        \centering
        \includegraphics[width=\linewidth]{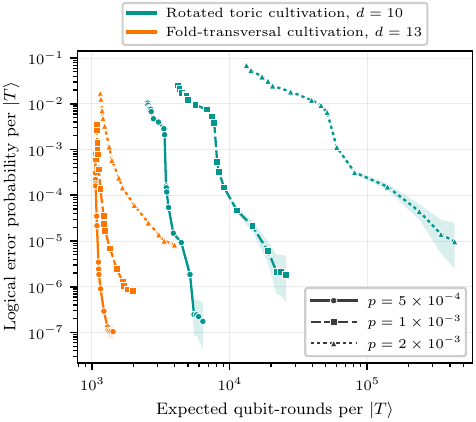}
        \caption{Rotated toric code, stability patch, $f = 3$}
        \label{fig:torise_to_rotated_with_patch_1_round}
    \end{subfigure}
    \caption{Logical error probability per output $\ket{T}$ state versus the expected spacetime cost of producing it, in qubit-rounds per output $\ket{T}$ including restarts after postselection.
    Each panel compares toric code cultivation (green) with fold-transversal cultivation into a $d = 13$ RPC with hook injection at the same fault distance $f$ (orange; data of Ref.~\cite{Sahay2026b}).
    Simulation details are given in \cref{app:cultivation_sim_details}.}
    \label{fig:cultivation_results}
\end{figure*}

As discussed above, in a toric code architecture it is natural to design a method of cultivating two $\ket{T}$ states into a toric code block.
Here, we discuss two methods for $\ket{T}$-state cultivation that prepare two $\ket{T}$ states into either the unrotated or rotated toric code.
Both schemes for cultivation rely upon the fold-symmetry of the unrotated surface code, which allows for the check circuit of magic state cultivation to be performed fold-transversally as presented in Ref.~\cite{Sahay2026b}, which we will refer to as surface code cultivation.
In our schemes, we perform two fold-transversal surface code cultivation circuits simultaneously, and escape both circuits into the same toric code.
The fault distance of the scheme, $f$, denotes the distance to which the state has been checked; an $f = 3$ cultivated state can be expanded and checked at $f = 5$ to improve logical error probability at the cost of more postselected shots.

For completeness, we will review the steps of fold-transversal surface code cultivation presented here:
\begin{enumerate}
    \item Inject a noisy $\ket{T}$ state into a $d = 3$ RPC patch. In all results simulated here, we use hook injection~\cite{Gidney2023b}, although other injection protocols are possible.
    \item Perform two entangling gates of the syndrome extraction cycle to transition to the mid-cycle of the RPC. This is an ancilla-free unrotated surface code~\cite{McEwen2023}.
    \item Implement the (three-qubit GHZ-controlled) $\textsc{H}_{XZ}$ check circuit~\cite{gidney2024magicstatecultivationgrowing,Sahay2026b} twice.
    \item Initialise fresh ancilla qubits to measure the stabilisers of the $d = 3$ unrotated surface code.
    \item (Optional, $f = 5$ cultivation) Unitarily grow the $d = 3$ unrotated surface code to a $d = 5$ RPC.
    \item (Optional, $f = 5$ cultivation) Perform two syndrome extraction gates to transition to the mid-cycle of the $d = 5$ unrotated code.
    \item (Optional, $f = 5$ cultivation) Implement the (five-qubit GHZ-controlled) $\textsc{H}_{XZ}$ check circuit twice.
    \item (Optional, $f = 5$ cultivation) Initialise fresh ancilla qubits to measure the stabilisers of the $d = 5$ unrotated surface code.
\end{enumerate}
All of the steps covered above are postselected on any non-trivial syndrome, so the encoded state is protected by error detection, with a logical error probability of approximately $p^{d_1}$~\cite{gidney2024magicstatecultivationgrowing}, where $d_1$ is five if $f = 5$ cultivation is performed, and three otherwise.
To be used as part of a calculation, the encoded state must be transitioned to an error-correcting code, which protects it with a logical error probability of approximately $p^{\frac{d_2 + 1}{2}}$; this transition is called the escape stage~\cite{gidney2024magicstatecultivationgrowing}.
We also have a lower bound for the value of $d_2$~\cite{gidney2024magicstatecultivationgrowing}:
\begin{equation}
    d_2 \geq 2 d_1 - 1.
\end{equation}
We then perform $r$ rounds of syndrome extraction on the larger code, which is used to calculate the complementary gap~\cite{Gidney2023c}.
This is the difference between the weight of the chosen logical correction and that of a solution forced to the other correction~\cite{Gidney2023c,Bombin2024}; if the difference is large, the decoder is confident about the result; otherwise, the protocol is restarted.
The decoding and the remaining simulation details are given in \cref{app:cultivation_sim_details}.

Increasing the gap threshold, i.e., postselecting on states only where the decoder has a higher degree of confidence, decreases the logical error probability of the returned state, at the cost of additional retries~\cite{Gidney2023c,Bombin2024}.

Note that the actual fault distance of the $f = 5$ circuit is four, also discussed in Ref.~\cite{Sahay2026b};  we found that adding additional syndrome extraction to increase the fault distance increases the number of postselected detectors without any improvement in the logical error probability under gap postselection.

For the two toric code cultivation methods presented here, we require two states prepared into the unrotated planar code using fold-transversal cultivation.
The two patches are prepared in exactly the same way, with the only difference being the background lattice (either the X or Z stabiliser placed in the top-left corner) of each patch.
Once two independent fold-transversal cultivation schemes have reached step 4 (resp. 8) above, we have a magic state encoded into a $d = 3$ (resp. $d = 5$) unrotated planar code.
We now describe two separate escape strategies that end with magic states encoded in the unrotated or rotated toric code.
The initial placement of the unrotated planar code patches also depends upon the scheme chosen, which we will describe in the next two subsections.

\subsubsection{Unrotated toric code cultivation}

In unrotated toric code cultivation, the two patches are located so that the top-left data qubit of the bottom-right patch and the bottom-right data qubit of the top-left patch are located on the same stabiliser in the final toric code.
With this placement and the background lattice change, the X (Z) logical of both patches extends into the same top-right (bottom-left) quadrant of the final code.
This means all data qubits in those segments can be initialised into the correct logical basis, and we can begin measuring stabilisers of the final code.
These stabilisers are error-corrected, and we calculate the complementary gap of the escape rounds to postselect the final state.
\Cref{fig:direct_to_toric_diagram} shows the construction for $d_1 = 3$, as simulated.

\Cref{fig:direct_to_toric_1_round} shows the logical error probability for a single round of unrotated toric cultivation, compared to the logical error probability of preparing two magic states and ending in two independent RPCs, as in Ref.~\cite{Sahay2026b}.
The final code distance of toric and surface cultivation is different as we choose the toric code distance, $d = 9$, such that the LER of the toric code is comparable to the RPC at $d = 13$, the final distance simulated in Ref.~\cite{Sahay2026b}; this\footnote{On \cref{plot: memory toric vs planar}, unrotated planar, rotated planar and unrotated toric points begin at $d = 3$, rotated toric begins at $d = 4$.} can be seen from \cref{plot: memory toric vs planar}.
We see that the qubit volume cost of toric cultivation is lower than two surface code cultivated states for a given physical error rate.
The lowest logical error probability found at $p = 10^{-3}$ physical error rate is $\num{5.9e-7}$, lower than the fold-transversal variant.
The compilation of Shor's algorithm for RSA-2048 in Ref.~\cite{Zhou2025} requires a cultivation error probability of $\num{7.7e-7}$.
In that paper they assume that $f = 5$ cultivation is required, but using the toric cultivation scheme described here only $f = 3$ cultivation is required, which is an order of magnitude volume saving for cultivated $\ket{T}$ states.

\Cref{fig:direct_to_toric_2_round} shows the logical error probability for $f = 5$ unrotated toric cultivation, again compared to preparing two magic states using fold-transversal cultivation~\cite{Sahay2026b}.
For this physical noise level (the only one available in the shared data), toric cultivation again has a lower expected volume than surface code cultivation.

\subsubsection{Rotated toric code cultivation}
To end in a rotated toric code, we use the cylindrisation and torisation techniques described in \cref{sec:Cylinderise}.
There are two variations on this technique, one with a stability patch and one without.

We again begin with two independent patches of unrotated planar code, encoded with a $\ket{T}$ state.
Via unitary growth~\cite{Sahay2026b}, two entangling layers of the syndrome extraction cycle return the RPC of distance $d_{\textrm{UnRot}} = 2d_{1} - 1$.
Each state is transformed into a rotated cylindrical code of size $d_{\textrm{UnRot}} \times 2d_{\textrm{UnRot}}$.
In the variant without a stability patch, the additional data qubits of the cylindrical code are initialised in the basis of the logical string to be extended, and torisation gates are applied on both patches.
In the variant with a stability patch, the unfolding cylindrisation \textsc{Cnot} gates are applied between a rotated stability patch and the RPC.
Torisation \textsc{Cnot} gates are then applied between the two cylindrical codes to unfold them into the final rotated toric code of size $2d_{\textrm{UnRot}} \times 2d_{\textrm{UnRot}}$.
Note that the final distance is fixed as $2 d_{\textrm{UnRot}} = 2(2d_1 - 1)$, unlike unrotated toric cultivation.
Stabilisers of the rotated toric code are measured and gap postselection is performed on this state.
\Cref{fig:torise_to_rotated_diagram} shows the two variants for $d_1 = 3$, as simulated.

\Cref{fig:torise_to_rotated_without_patch_1_round} compares the qubit volume of rotated toric cultivation to two states prepared using the fold-transversal cultivation method of Ref.~\cite{Sahay2026b}.
The choice of toric cultivation or fold-transversal cultivation in this case is dependent upon the noise level of the device being used: at lower noise levels, toric cultivation is better, and it is much worse at higher noise levels.

The rationale for using a stability patch in place of initialising data qubits is to reduce the postselection cost; the stability patch protects a null-logical qubit quantum state over time~\cite{Gidney2022e} and by performing syndrome extraction on the stability patch for $2d_{\textrm{UnRot}}$ rounds, we achieve the same rate of error suppression as the final code without postselection.
The stability patch is of size $d_{\textrm{UnRot}} \times d_{\textrm{UnRot}}$, and as $2d_{\textrm{UnRot}}$ is larger than the number of rounds required for cultivation, the stability patch is initialised ahead of the cultivation patch.
In architectures with freely movable qubits we envisage a ``factory'' of stability patches that can be paired with cultivated planar code patches that pass postselection to reduce the overall quantum volume required.
However, as seen in \cref{fig:torise_to_rotated_with_patch_1_round}, this addition does not lead to better performance as the spacetime volume occupied by the stability patch for the additional initial rounds overcomes the postselection reduction.

In \cref{app:postselection_cost_toric_msc}, we discuss the postselection cost of these schemes when compared to independently cultivating two states in an RPC.
\section{\label{sec:intraPar}Architectures for the toric code}
The results presented above give a universal, fault-tolerant gate set. Although the toric code encodes two logical qubits per code block, it retains the simplicity of the surface code: it admits graph-based decoding, has low-weight stabiliser generators, and encodes only a small number of logical qubits per block. It is therefore natural to build a toric code architecture by adapting surface code design principles, in particular by arranging qubits so stabiliser measurements utilise just nearest- and next-nearest-neighbour connectivity. In this section, we argue that the toric code is particularly well suited to the transversal architecture developed for the surface code~\cite{Zhou2025}, while offering improved spacetime overhead.

\subsection{Layout and timescales}

\begin{figure}[h]
    \centering
    \includegraphics[width=\linewidth]{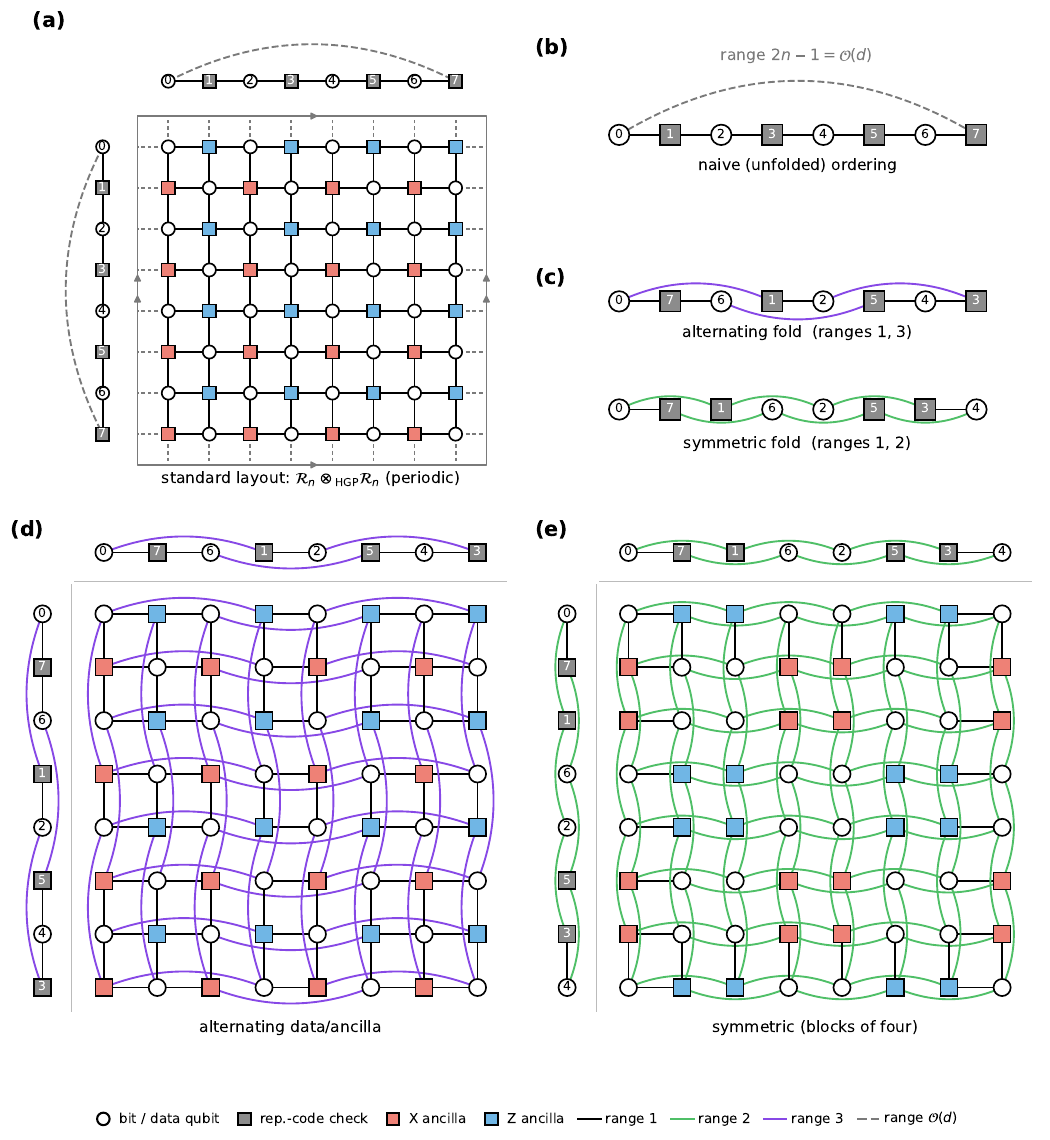}
    \caption{Folded toric code layouts from the hypergraph-product construction ($n=4$). Circles: bits/data qubits; grey squares: repetition-code checks; red/blue squares: $X$/$Z$ ancillas. Edge colour gives interaction range: 1 (black), 2 (green), 3 (purple), $\mathcal{O}(d)$ (grey dashed).
    (a) Toric code as the hypergraph product of two cyclic repetition codes, standard periodic layout.
    (b) Na\"ive 1D ordering of a cyclic repetition code.
    (c) Alternating and symmetric folds.
    (d), (e) Toric code layouts from the alternating and symmetric folds, respectively.}
    \label{fig:fold}

\end{figure}

A direct 2D embedding of the toric code cannot realise purely nearest-neighbour connectivity, because the periodic boundary conditions imply long-range interactions between opposite edges of the lattice (\cref{fig:fold}(a)). In a na\"ive embedding (e.g., reusing the standard surface code layout), these interactions span $\mathcal{O}(d)$ sites, so a shuttling architecture would require multiple shuttling steps, scaling with the code distance $d$, to complete a single round of syndrome extraction, substantially increasing the cycle time relative to a surface code implementation.

This overhead can be reduced to a small constant by adopting a \emph{folded} mapping between the toric code and the hardware layout. A generalised and systematic way to generate such folded layouts is to view the toric code as the hypergraph product~\cite{Tillich2014} of two cyclic repetition codes (\cref{fig:fold}(a)). In the trivial 1D ordering of a cyclic repetition code, with bits and checks alternating, all couplings are nearest-neighbour except the single edge closing the cycle, which spans $\mathcal{O}(d)$ sites, \cref{fig:fold}(b). Concretely, for each cyclic repetition code we choose a \emph{fold}, i.e., a permutation of its bits and checks that interleaves sites from opposite sides of the layout into a non-trivial 1D ordering, analogous to flattening the ring and zipping its two halves together. Under this relabelling, interactions that would otherwise span $\mathcal{O}(d)$ sites become couplings between qubits separated by only a constant number of positions, specifically nearest-, next-nearest-, or next-next-nearest neighbours, depending on the permutation; see \cref{fig:fold}(c).

Taking the hypergraph product of two folded repetition codes, with either identical or different permutations, yields a toric code layout compatible with near-local connectivity: every interaction is horizontal or vertical and inherits the range of the corresponding 1D coupling. Two layouts are of particular interest when minimising the required interaction range. First, if one enforces an alternating data/ancilla pattern as in the surface code, each bulk qubit requires two nearest-neighbour gates and two next-next-nearest-neighbour gates (\cref{fig:fold}(d)), where a few qubits near the edges of the grid require only nearest-neighbour gates. Second, a more symmetric layout (\cref{fig:fold}(e)) can be obtained, in which all bulk interactions are next-nearest-neighbour, where again only some qubits at the edges require nearest-neighbour connectivity. For even $d$, this construction groups qubits into $2\times 2$ blocks of a single type: data blocks alternate with ancilla blocks, and each ancilla block contains only $X$ or only $Z$ ancilla qubits.

Compared with folding the 2D lattice geometrically~\cite{poole2024,Moussa2016}, the hypergraph-product approach offers additional flexibility. Since the two product codes are permuted independently, the interaction range can be chosen separately along each axis, for example to match hardware in which transport cost is different along the two planar directions~\cite{Malinowski2023}. More generally, the 2D layout inherits the connectivity requirements of the 1D ordering of each code's Tanner graph, so the same reasoning applies to hypergraph product codes stemming from other classical codes.

The key outcome is that, for syndrome extraction, the maximum required interaction range is bounded by a constant independent of $d$ (three sites for the alternating layout and two for the symmetric one). Consequently, the shuttling overhead does not grow with the code distance.

To our knowledge, this permutation-based route to bounding toric code connectivity has not been treated explicitly in the QEC literature; however, related ideas appear in proposals for quantum low-density parity-check (qLDPC) codes with toric-like embeddings. For example, one can geometrically fold the torus and then perform a numerical layout search to bound the maximum Euclidean interaction distance, as was done for the gross code~\cite{Bravyi2024} in a construction targeting neutral-atom hardware with long-range gates~\cite{poole2024}. Similarly, the trapped-ion ``Walking Cat'' architecture~\cite{tripier2026} exploits the cyclic structure of the code for shuttling: in a 1D layout this still requires long-range transport, but opening the cyclic structure into a 2D layout makes shuttling efficient while retaining partial locality.

Without committing to a specific hardware implementation, and assuming the symmetric layout, the amount of shuttling required per round of syndrome extraction approximately doubles relative to a surface code cycle. We consider two illustrative atomic, molecular and optical (AMO) hardware case studies to quantify the impact on the syndrome extraction timescale.

For neutral atoms, Ref.~\cite{Zhou2025} provides a simple estimate for shuttling latencies. Using their parameters, a single shuttling step in a surface code syndrome extraction schedule takes $93\,\mu\mathrm{s}$, while the corresponding step in the folded toric code schedule takes $132\,\mu\mathrm{s}$. Using the same step counts and gate/measurement assumptions as in Ref.~\cite{Zhou2025}, and combining these shuttling times with their assumed $1\,\mu\mathrm{s}$ two-qubit gate time and $500\,\mu\mathrm{s}$ measurement time yields a surface code cycle time of $878\,\mu\mathrm{s}$ (reported as $\sim 1\,\mathrm{ms}$ in Ref.~\cite{Zhou2025}). Under the same assumptions, the folded toric code cycle time is $1032\,\mu\mathrm{s}$, i.e., an $18\%$ increase.

Next, we consider trapped-ion parameters, as presented in the ``Walking Cat'' architecture~\cite{tripier2026}. While the surface and toric codes are not discussed in that work, we can use their detailed modelling of timescales to estimate relevant values. They assume that gates, resets, and measurements each take $200\,\mu\mathrm{s}$, while shuttling between adjacent sites is much faster, with a timescale of $10\,\mu\mathrm{s}$. For syndrome extraction in the surface and toric codes, without committing to a specific routing scheme, we assume five shuttling steps are needed for an ancilla qubit to move from the optical zone (for reset), past four data-qubit sites where two-qubit gates are applied, and back to the optical zone for measurement. The resulting surface code syndrome extraction time would amount to $1250\,\mu\mathrm{s}$, whereas the folded toric code would be only $4\%$ longer, about $1300\,\mu\mathrm{s}$. Therefore, based on current hardware parameters, the folded toric code incurs only a minimal increase in the QEC clock cycle in AMO devices.

Turning to logical gate implementation, the gate circuits in the previous sections can be decomposed into (i) the cylindrisation circuit and (ii) the fold-transversal gate circuit. By aligning the cylindrisation symmetry axis with the fold axis, cylindrisation requires only nearest-neighbour connectivity and therefore incurs negligible additional shuttling cost. In contrast, the fold-transversal gate circuits can require shuttling over $\mathcal{O}(d)$ sites comparable to the maximal shuttling required for RPC transversal logic circuits. Alternatively, the optimised circuits also incur $\mathcal{O}(d)$ shuttling, see \cref{fig: S gate optimised}, and \cref{fig: intra CNOT optimised}. Overall, the permuted layout keeps both the QEC cycle time and the logical gate time broadly similar to the surface code case, up to small constant factors.

\subsection{Overhead and algorithmic compilation\label{sec:OverheadAndAlg}}

Having established that the relevant QEC primitive timescales of the surface and toric code are similar, we now focus on overhead. \Cref{plot: memory toric vs planar} shows that, at fixed target logical error rate, the toric code achieves the same performance with roughly half as many physical qubits per logical qubit as the RPC. Put differently, for code blocks of comparable physical size, the toric code block delivers twice the number of logical qubits.

One possible strategy is to treat the two logical qubits within each toric code block independently, thereby reducing the number of required code blocks (and hence the total qubit count) by about a factor of two. The trade-off is additional complexity at the compilation layer. Because Clifford operations are applied during the mid-cycle state of syndrome extraction, the logical circuits assigned to the two qubits in a given block should be synchronised; otherwise, one qubit may undergo addressable logic while the other idles, accumulating additional noise and potentially reducing time efficiency. This issue applies more generally to codes with $k>1$ logical qubits per block. A quantitative resource estimate for a benchmark algorithm (e.g., 2048-bit RSA factoring via Shor's algorithm~\cite{Shor1995,Gidney2021,Gidney2025}) therefore requires optimised, architecture-aware compilation. We leave this as an interesting direction for future work.

An alternative strategy, which we refer to as intra-code logical SIMD (single-instruction multiple-data), is to treat the two logical qubits in a single toric code block as two independent shots of the same algorithm. This is well suited to probabilistic quantum algorithms that require many shots to estimate an output statistic, such as the 2048-bit RSA factoring approach developed in Ref.~\cite{Gidney2025}.

This suggests a straightforward comparison against transversal logic based RPC compilation studies such as Ref.~\cite{Zhou2025}. For algorithms with an expected number of multiple shots to reach a target statistical accuracy, intra-code logical SIMD should yield an $\sim 2\times$ improvement in shot throughput by executing two independent shots per toric code block, and hence a $\sim 2\times$ reduction in expected wall-clock time. However, the benchmark in Ref.~\cite{Zhou2025} is single-shot and therefore does not expose this benefit. A fully consistent end-to-end resource estimation would therefore require a new compilation study that targets a 2048-bit RSA factoring multi-shot workload~\cite{Gidney2025} under transversal logic compilation assumptions.
We leave this for future work. 

\section{\label{sec:conclusion}Summary and outlook}
In this work, we have developed a framework for universal fault-tolerant computation with the toric code based on transversal logic, combining distance-preserving addressable Clifford operations with magic state cultivation and transversal gate teleportation. The central ingredient is cylindrisation, which allows the two logical qubits of a toric code block to be addressed independently without reducing the code distance. Our circuit-level simulations show that the resulting logical operations consistently outperform their RPC counterparts in qubit efficiency and are competitive with existing toric code constructions. We have further introduced protocols for cultivating two magic states directly into a toric code block, rotated or unrotated, achieving lower logical error probabilities and spacetime costs than existing surface code cultivation schemes for unrotated toric cultivation. Together with the transversal Clifford operations available to the toric code, these results provide a universal gate set that combines the advantages of parallel operations with the flexibility of individual logical qubit addressability. 

Cylindrisation of multiple toric code blocks allows arbitrary logical circuits to be compiled
efficiently, with each layer of logic applied within one or two layers
(\cref{app: logical two qubit circuits}). For a given algorithm, further work is needed to compile
it onto toric code patches in a way that makes maximal use of the optimised gate layers. Two
considerations will set the time overhead of such compilations. The first is the number of memory
rounds required between successive layers of logic: with correlated decoding, only a constant
number of syndrome extraction rounds, rather than $\mathcal{O}(d)$, are needed between transversal
gates~\cite{Cain2024}. The second is the assignment of logical qubits to toric code blocks: a
well-chosen assignment keeps frequently interacting qubits within the same block where possible,
reducing the shuttling required for inter-code operations and hence the time overhead of the
compiled circuit. Benchmarking such algorithms will also require simulations that account for the
cost of this shuttling.

Our cylindrisation construction sits outside the circuit families covered by recent no-go theorems
on addressable logic~\cite{GuyotJaques2026, Koh2026}: it uses additional circuit layers and implements
addressable gates as a \textsc{Cnot}--gate--\textsc{Cnot} protocol. It also benefits from the low rate of the toric code,
$k/n = 1/d^2$, which means the constraints of those papers do not apply here.
We suspect that similar rate arguments would apply to any code admitting such internal \textsc{Cnot} maps,
and whether other codes, particularly high-rate qLDPC codes,
admit them is an open question. In codes without the distance doubling that the mid-cycle provides,
we would expect these maps to reduce the code distance. Distance is not the whole story, though:
for high-distance qLDPC codes, a modest loss of distance may still leave the logical error rate
well within acceptable bounds.

An interesting application of the Clifford operations developed here is the fault-tolerant preparation of the toric code logical $\ket{0}\ket{+}$ state. This state is required for the toric code adapter~\cite{swaroop2025}, which enables addressable logical \textsc{Cnot} gates between arbitrary logical qubits of qLDPC codes. The authors assume access to this encoded ancilla state, whose preparation is left as a separate step. Our cylindrisation protocol, followed by an addressable logical Hadamard, provides a fault-tolerant procedure for preparing precisely this state, thereby supplying the required ancilla for the toric code adapter construction. 

On the decoding side, further improvements to the decoding of transversal toric code logical operations remain an important direction for future work. In particular, the ghost and patience decoding protocols~\cite{Turner2026} enable scalable, windowed decoding of fast transversal logic in the surface code, including logical gate teleportation. Adapting these methods to the toric code, and accounting for the correlations introduced by its logical operations, requires further investigation. Such developments could enable efficient real-time decoding while retaining the reduced syndrome extraction overhead of transversal logic.

Throughout this work, we have noted that it would be interesting to develop a dedicated compilation of RSA-2048 for the toric code architecture with transversal logical gates. The closest benchmark to build upon, Ref.~\cite{Zhou2025}, is based on the 2019 windowed-arithmetic modular-exponentiation algorithm~\cite{Gidney2021}, rather than the more recent 2025 approximate residue arithmetic approach~\cite{Chevignard2025,Gidney2025}. While the latter reduces qubit overhead at the expense of additional runtime, it introduces a statistical component requiring multiple shots. These shots can be parallelised using the SIMD methodology described in this work, mitigating some of the runtime penalty. Combined with the higher encoding rate of the toric code and the order of magnitude improvement in cultivation spacetime cost, this may further reduce the overall qubit requirements. A dedicated compilation and resource analysis for the toric transversal architecture could therefore lead to substantially improved estimates relative to Ref.~\cite{Zhou2025}, potentially bringing utility-scale quantum computation closer than current projections suggest, even without invoking more complex qLDPC- and generalised surgery-based architectures.

Whilst finalising this work, we became aware of three independent studies~\cite{yu2026,butt2026,liu2026} that also investigate the preparation of magic states in codes encoding multiple logical qubits. These works develop different approaches for transferring independently cultivated magic states from $[[n,1,d]]$ codes into higher-rate qLDPC codes using code switching and logical teleportation without requiring lattice surgery. Together with our results, they extend the available methods for implementing non-Clifford logic in multi-logical-qubit codes. The approaches differ in their target codes, cultivation and escape protocols, and decoding and postselection strategies. In particular, our construction employs a complementary-gap decoder for the toric code. Our work focuses specifically on the toric code, combining direct cultivation of two magic states in a single code block with a framework for addressable Clifford operations and transversal non-Clifford gate teleportation.

\begin{acknowledgments}
We would like to thank our colleagues %
Setiawan, %
James Auger, %
Joan Camps, %
Alex Gunning, %
Jack O'Connor, %
Modesto Orozco-Ruiz, %
Marco Radaelli, %
Mark Walters, and %
Stasiu Wolanski %
for insightful discussions and help in the preparation of this manuscript.
We would like to thank all of our colleagues at Riverlane for creating a fruitful and engaging working environment.
\end{acknowledgments}

\bibliography{toric_logic}

\clearpage

\appendix
\crefalias{section}{appendix}
\crefalias{subsection}{appendix}

\section{\label{app: Entropic arguments}Entropic arguments for the toric code}
Traditionally, path-counting arguments~\cite{dennis2002topological} have been used to predict logical error rate performances of surface codes under memory, in particular between the rotated and unrotated surface codes~\cite{beverland2019entropy,orourke2025compare} and between rotated planar and rotated toric codes~\cite{fowler2013cyclic, beverland2019entropy, watson2014logical}. These arguments thus far considered code-capacity noise settings. We present a circuit-level numerical investigation, to complement the memory experiment results displayed in \cref{plot: memory toric vs planar}.

Previous work~\cite{dennis2002topological,watson2014logical,beverland2019entropy} approximated the logical error rate (LER) via the number of logical representatives, $n_L(d)$, of a distance-$d$ code as follows
\begin{equation}\label{eq: approx LER}
    \text{LER} \propto n_L(d)\cdot \binom{d}{d/2} \epsilon^{d/2}
\end{equation}
where $\epsilon$ is related to the physical noise of the system and the proportionality constant is dependent on the code family. More generally, $n_L(d)$ is equivalent to the number of minimum-weight paths restricted on a time-slice of a code-capacity detector error model (DEM). In this setting, $n_L(d) \propto d$ for unrotated planar and toric codes: the minimum-weight paths necessarily are straight lines across the code lattice. Contrastingly, $n_L(d)$ is exponential in $d$ for rotated planar and toric codes: minimum-weight paths can be deformed by stabiliser multiplication to other minimum-weight paths. 

If we were only to use the code-capacity path-counting arguments to approximate the LER by \cref{eq: approx LER}, we would conclude that the unrotated codes outperform the rotated codes as $d$ increases, irrespective of boundary type, since path counts would be linear in $d$ for unrotated codes and exponential for rotated ones. However, \cref{plot: memory toric vs planar} shows that the rotated toric code performs better than both unrotated codes.
\begin{figure}[h]
    \centering
    \includegraphics[width=\linewidth]{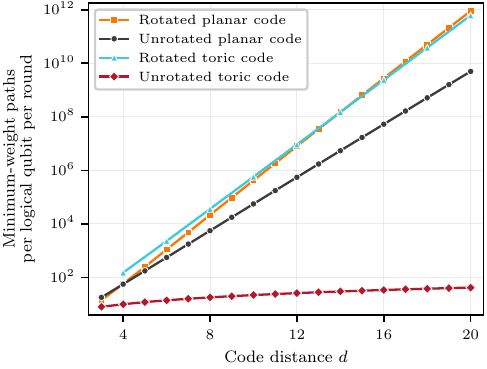}
    \caption{The number of unique minimum-weight paths through the circuit-level DEM of memory experiments against code distance for the rotated and unrotated toric and planar codes. Note that the number of paths is counted per logical qubit and per round of the memory experiment.}
    \label{plot: memory path counting}
\end{figure}
A first improvement to \cref{eq: approx LER} is to count the number of minimum-weight paths in the circuit-level DEM. This enumeration is presented in \cref{plot: memory path counting}. An interesting observation is that there are more spacetime paths for the rotated toric code compared to the RPC at small $d$ but not for large $d$: the crossover is at $d\approx14$. Note that the toric code paths form spacetime loops, without any boundary constraints, whereas planar code paths are constrained to not cross their spatial boundaries. For small $d$, the condition of paths not crossing boundaries is more dominant than the condition of paths forming loops in the full spacetime DEM. 

Additionally, circuit-level path counts for the unrotated planar code are exponential in $d$. In particular, minimal paths can have support on consecutive time-slices of the DEM, but, when projected to a single time-slice, the paths must form straight lines. This justifies the unrotated planar code memory performance when compared to the rotated planar and rotated toric codes (see \cref{plot: memory toric vs planar}). However, the path counts for the unrotated toric code remain linear in $d$ so it is not sufficient to approximate the LER by path-counting alone.

\begin{figure}[h]
    \centering
    \includegraphics[width=\linewidth]{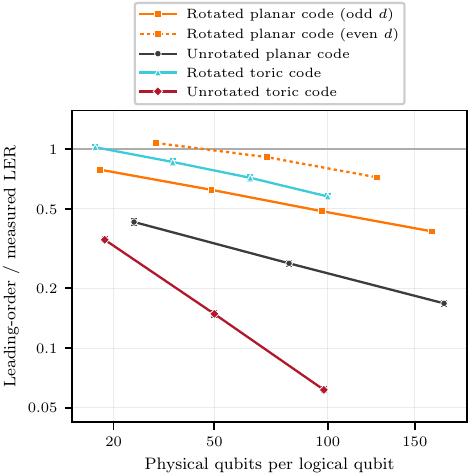}
     \caption{The leading order contribution from minimum-weight paths in circuit-level memory experiments to the simulated LER obtained from \cref{plot: memory toric vs planar} against physical system size.}
    \label{plot: probability mass memory}
\end{figure}

As such, we numerically compute the probability mass of errors on these minimum-weight paths to the LER. Different choices of $d/2$ errors from a minimum-weight path through the DEM of length $d$ will have different likelihoods: a specific two-qubit error on an entangling gate is different to a single-qubit error.
Note that these calculations are specific to the noise model, for which we use a uniform depolarising channel. The leading order contribution of the minimum-weight paths we compute explicitly as follows. For each minimum-weight path through the DEM, we consider each combination of $d/2$ errors on that path. For each set of errors, which we ensure to not be duplicated over all paths, we decode, via PyMatching~\cite{Higgott2022d}, their syndrome. If the decoding outcome was incorrect, we add the product of the probabilities of the $d/2$ error mechanisms to the leading order term. After summing over all paths, the final leading term contribution is compared to the LER. This is plotted in \cref{plot: probability mass memory} for small distances of each code. A subtlety is that the leading order contribution can be greater than the LER, which would be more apparent at small distances. This is because the probability that was summed includes all combinations of having, or not having, the remaining $d/2$ errors. In particular, having an extra error near the $d/2$ errors accounted for may change the decoding outcome. 

From \cref{plot: probability mass memory}, we first note that the proportion of LER from considering minimum-weight paths decreases exponentially with code distance. This is to be expected: the size of the stabiliser group grows exponentially in distance. Moreover, the unrotated codes, in our circuit-level setting, have a smaller proportion of their LER contributed from minimum-weight errors than their rotated counterparts. Similarly, the toric codes have a smaller relative contribution than their corresponding planar codes. In particular, only $\sim 6\%$ of the LER contribution for a $d = 7$ unrotated toric code comes from minimum-weight spacetime paths in the circuit-level DEM. As the physical noise is lowered, we expect the minimum-weight contribution to dominate more, so the contribution to leading order is greater, but this will scale exponentially in code distance.

\section{\label{app: logical two qubit circuits}Logical compilation via cylindrisation}
In this appendix, we discuss how the individual logical Clifford protocols of \cref{sec:Cliff} can be compiled in parallel for performing arbitrary logical circuits on multiple toric code blocks. Such compilation can be achieved by simultaneously cylindrising (see \cref{sec:Cylinderise}) all toric code blocks. By further planarising each patch, we can implement arbitrary logical circuits with five unitary layers in a single syndrome extraction round. For a family of circuits encompassing those made up of just two-qubit gates, we show in this section that it is possible to avoid the extra planarisation steps, so that logical protocols can be implemented in at most three unitary and one shuttling layer.
\begin{figure*}
    \centering
    \includegraphics[width=\linewidth]{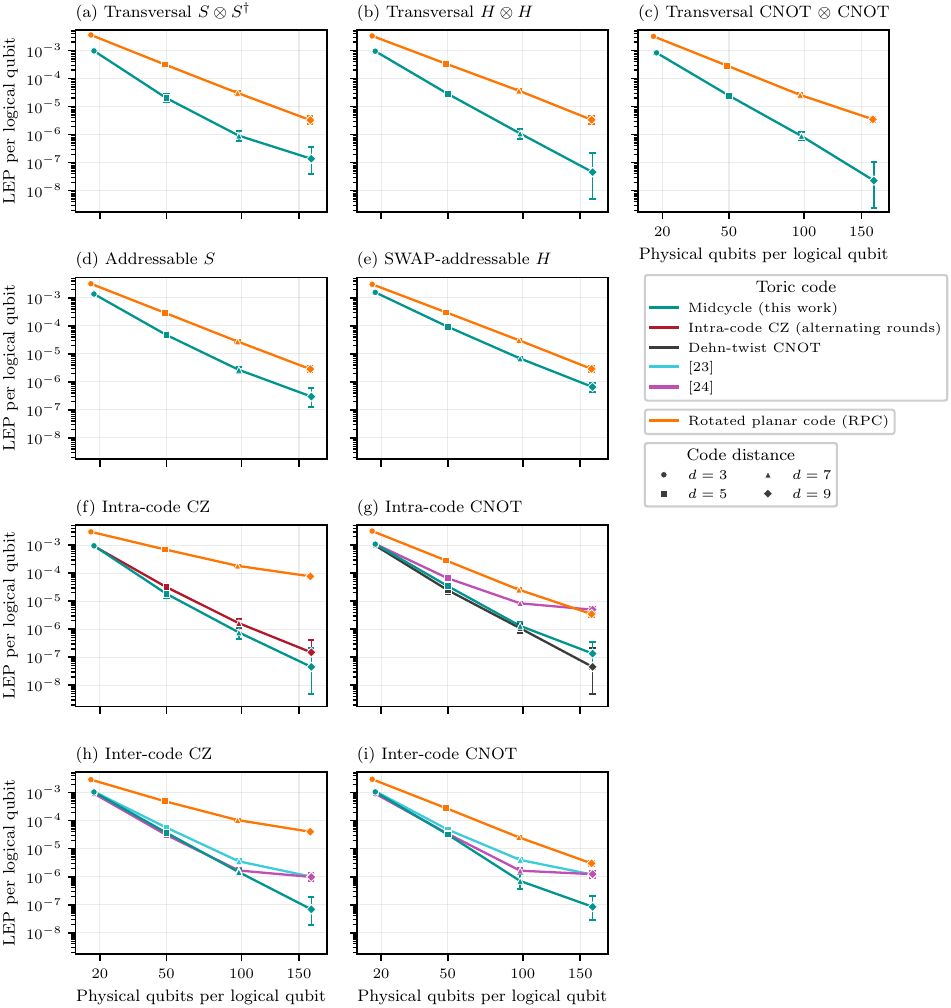}
    \caption{Logical error probability (LEP) per logical qubit at a physical error rate of $p = 10^{-3}$ versus qubit overhead, the number of physical qubits (data and ancilla) per logical qubit, for all logical Clifford simulations in \cref{sec:Intro,sec:Cliff}: transversal (a) $\textsc{S} \otimes \textsc{S}^\dagger$, (b) $\textsc{H} \otimes \textsc{H}$ and (c) $\textsc{Cnot}\otimes\textsc{Cnot}$; (d) addressable \textsc{S} and (e) \textsc{Swap}-addressable \textsc{H}; intra-code (f) \textsc{CZ} and (g) \textsc{Cnot}; and inter-code (h) \textsc{CZ} and (i) \textsc{Cnot}. As in \cref{sec:Cliff}, we plot results for our toric code protocols alongside pre-existing toric code protocols~\cite{Lavasani2019, Holmes2026, sahay2026faulttolerant, Sahay2026} and an equivalent system of RPC patches. The RPC system applies the same logical operation to the same number of logical qubits, with idling memory patches wherever logical qubits idle, and its LEP is obtained by combining independent patch simulations. The toric codes use $2d^2$ and the RPC $2d^2 - 1$ physical qubits per logical qubit. Error bars show 95\% confidence intervals.}
    \label{plot: overhead comparison clifford}
\end{figure*}

Given a logical circuit to implement on toric codes, any compiler would need to assign qubits to toric code blocks, which can be done in multiple ways. The qubit assignment determines which protocol should be applied to implement the logic. For instance, suppose the given circuit has Hadamard gates on two qubits. Then, these qubits can be chosen to be in the same patch, in which case a fold-transversal Hadamard gate can be applied, or they are in different blocks, where addressable Hadamard gates could be used. However, the fold-transversal Hadamard gate significantly outperforms the \textsc{Swap}-addressable Hadamard given a fixed number of qubits (see \cref{plot: overhead comparison clifford}). Similarly, a transversal $\textsc{S}\otimes \textsc{S}^\dagger$ outperforms the addressable \textsc{S} gate. Thus, qubit assignment should minimise addressable logic.

Additionally, we suggest that \textsc{Cnot}, \textsc{CZ} and \textsc{Swap} gates are compiled to act on qubits
hosted in the same toric code block as much as possible. This allows for the use
of the optimised versions of the intra-code protocols, which require one or two
layers compared with three for cylindrisation. The optimised intra-code protocols
outperform their inter-code counterparts in logical error probability (see
\cref{plot: overhead comparison clifford}).

For the rest of this appendix, we consider only the logical protocols of
\cref{sec:Cliff} that can be implemented without planarisation. We also set
aside the optimised circuits, whose use in an arbitrary logical circuit would have
to be decided case by case due to their qubit support (see \cref{fig: S gate
optimised} for the optimised \textsc{S} gate and \cref{tab: CNOT protocol summary} for the \textsc{Cnot} and \textsc{CZ} protocol summaries). We
instead ask when cylindrisation can be performed simultaneously on multiple toric
code blocks.

When cylindrising a toric code patch, we have the freedom to choose the cylinder type of each qubit on the condition that one qubit is hosted in an X-type cylinder and the other in a Z-type cylinder. This condition must hold after any logical gate has been applied, before re-cylindrisation. This is particularly important for circuits that contain \textsc{Swap} gates, which may exchange cylinder types. Logical \textsc{Cnot}, \textsc{CZ}, addressable \textsc{S} and addressable \textsc{H} gates leave the cylinder types unchanged; however, such gates have restrictions on which cylinders they can be applied to. A summary of these constraints is presented in \cref{tab: cylindrisation protocol summary}. An efficient compilation of a logical circuit onto toric codes via cylindrisation requires a choice of cylinder type for each logical qubit that satisfies both the constraints of \cref{tab: cylindrisation protocol summary} and this consistency condition. Otherwise, either planarisation is required, using five layers, or the logical circuit needs to be implemented over multiple syndrome extraction rounds.

\begin{table*}
    \centering
    \begin{tabular}{c|c}
    \toprule
    Gate    & Cylindrisation details \\
    \midrule
    Addressable \textsc{S}  & On Z-type cylinders only\\
    Addressable \textsc{H} & Requires planarisation\\
    \textsc{Swap}-addressable \textsc{H} & Between opposite type cylinders only\\
    \textsc{Cnot} & Cannot have control on X-type and target on Z-type cylinders\\
    \textsc{CZ} & Cannot be between two X-type cylinders\\
    \textsc{Swap} & Valid between any pair of cylinders; exchanges cylinder type \\
    \bottomrule
    \end{tabular}
    \caption{Summary of cylindrisation constraints for addressable and inter-code gates. Note that the two-qubit gate constraints all permit intra-code gates by suitable choice of cylindrisation.}
    \label{tab: cylindrisation protocol summary}
\end{table*}

\begin{figure*}
    \centering
    \includegraphics[width=0.75\linewidth]{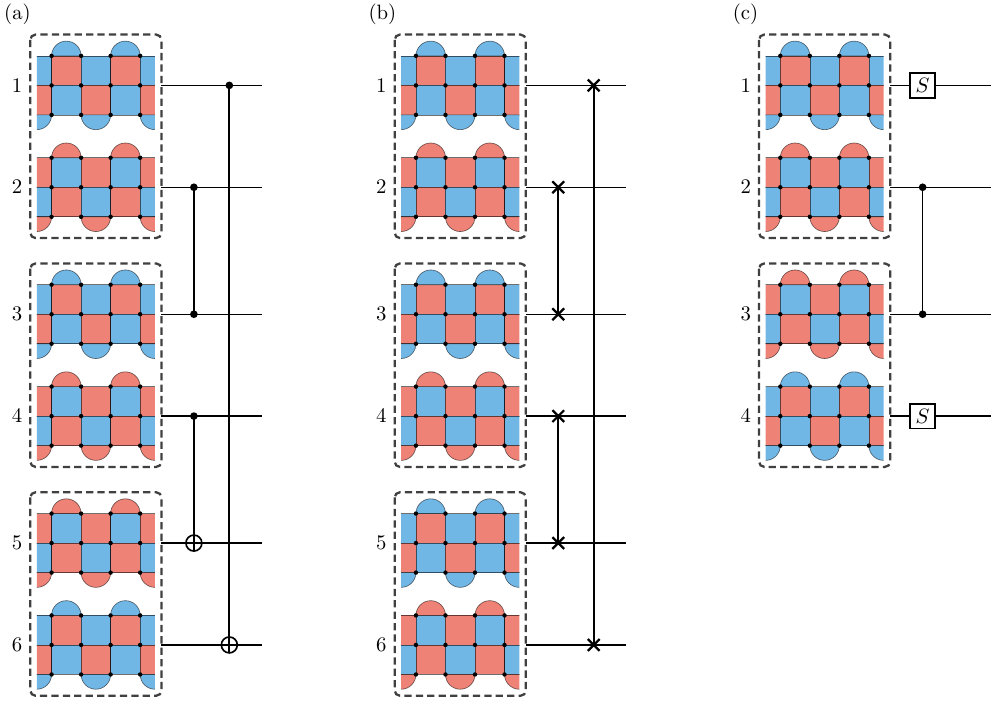}
    \caption{Compilation of logical circuits across cylindrised toric code blocks. The cylindrisation of each patch has been chosen so that the logical circuit respects the cylindrisation constraints (see \cref{tab: cylindrisation protocol summary}). Each dashed box represents a toric code patch. Wires from the cylindrical codes demonstrate the logical circuit to be compiled. X-type (Z-type) cylinders are indicated by red (blue) boundary stabilisers.
    (a) $\textsc{Cnot}_{16}\,\textsc{CZ}_{23}\,\textsc{Cnot}_{45}$; compilation is possible without further planarisation.
    (b) $\textsc{Swap}_{16}\,\textsc{Swap}_{23}\,\textsc{Swap}_{45}$; compilation is possible without further planarisation. Note that logical \textsc{Swap}s may exchange X-type and Z-type cylinders provided that each toric code block hosts one cylinder of each type before re-cylindrisation.
    (c) $\textsc{S}_1\,\textsc{CZ}_{23}\,\textsc{S}_4$; compilation requires further planarisation or the logical layer to be split across two syndrome extraction rounds. The \textsc{S} gates require qubits $1$ and $4$ to be hosted in Z-type cylinders; hence the \textsc{CZ} would need to act between two X-type cylinders.}
    \label{fig: cylindrisation compilation examples}
\end{figure*}

In fact, it is possible to efficiently compile all logical circuits comprising \textsc{Cnot}, \textsc{CZ} and \textsc{Swap} gates on toric code blocks via cylindrisation. Two examples of such circuits are presented in \cref{fig: cylindrisation compilation examples}(a) and (b). Compilation may no longer be efficient when single-qubit gates are introduced, for instance a single addressable \textsc{H} or multiple \textsc{S} gates as in the example of \cref{fig: cylindrisation compilation examples}(c). The remainder of this section proves that all logical two-qubit circuits, comprising \textsc{Cnot}, \textsc{CZ} and \textsc{Swap} gates, can be efficiently compiled.

\subsection*{Cylindrisation of two-qubit gate circuits}
The purpose of this section is to set up and prove the following theorem.

\begin{theorem}\label{thm: cyl compilation}
Given any logical layer comprising \textup{\textsc{Cnot}}, \textup{\textsc{CZ}} and \textup{\textsc{Swap}} gates, we can implement the circuit via cylindrisation without further planarisation.
\end{theorem}

First, we shall define the compilation problem. Consider a depth-one logical layer of \textsc{Cnot}, \textsc{CZ} and \textsc{Swap} gates; every qubit is acted upon by at most one gate. We apply this layer on a set of toric code blocks, after they have been cylindrised. We assume here that the block to which a qubit belongs has already been fixed and that the cylindrisation of each patch has not been fixed. For a logical qubit $q$, let $\tau(q)\in\{X,Z\}$ denote the boundary type of the cylinder hosting it, and write $\overline{\tau(q)}$ for the type other than $\tau(q)$. A cylindrisation (of multiple blocks) is a choice of $\tau$ for every qubit such that the two qubits of each block have different types. It is \emph{valid} if every gate satisfies \cref{tab: cylindrisation protocol summary} and, after the \textsc{Swap}s have exchanged their cylinders, every block contains one cylinder of each type. 

We prove that there is a valid cylindrisation for specific logical circuits on $m$ blocks, which we call a cycle, defined as follows. We label blocks $P_1,\dots,P_m$, and define gates $g_j$, such that, for $j\leq m$, the gate $g_j$ acts on a qubit $q_j$ of $P_j$ and a qubit $q_j'$ of $P_{j+1}$ with indices taken modulo $m$. Each patch $P_j$ thus hosts the qubits $q_{j-1}'$ and $q_j$ meaning their cylindrisation types are different: $\tau(q_j)=\overline{\tau(q_{j-1}')}$. A circuit on $m$ blocks that is a cycle, but without the gate $g_m$, we call a path. For a path, there are two idle qubits; on $m$ blocks qubits $q_0'$ and $q_m$, hosted in $P_1$ and $P_m$ respectively, are not acted upon by a gate. Examples of cycles on three blocks are shown in \cref{fig: cylindrisation compilation examples}(a) and (b). \Cref{fig: cylindrisation compilation examples} (c) examples a path on two blocks. When proving the existence of valid cylindrisations for cycles, we also show that these exist for paths. Since an arbitrary logical layer can be decomposed into independent paths and cycles, it therefore suffices to prove the cycles case. We note that a path consisting of one block corresponds to implementing the intra-code protocols of \cref{sec:Cliff}.

We make the following definition which abstracts a gate in terms of the constraints it imposes upon cylindrisation.

\begin{defn}
A \emph{generalised gate} between qubits $q$ and $q'$ in different blocks specifies which of the four pairs $(\tau(q),\tau(q'))$ are allowed. A generalised gate is \emph{flexible} if it forbids at most one of them, and \emph{rigid} if it allows exactly the pairs $(t,\varphi(t))$ for a bijection $\varphi$ of $\{X,Z\}$.
\end{defn}

From \cref{tab: cylindrisation protocol summary}, we see that the gate $\textsc{Cnot}_{q, q'}$ forbids only $(\tau(q),\tau(q'))=(X,Z)$ and $\textsc{CZ}_{q, q'}$ forbids only $(X,X)$, so all \textsc{Cnot} and \textsc{CZ} gates are flexible. The \textsc{Swap}-addressable Hadamard gates require $(\tau(q),\tau(q')) \in \{ (X,Z), (Z,X)\}$ and so such gates are rigid. Additionally, we call a \textsc{Swap} between $q$ and $q'$ \emph{type-preserving} if $\tau(q)=\tau(q')$ and \emph{type-exchanging} otherwise; requiring a \textsc{Swap} to be type-preserving makes it a rigid gate. In the following lemma, we consider the restriction on \textsc{Swap} gates necessary to ensure that every patch has one cylinder of each type before re-cylindrisation. Note that the \textsc{Swap}-addressable Hadamard gate, without swapping the qubits, is also a type-exchanging gate.

\begin{lemma}\label{lem: cyl swap}
After a logical layer has been applied, every patch hosts one cylinder of each type if and only if (i) every \textup{\textsc{Swap}} adjacent to a \textup{\textsc{Cnot}}, a \textup{\textsc{CZ}} or an idle qubit is type-preserving, and (ii) consecutive \textup{\textsc{Swap}}s are either both type-preserving or both type-exchanging. Hence, in a path or in a cycle containing a \textup{\textsc{Cnot}} or \textup{\textsc{CZ}}, every \textup{\textsc{Swap}} is type-preserving, i.e., a rigid gate.
\end{lemma}

\begin{proof}
Consider the patch $P_j$, hosting qubits $q_{j-1}'$ and $q_j$ satisfying $\tau(q_{j-1}')=\overline{\tau(q_j)}$, the condition that the cylinders of one patch are of different types. If neither of the gates acting on this patch, $g_{j-1}$ nor $g_j$, is a \textsc{Swap}, $\tau(q_{j-1}')$ and $\tau(q_j)$ are invariant. If only $g_j$ is a \textsc{Swap}, then it swaps $q_j$ with $q_j'\in P_{j+1}$ so the cylinders in $P_{j}$ after the logical layer have types $\tau(q_{j-1}') = \overline{\tau(q_j)}$ and $\tau(q_j')$. These differ if and only if $g_j$ is type-preserving. A similar argument holds for the case of only $g_{j-1}$ being a \textsc{Swap}. If both gates are \textsc{Swap}s, $g_{j-1}$ swaps $q_{j-1}'$ with $q_{j-1}\in P_{j-1}$ and $g_j$ swaps $q_j$ with $q_j'\in P_{j+1}$. The resulting cylinder types of $P_j$ are $\tau(q_{j-1})$ and $\tau(q_j')$, which differ if and only if $g_{j-1}$ and $g_j$ are both type-preserving or both type-exchanging. In a path or a cycle containing a \textsc{Cnot} or \textsc{CZ}, every run of consecutive \textsc{Swap}s ends at a \textsc{Cnot}, \textsc{CZ} or idle qubit, so (i) and (ii) force every \textsc{Swap} to be type-preserving. 
\end{proof}

Having categorised individual gates, we now consider how a path of gates constrains the joint cylindrisation of its idle qubits; this is formalised as follows.

\begin{defn}[Contraction]
Let $P_i$ be a patch taking part in exactly two gates, which connect it to distinct blocks $P_{i-1}$ and $P_{i+1}$. \emph{Contracting} $P_i$ removes it and replaces its two gates, $g_{i-1}$ and $g_i$, by a single generalised gate between $q_{i-1}$ and $q_i'$, the acted upon qubits of $P_{i-1}$ and $P_{i+1}$. This new gate allows a joint cylindrisation of $P_{i-1}$ and $P_{i+1}$ if and only if some cylindrisation of $P_i$ is allowed by both original gates.
\end{defn}

In other words, the new generalised gate records, for each pair of types of $q_{i-1}$ and $q_i'$, whether a cylindrisation of $P_i$ compatible with both $g_{i-1}$ and $g_i$ exists. Consequently, any allowed cylindrisation of the contracted circuit gives an allowed cylindrisation of the original circuit: since the new gate is satisfied, we may cylindrise $P_i$ so that both $g_{i-1}$ and $g_i$ are satisfied, and all other gates are unaffected by the contraction.

\begin{lemma}\label{lem: cyl contraction}
The new gate resulting from contracting a single patch is flexible if either of the original gates on the contracted patch is flexible, and rigid otherwise.
\end{lemma}

\begin{proof}[Proof sketch]
This can be verified by checking each combination of flexible and rigid gates on the contracted patch; the key observation is that, for any cylindrisation of say $P_{i-1}$, if $g_{i-1}$ is rigid then exactly one cylindrisation of $P_i$ is allowed, while a flexible gate allows at least one. 
\end{proof}

We now have all the building blocks to prove \cref{thm: cyl compilation}.
\begin{proof}[Proof of \cref{thm: cyl compilation}]
In a cycle consisting only of \textsc{Swap}s, only \cref{lem: cyl swap}(ii) applies, which is satisfied by making every \textsc{Swap} type-exchanging as in \cref{fig: cylindrisation compilation examples}(b). Note that having all \textsc{Swap} gates being type-preserving is not possible for a cycle on an odd number of blocks by a parity argument. In a path consisting of just \textsc{Swap} gates, we can make every \textsc{Swap} type-preserving to satisfy both conditions of \cref{lem: cyl swap}. Thus, \cref{thm: cyl compilation} is satisfied for circuit layers not containing any \textsc{Cnot} or \textsc{CZ} gates.

In a path or a cycle containing a \textsc{Cnot} or \textsc{CZ}, we make every \textsc{Swap} type-preserving, so that every \textsc{Swap} gate is rigid, to satisfy \cref{lem: cyl swap}. We consider circuits, with at least one flexible gate, on one- and two-patch systems and then show how longer paths and cycles reduce to the case of two blocks.

\emph{One block.} A path on one patch has no gates. A cycle on one patch is a single gate between its two qubits, which have opposite types: a \textsc{CZ} is then allowed, a \textsc{Cnot} is allowed by placing its control in the Z-type cylinder, and a \textsc{Swap} exchanges the two cylinders, leaving one of each type.

\emph{Two blocks.} A path consists of a single gate between $P_1$ and $P_2$, which allows at least two of their four joint cylindrisations. A cycle consists of two gates between $P_1$ and $P_2$, at least one of them flexible. Since the type of a qubit fixes the cylindrisation of its patch, a flexible gate rules out at most one of the four joint cylindrisations and a rigid gate two, so at most three are ruled out and at least one is allowed.

\emph{Reduction to two blocks.} Recall that contraction keeps a flexible gate in the circuit, by \cref{lem: cyl contraction}, and that any allowed cylindrisation of the contracted circuit corresponds to one of the original circuit. Consider a path or cycle on $m\geq 3$ blocks. For a path, contracting $P_2,\dots,P_{m-1}$ one at a time leaves a single gate between $P_1$ and $P_m$, which is a path on two blocks. For a cycle, shift the labels of the blocks if necessary so that $g_1$ is flexible, and contract $P_{m-1},\dots,P_2$ one at a time. This leaves $P_1$ and $P_{m}$ joined by $g_m$ and a second flexible gate, defined from the contractions, which is a cycle on two blocks. Thus, in both cases, the two-patch system has an allowed cylindrisation, and hence so does the original path or cycle.

For instance, in \cref{fig: cylindrisation compilation examples}(a), contracting any one patch reduces the cycle on three blocks to the case of two blocks joined by two flexible gates.
\end{proof}
We remark that we can extend \cref{thm: cyl compilation} to include single-qubit Hadamard gates. \textsc{Swap}-addressable Hadamards can be applied between pairs of code blocks, possibly including a reusable ancillary patch, requiring Hadamard gates to implement the desired circuit up to logical \textsc{Swap}s. Note that \textsc{Swap}-addressable Hadamard gates are rigid.

The argument relies on gates constraining the joint cylindrisation of two blocks: no gate fixes the cylindrisation of a single patch on its own. This is no longer the case for addressable \textsc{S} gates, which can only act on Z-type cylinders and so fix the cylindrisation of their patch; any other gate on the same patch must then act on an X-type cylinder. For instance, in \cref{fig: cylindrisation compilation examples}(c), the \textsc{S} gate on qubit $1$ forces qubit $2$ into an X-type cylinder, so the \textsc{CZ} gate between qubits $2$ and $3$ requires qubit $3$ to be in a Z-type cylinder. However, the \textsc{S} gate on qubit $4$ forces qubit $3$ into an X-type cylinder, so no valid cylindrisation exists.

\section{\label{app: Simulation details}Clifford logic simulation details}
This appendix details the circuit construction and other relevant details used in the Clifford logic simulations of \cref{sec:Intro,sec:Cliff}.
\subsubsection{Noise model}
For all logical Clifford gates, we ran simulations with a uniform circuit-level depolarising noise model (SD6)~\cite{Gidney2021e} with a native gate set containing the unitary gates $\{\textsc{S}, \textsc{S}^\dagger, \textsc{H}, \textsc{CZ}, \textsc{Cnot}, \textsc{Swap}  \}$ in addition to single-qubit measurement and reset gates in both the X and Z bases. We modelled all \textsc{Swap} gates, and qubit shuttling, as noiseless. In particular, all two-qubit gate errors are independent of the length of connection. For our simulations, we varied the noise parameter between $10^{-3}$ and $\num{5e-3}$. 

\subsubsection{Decoder}
We used a belief-propagation decoder based on ambiguity clustering~\cite{10821172} for the logical Clifford simulations. This was because the DEM is no longer graph-like when applying our logical gates. For the memory simulations of \cref{plot: memory toric vs planar}, we used PyMatching~\cite{Higgott2022d}.

\subsubsection{Detector structure}
For the toric code logical addressable \textsc{S}, \textsc{CZ} and \textsc{Cnot} experiments, we reduced all detectors to contain measurements spanning just two consecutive rounds using the method described in \cref{app:Detectors}.

\subsubsection{Observable and experiment structure}
For each logical gate to simulate, we want to record the number of times that at least one logical operator incurred an error. If we ran independent experiments measuring just the logical X or Z operator as our observable, we would not determine the effect of logical Y errors; such errors would flip the value of both observables. To avoid this, we can entangle every logical qubit with a unique perfect ancillary qubit, to form a Bell pair. The ancilla lives outside the original code patch and remains noiseless for the full simulation. This means our logical state is now stabilised by both XX and ZZ on the logical qubit-perfect ancilla system. By perfectly measuring these XX and ZZ operators, we can detect, without double-counting, whether a logical error has occurred. A procedure describing a general simulation structure for a logical gate $U$ on a code with $k$ logicals is described below:

\begin{enumerate}
    \item Reset all $k$ logicals, denoted with subscripts $l_1,\cdots, l_k$ in the X basis. Reset $k$ ancillary qubits, denoted with subscripts $a_1, \cdots, a_k$ also in the X basis.
    \item Perfectly measure, with multi-Pauli product measurements (MPPs), the joint operators $Z_{l_i} \otimes Z_{a_i}$ for each $i$. Record the measurements as $m_i$. This initialises $k$ Bell pairs stabilised by $X_{l_i} \otimes X_{a_i}, (-1)^{m_i} Z_{l_i} \otimes Z_{a_i}$.
    \item Perform a noiseless syndrome extraction round to project the state into the codespace.
    \item Perform a noisy syndrome extraction round.
    \item Perform a noisy syndrome extraction round implementing $U$, possibly in the mid-cycle.
    \item Perform a noisy syndrome extraction round.
    \item Perform a perfect round of syndrome extraction.
    \item Perfectly measure, with MPPs, a representative of each of the logicals $(UX_{l_i}U^\dagger) \otimes X_{a_i}$, $(UZ_{l_i}U^\dagger) \otimes Z_{a_i}$ recording the measurement results as $\mu_i$, $\mu'_i$ respectively.
    \item Record whether a logical error has occurred. This happens when there exists an $i$ such that $\mu_i \neq 0$ or $\mu'_i \neq m_i$.
\end{enumerate}

In this procedure, we have observables that depend on measurement outcomes from both the initial reset stage and the final measurement stage. Also, note that there is a free choice in whether we initialise logical qubits to be in the state stabilised by $UX_iU^\dagger $, $UZ_iU^\dagger$ or just as $X_i, Z_i$. This then fixes the perfect measurements at the end.

\section{\label{app:Detectors}Detecting regions for general mid-cycle logic}

This appendix details how detectors can be constructed when implementing logic in the mid-cycle code of any stabiliser code. Here, we find that it is natural for detectors spanning three syndrome extraction rounds to exist. We will demonstrate how one can rewrite the detector basis to maximise the number of detectors spanning just two consecutive rounds. In particular, the toric code addressable \textsc{S}, \textsc{Cnot} and \textsc{CZ} gates of \cref{sec:Cliff} have detector bases that can be written just with detectors spanning two consecutive rounds. This enables the DEM to be reconfigured so that errors trigger detectors local in time making for efficient windowing during decoding~\cite{Bombin2023b, Skoric2023a,Tan2023a}. Additionally, we will show how adjusting the schedule of the syndrome extraction round containing the mid-cycle logical unitary affects the number of three-round detectors. 

\subsection{Review of stabiliser flows}
First, we shall review the definition of a stabiliser flow and their key properties from Ref.~\cite{McEwen2023}.

\begin{defn}[Stabiliser flow]
    A quantum circuit, $g$, composed of resets, unitary gates and measurements, is said to have a (Pauli) stabiliser flow $P \xrightarrow{g} Q$, for (signed) Pauli operators $P$ and $Q$ if $g$ fully maps the positive (negative) eigenspace of $P$ to the positive (negative) eigenspace of $Q$.
\end{defn}
We can multiply stabiliser flows for a fixed quantum circuit together as follows. Under this multiplication, the set of stabiliser flows for a fixed quantum circuit forms a group, with the trivial flow $I \rightarrow I$ being the identity.
\begin{defn}[Stabiliser flow multiplication]
    Let $g$ be a quantum circuit with stabiliser flows $A \xrightarrow{g} B, C \xrightarrow{g} D$. Then, $(A \xrightarrow{g} B)\cdot (C \xrightarrow{g} D) = (AC \xrightarrow{g} BD)$ is a stabiliser flow.
\end{defn}
 
Stabiliser flows can be composed serially. This means that we can deduce the stabiliser flows over large circuits from flows over constituent operations.

\begin{lemma}[Serial composition]
    Let $g$ and $h$ be quantum circuits with flows $A \xrightarrow{g} B$ and $B \xrightarrow{h} C$ respectively. Then, $A \xrightarrow{h\circ g} C$ is a flow on the circuit that applies $g$ then $h$.
\end{lemma}

If the quantum circuit is unitary, then stabiliser flows represent how Pauli operators are mapped via the Heisenberg picture; for example, a Hadamard gate has flows $X\xrightarrow{\textsc{H}} Z$ and $Z \xrightarrow{\textsc{H}} X$. Consequently, we can decompose unitary circuits how we like and uniquely find stabiliser flows across these splits. Concretely, given some unitary circuit $h\circ g$ with flow $A \xrightarrow{h \circ g} C$, then there is a unique $B$ such that $A \xrightarrow{g} B$ and $B \xrightarrow{h} C$. 

We also care about non-unitary operations such as reset gates and measurement gates. A reset gate, for instance in the Z basis, $R_Z$, only has one non-trivial flow $I\xrightarrow{R_Z} Z $. A single-qubit measurement, for instance in the Z basis, $M_Z$, has two generating flows: $I \xrightarrow{M_Z} (-1)^m Z$ and $Z \xrightarrow{M_Z} (-1)^m I$ where $m$ is the binary result of the measurement. Note that if $P$ is a Pauli string that anti-commutes with the measurement basis, here $Z$, then there does not exist a stabiliser flow across $M_Z$ from $P$. This generalises for arbitrary multi-Pauli product measurements. 

An important remark is that composing flows over some quantum circuit $g$ with multiple measurements may yield a flow $I \xrightarrow{g} (-1)^{\sum_i m_i} I$, where each $m_i$ is the result of some measurement operation applied in $g$. However, note that all quantum states are stabilised by $I$ and anti-stabilised by $-I$. Therefore, $I \xrightarrow{g} -I$ is never a valid stabiliser flow. From $I \xrightarrow{g} (-1)^{\sum_i m_i} I$, we deduce that $\sum_i m_i = 0$; the $m_i$ form a set whose collective parity is deterministic. In other words, this flow represents a detecting region over $g$, with the detector given by this set of $m_i$. In fact, all detectors can be written as a flow from $I$ to $I$ with a suitable phase depending on measurements.

As an example, consider the following syndrome extraction circuit, $SE$, for a single weight-two stabiliser, where the reset and measurements are in the Z basis. 

\[
\begin{quantikz}[row sep={0.6cm,between origins}, column sep=0.4cm]
  \lstick{$c$} &                & \ctrl{2} &          &          & \\
  \lstick{$b$} &                &          & \ctrl{1} &          & \\
  \lstick{$a$}   & \gate{R} & \targ{}  & \targ{}  & \meter{} & \setwiretype{c}\rstick{$m$}
\end{quantikz}
\]
Over individual components of this circuit, we have the following flows: 
\begin{itemize}
    \item $I \xrightarrow{R_a} Z_a$, $Z_b Z_c \xrightarrow{R_a} Z_a Z_b Z_c$
    \item $Z_a \xrightarrow{\textsc{Cnot}_{ca} \textsc{Cnot}_{ba}} Z_a Z_b Z_c $
    \item $Z_a Z_b Z_c \xrightarrow{\textsc{Cnot}_{ca} \textsc{Cnot}_{ba}} Z_a$
\end{itemize}
Altogether, we get flows $I \xrightarrow{SE} (-1)^m Z_b Z_c$ and $Z_b Z_c \xrightarrow{SE} (-1)^m I$. Composing two copies of this circuit back to back, with the measurement results from the first and second round labelled as $m_1$ and $m_2$ respectively, yields the flow: $ I \xrightarrow{SE} (-1)^{m_1} Z_b Z_c \xrightarrow{SE} (-1)^{m_1 + m_2} I$. Hence, pairs of measurements over consecutive rounds form detectors. Note that all syndrome extraction circuits are equivalent to measuring the stabiliser with an MPP measurement gate. Therefore, syndrome extraction rounds in general have flows of the form $I \rightarrow (-1)^m s$ and $s \rightarrow (-1)^m I$ for every stabiliser $s$ in the code's stabiliser group. Concatenating such flows together over consecutive syndrome extraction rounds results in a complete detector basis for memory experiments.

Note that there are other flows over the circuit such as $Z_c \xrightarrow{SE} Z_c$, and also $Z_b Z_c \xrightarrow{SE} Z_b Z_c$. However, the former flow can never be composed with a creation or destruction flow to form a detecting region. The latter flow can but would increase the length of detecting regions; this is equivalent to saying $\{ m_1, m_2\}$ and $\{ m_2, m_3\}$ are detectors implying $\{ m_1, m_3\}$ also is. We are solely interested in detectors formed over the minimal number of rounds. 

\subsection{Three-round detectors in mid-cycle logic}
In the following subsection, we work with an arbitrary stabiliser code, with stabiliser group $S$, on a fixed number of qubits that possibly, but not necessarily, include ancillary qubits. We assume that syndrome extraction is repeatedly performed by resetting a subset of qubits (denoted $R$), applying some layers of entangling gates (denoted $SE$), and measuring just the qubits that were reset (denoted $M$). However, the results and constructions below also apply to the middle-out construction~\cite{McEwen2023}, which can be interpreted as a time-shifted variant of the above.

We can generally define the mid-cycle of the code by where we split the sequence of entangling layers, $SE$, in two. Denote the entangling gates before the split as $SE_1$ and the gates after as $SE_2$. We define the mid-cycle code stabiliser group, $S_{mid}$, via how stabilisers of our original code, $S$, are transformed under layers $R$ and $SE_1$ only. Labelling measured stabilisers of the original stabiliser group as $s_i$, we can define corresponding stabilisers of the mid-cycle stabiliser group, $e_i, c_i$ via the following stabiliser flows:
\begin{equation}\label{eq: general creation flow}
    I \xrightarrow{R, SE_1} e_i \xrightarrow{SE_2, M} (-1)^{m_i} s_i
\end{equation}
\begin{equation}\label{eq: general destruction flow}
    s_i \xrightarrow{R, SE_1} c_i \xrightarrow{SE_2, M} (-1)^{m_i} I
\end{equation}
where $m_i$ is the result of the measurement corresponding to the generating stabiliser in this round. We shall say that the stabilisers $e_i$ are of \emph{expanding-type} and the $c_i$ are of \emph{contracting-type} with respect to the syndrome extraction layers $SE$. This is because flows of type~\eqref{eq: general creation flow}, often called \emph{expansion flows}~\cite{McEwen2023}, begin detecting regions where stabilisers increase in weight via successive entangling gate layers. Similarly, flows of type~\eqref{eq: general destruction flow}, often called \emph{contraction flows}, conclude detecting regions and stabilisers contract over the circuit. 

Any unitary that we wish to implement in the middle of the syndrome extraction round must preserve the instantaneous stabiliser group of the mid-cycle code. However, if we have a unitary here that maps contracting-type stabilisers to expanding-type stabilisers, then we require an extra syndrome extraction round to contract this newly expanded stabiliser. This is written more precisely below. 

Consider the three-round circuit performing ordinary syndrome extraction before and after a round applying a unitary $U$ in the mid-cycle code. Writing the operation of stabiliser multiplication as $+$, we can define the action of $U$ on the stabiliser generators of the mid-cycle code via binary matrices $\alpha, \beta, \gamma, \delta$ as follows:
\begin{equation}
    e_i \xrightarrow{U} \sum_j (\alpha_{ij} e_j + \beta_{ij} c_j)
\end{equation}
\begin{equation}
    c_i \xrightarrow{U} \sum_j (\gamma_{ij} e_j + \delta_{ij} c_j).
\end{equation}
Each of $\alpha, \beta, \gamma, \delta$ has size $g\times g$ where $g$ is the number of stabilisers that are measured each syndrome extraction round. Also, denote the measurement result of stabiliser $s_i$ in round $k$ as $m^{(k)}_i$. The stabiliser flows over the above circuit can be calculated as follows:
\begin{align}\label{eq: flows over three rounds}
    I &\xrightarrow{\text{Round 1}} (-1)^{m^{(1)}_i} s_i \nonumber \\
    & \xrightarrow{\text{Round 2: } R, SE_1} (-1)^{m^{(1)}_i} c_i \nonumber \\
    & \xrightarrow{\text{Round 2: } U} (-1)^{m^{(1)}_i} \sum_j (\gamma_{ij} e_j + \delta_{ij} c_j) \\
    & \xrightarrow{\text{Round 2: } SE_2, M} (-1)^{m^{(1)}_i + \sum_j (\gamma + \delta)_{ij}m_j^{(2)}} \sum_j \gamma_{ij} s_j \nonumber \\
    & \xrightarrow{\text{Round 3}} (-1)^{m^{(1)}_i + \sum_j (\gamma + \delta)_{ij}m_j^{(2)} + \sum_j \gamma_{ij} m_j^{(3)}} I. \nonumber
\end{align}
Hence, we have a detector, over three consecutive rounds, given by
\begin{equation}\label{eq: three round detector}
    m^{(1)}_i + \sum_j (\gamma + \delta)_{ij}m_j^{(2)} + \sum_j \gamma_{ij} m_j^{(3)} = 0.
\end{equation}
A similar calculation for detecting regions that begin at the start of the second round yields detectors:
\begin{equation}\label{eq: 2 round det}
    \sum_j (\alpha + \beta)_{ij}m_j^{(2)} + \sum_j \alpha_{ij} m_j^{(3)} = 0.
\end{equation}
Now, we want to understand when we can cancel the $m_i^{(3)}$ term in \cref{eq: three round detector} by taking linear combinations with other detectors. Doing so means we can attempt to find a basis of detectors that each span only two consecutive rounds. This is equivalent to multiplying stabiliser flows together. 

Suppose that there exists a binary matrix $\mu$ such that $\mu \alpha = \gamma$. Multiplying \cref{eq: 2 round det} by $\mu$, and adding the result to \cref{eq: three round detector} yields the detector
\begin{equation}\label{eq: simplified 2 round detector}
m_i^{(1)} + \sum_{j} (\delta + \mu \beta)_{ij} m_j^{(2)}=0    .
\end{equation}
Thus, if such a $\mu$ exists, then we can simplify our detector basis to contain just~\eqref{eq: 2 round det} and~\eqref{eq: simplified 2 round detector}.

More generally, we can partially reduce the number of detectors of the form \cref{eq: three round detector} by finding the matrix $\mu$ such that the number of shared rows of the matrices $\mu \alpha$ and $\gamma$ is maximised. The number of such detectors, $\Delta_1$, after simplification, is
\begin{equation}
    \Delta_1 = \text{rank} (\gamma) - \dim (\text{rowspace}(\alpha) \cap \text{rowspace}(\gamma)).
\end{equation}

\begin{figure}[h]
    \centering
    \def\svgwidth{0.8\linewidth}
    {\LARGE \begingroup%
  \makeatletter%
  \providecommand\color[2][]{%
    \errmessage{(Inkscape) Color is used for the text in Inkscape, but the package 'color.sty' is not loaded}%
    \renewcommand\color[2][]{}%
  }%
  \providecommand\transparent[1]{%
    \errmessage{(Inkscape) Transparency is used (non-zero) for the text in Inkscape, but the package 'transparent.sty' is not loaded}%
    \renewcommand\transparent[1]{}%
  }%
  \providecommand\rotatebox[2]{#2}%
  \newcommand*\fsize{\dimexpr\f@size pt\relax}%
  \newcommand*\lineheight[1]{\fontsize{\fsize}{#1\fsize}\selectfont}%
  \ifx\svgwidth\undefined%
    \setlength{\unitlength}{376.99200439bp}%
    \ifx\svgscale\undefined%
      \relax%
    \else%
      \setlength{\unitlength}{\unitlength * \real{\svgscale}}%
    \fi%
  \else%
    \setlength{\unitlength}{\svgwidth}%
  \fi%
  \global\let\svgwidth\undefined%
  \global\let\svgscale\undefined%
  \makeatother%
  \begin{picture}(1,1)%
    \lineheight{1}%
    \setlength\tabcolsep{0pt}%
    \put(0,0){\includegraphics[width=\unitlength,page=1]{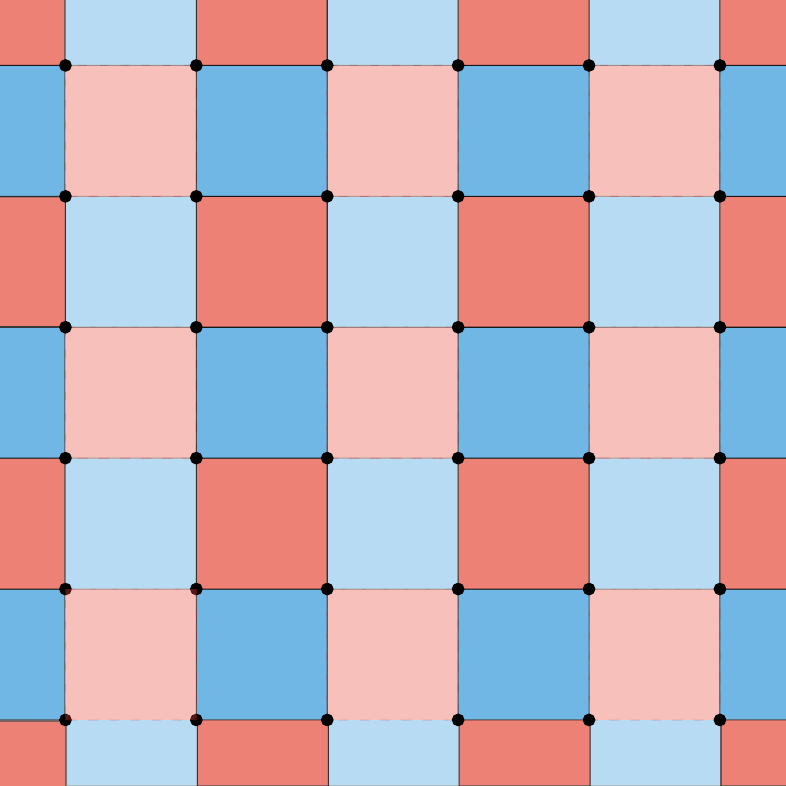}}%
    \put(0.42860326,0.15075121){\color[rgb]{0,0,0}\makebox(0,0)[lt]{\lineheight{1.25}\smash{\begin{tabular}[t]{l}$c_A$\end{tabular}}}}%
    \put(0.26193659,0.15075121){\color[rgb]{0,0,0}\makebox(0,0)[lt]{\lineheight{1.25}\smash{\begin{tabular}[t]{l}$e_B$\end{tabular}}}}%
    \put(0.59526992,0.15075121){\color[rgb]{0,0,0}\makebox(0,0)[lt]{\lineheight{1.25}\smash{\begin{tabular}[t]{l}$e_E$\end{tabular}}}}%
    \put(0.26193659,0.81741787){\color[rgb]{0,0,0}\makebox(0,0)[lt]{\lineheight{1.25}\smash{\begin{tabular}[t]{l}$e_C$\end{tabular}}}}%
    \put(0.59526992,0.81741787){\color[rgb]{0,0,0}\makebox(0,0)[lt]{\lineheight{1.25}\smash{\begin{tabular}[t]{l}$e_F$\end{tabular}}}}%
    \put(0.26193659,0.6507512){\color[rgb]{0,0,0}\makebox(0,0)[lt]{\lineheight{1.25}\smash{\begin{tabular}[t]{l}$e_D$\end{tabular}}}}%
  \end{picture}%
\endgroup%
}
    \caption{Mid-cycle code of the $d = 3$ unrotated toric code. Expanding-type and contracting-type stabilisers, shaded dark and light respectively, form alternating bands. Some stabilisers are labelled, with distinct letters corresponding to distinct stabilisers in the unrotated toric code.}
    \label{fig: 3 round detector example}
\end{figure}

\subsubsection{Example: the toric code addressable S gate}

To example this procedure, consider the $d = 3$ toric code addressable \textsc{S} gate, whose mid-cycle gate layers are exampled in \cref{fig: S gate optimised}. Labelling some of the stabilisers as in \cref{fig: 3 round detector example}, we see that the mid-cycle gate layers map mid-cycle stabilisers as follows:
\begin{align}
    c_A & \rightarrow c_A \cdot e_B \cdot e_C \label{eq: example 3 round flow}\\
    e_D & \rightarrow e_D \cdot e_E \cdot e_F
\end{align}
with all other labelled stabilisers being invariant.
Explicitly, these maps induce the following stabiliser flows across the round, where $s_i$ are stabilisers on the unrotated toric code, and $m_i$ denotes their measurements in this round:
\begin{align}
    s_A &\rightarrow (-1)^{m_A + m_B + m_C} s_B  s_C \\
    I & \rightarrow (-1)^{m_D + m_E + m_F} s_D s_E s_F.
\end{align}
The first of these flows requires a memory round either side of the logic round to begin and conclude the detecting region: this is a three-round detector. Here, we can see that multiplying the flow~\eqref{eq: example 3 round flow} by other flows, e.g., $e_B \rightarrow e_B$ and $e_C \rightarrow e_C$, will yield a mid-cycle flow
\begin{equation}
    c_A \cdot e_B \cdot e_C \rightarrow c_A,
\end{equation}
which corresponds to the following stabiliser flow over the round:
\begin{equation}
    s_A \rightarrow (-1)^{m_A} I.
\end{equation}
Clearly, a detecting region can terminate with this flow, and so we have indeed simplified our detector basis. This multiplication of flows is precisely what has happened to simplify detector~\eqref{eq: three round detector} to~\eqref{eq: simplified 2 round detector} above.

In general, for any transversal gate on a CSS code composed of layers of physical \textsc{CZ} and \textsc{S} gates, we can simplify all three-round detectors. This is because all X-type stabilisers are mapped to the product of themselves with Z-type stabilisers. Furthermore, all Z-type stabilisers are invariant. Thus, all Z-type stabilisers form detectors over two consecutive rounds. These can be used to cancel any three-round detectors resulting from X-type stabilisers. In the notation above, we have that $\alpha$ restricted to Z-type stabilisers is full rank so a $\mu$ exists such that $\mu \alpha = \gamma$.

Similar arguments can be used to justify that any three-round detectors that arise in the toric code logical \textsc{Cnot}, described in \cref{sec:CNOTGate}, can be simplified.

\subsection{Simplifying the detecting regions via scheduling}
In the previous subsection, we calculated detecting regions for logic applied in layers $R, SE_1, U, SE_2, M$. However, this is not the only way in which we can order our entangling layers $SE_1$ and $SE_2$; for instance, we could reverse their order~\cite{gidney2024alternating, shaw2026optimising} to implement $R, SE_2^\dagger, U, SE_1^\dagger, M$. This would exchange the role of expanding-type and contracting-type stabilisers in the mid-cycle code. Depending on the implementation of the unitary $U$, this exchange may reduce the number of three-round detectors over the logical implementation.

Reversing the schedule in the logic round is not the only trick. We consider several variants of this as listed below:
\begin{enumerate}
    \item $R, SE_1, U, SE_2, M$
    \item $R, SE_2^\dagger, U, SE_1^\dagger, M$
    \item $R, SE_1, U, SE_1^\dagger, M$
    \item $R, SE_2^\dagger, U, SE_2, M$.
\end{enumerate}
The only constraints on scheduling here are that stabilisers of the original code, and those of the mid-cycle code are preserved. The latter is required to ensure that $U$ remains a valid logical operation. Noting that flows over resets are the reverse of flows over measurements, ignoring measurement phases, we see that $R SE_2^\dagger$ fully maps the original stabiliser group to the mid-cycle group. Similarly, $SE_1^\dagger M$ fully maps the mid-cycle group to the original group. Following flows over the above circuit layers in this way, it can be seen that the original and mid-cycle stabiliser groups are preserved in each case.

For instance, in case 3 above, the circuit has the flows
\begin{align}
    s_i &\xrightarrow{R,SE_1} c_i \xrightarrow{U} \sum_{j}(\gamma_{ij} e_j + \delta_{ij}c_j) \\ &\xrightarrow{SE_1^\dagger, M}(-1)^{\sum_j (\gamma_{ij}+ \delta_{ij})m_j} \sum_j \delta_{ij}s_j ,\nonumber \\
    I &\xrightarrow{R,SE_1} e_i \xrightarrow{U} \sum_{j}(\alpha_{ij} e_j + \beta_{ij}c_j)\\
    &\xrightarrow{SE_1^\dagger, M}(-1)^{\sum_j (\alpha_{ij}+ \beta_{ij})m_j} \sum_j \beta_{ij}s_j \nonumber.
\end{align}
Over a three-round circuit, as in \cref{eq: flows over three rounds} but with just the logic round having an altered schedule, the above flows give rise to the detectors
\begin{align}
    m_i^{(1)} + \sum_j (\gamma + \delta)_{ij}m_j^{(2)} + \sum_j \delta_{ij} m_j^{(3)} &= 0 \\
    \sum_j (\alpha + \beta)_{ij}m_j^{(2)} + \sum_j \beta_{ij} m_j^{(3)} &= 0.
\end{align}
Using the same simplification tricks as in the previous section, we can reduce the number of three-round detectors to instead
\begin{equation}
    \Delta_3 = \text{rank} (\delta) - \dim (\text{rowspace}(\beta) \cap \text{rowspace}(\delta)).
\end{equation}
We can repeat this analysis for the other scheduling variants. For the schedule $R, SE_2^\dagger, U, SE_1^\dagger, M$, we get the number of three-round detectors to be
\begin{equation}
    \Delta_2 = \text{rank} (\beta) - \dim (\text{rowspace}(\delta) \cap \text{rowspace}(\beta)),
\end{equation}
and for the schedule $R, SE_2^\dagger, U, SE_2, M$ we have
\begin{equation}
    \Delta_4 = \text{rank} (\alpha) - \dim (\text{rowspace}(\gamma) \cap \text{rowspace}(\alpha)).
\end{equation}
Overall, we have four scheduling procedures, each of which can produce different numbers of three-round detectors: $\Delta_1, \Delta_2, \Delta_3, \Delta_4$. Each of these quantities can be computed efficiently from calculating how the unitary $U$ acts on stabiliser generators. Therefore, given a unitary to implement in a code's mid-cycle, we can design a circuit to minimise the number of three-round detectors.

Sometimes it is not possible to simplify any three-round detector. This is the case in the toric addressable Hadamard presented in \cref{sec:HGate} and exampled in \cref{fig: H gate}. There, the weight-two boundary stabilisers of the $d\times d$ planar code patch are mapped in a cycle of four, such that a contracting-type stabiliser is mapped to an expanding-type one and this cannot be cancelled via multiplication with other stabilisers. To obtain an implementation of this gate, with detecting regions over at most two rounds, would require a mid-cycle unitary with the same logical effect but a different action on the stabilisers.

\section{Teleportation protocols}\label{app:InjectionProtocols}
\Cref{fig:injection_flowchart} summarises the \textsc{T}-gate teleportation protocols of \crefrange{alg:ParRotToric}{alg:AddrUnrotToric} as a single decision flowchart; all of them finish with the \textsc{S} correction of \cref{alg:SCorrection}.

Throughout, the data block is a $d\times d$ unrotated toric code of distance $d$, encoding $\ket{\Psi}^{\otimes 2}$. We use \emph{layer} for half of a syndrome extraction cycle and \emph{round} for a full cycle. Two layers of syndrome extraction take the data block to mid-cycle, where, without its ancilla qubits, it is a $2d\times 2d$ rotated toric code; cylindrisation (\cref{sec:Cylinderise}) splits this into two $2d\times d$ rotated cylindrical codes, one for each logical qubit. A $2d\times d$ rotated cylindrical code encoding $\ket{T}$ can be obtained from a $d\times d$ RPC patch by initialising the cylinder's remaining data qubits, as in \cref{sec:MagicStateCultiv}.

\begin{algorithm}
\caption{\label{alg:SCorrection}\textsc{S} correction after \textsc{T}-gate teleportation on the unrotated toric code}
\begin{algorithmic}[1]
    \Statex \textbf{Input:} The data block, either whole or split into its two $2d\times d$ rotated cylindrical codes, and the decoded $Z$-basis outcomes of the teleportation, which indicate the logical qubits that require an \textsc{S} correction.
    \Statex \textbf{Output:} The corrected data block, as a $d\times d$ unrotated toric code.
    \If{no \textsc{S} correction is required (25\% of the cases in the parallel protocols)}
        \State Do nothing
    \ElsIf{\textsc{S} correction is required on both logical qubits (25\% of the cases in the parallel protocols)}
        \State Apply a corrective transversal \textsc{S} gate on the data block.
    \Else
        \Statex \textit{\textup{\textsc{S}} correction required on exactly one logical qubit (50\% of the cases in the parallel protocols, and all corrections in the addressable protocols)}
        \If{the data block is whole}
            \State Perform two layers of syndrome extraction on the data block to reach mid-cycle, the $2d\times 2d$ ancilla-free rotated toric code.
            \State Cylindrise the data block into two $2d\times d$ rotated cylindrical codes containing $\ket{\Psi}_1$ and $\ket{\Psi}_2$.
        \EndIf
        \State Apply a transversal corrective \textsc{S} gate to the indicated cylinder.
    \EndIf
    \If{the data block is split into cylinders}
        \State Torise the cylinders into the $2d\times 2d$ ancilla-free rotated toric code.
        \State Complete the syndrome extraction cycle (two layers), returning the data block to the $d\times d$ unrotated toric code.
    \EndIf
    \State \textbf{Finish}
\end{algorithmic}
\end{algorithm}

\begin{algorithm}
\caption{\label{alg:ParRotToric}Parallel \textsc{T}-gate teleportation on the unrotated toric code from rotated toric code \ensuremath{\ket{T}} states}
\begin{algorithmic}[1]
    \Statex \textbf{Input:} Two logical qubits encoded in a $d\times d$ unrotated toric code block $\ket{\Psi}^{\otimes 2}$, at end-cycle.
    \Statex \textbf{Input:} A $2d\times 2d$ rotated toric code block encoding $\ket{T}^{\otimes 2}$, at end-cycle (its own distance is $2d$; distance $d$ is sufficient).
    \Statex \textbf{Output:} Applies \textsc{T} to both logical qubits.
    \State Synchronise so that the data block reaches mid-cycle, the $2d\times 2d$ ancilla-free rotated toric code, when a round of the ancilla block completes.
    \State Apply a transversal \textsc{Cnot} from the data block to the ancilla block.
    \State Measure the ancilla block in the $Z$ basis.
    \State Complete the syndrome extraction cycle on the data block (two layers) and continue syndrome extraction while decoding the $Z$-basis outcomes.
    \State Apply the \textsc{S} correction of \cref{alg:SCorrection} to both logical qubits.
\end{algorithmic}
\end{algorithm}

\begin{algorithm}
\caption{\label{alg:ParSurface}Parallel \textsc{T}-gate teleportation on the unrotated toric code from surface code \ensuremath{\ket{T}} states}
\begin{algorithmic}[1]
    \Statex \textbf{Input:} Two logical qubits encoded in a $d\times d$ unrotated toric code block $\ket{\Psi}^{\otimes 2}$, at end-cycle.
    \Statex \textbf{Input:} Two RPC patches of size $d\times d$ encoding $\ket{T}^{\otimes 2}$.
    \Statex \textbf{Output:} Applies \textsc{T} to both logical qubits.
    \State Extend each $d\times d$ patch into a $2d\times d$ rotated cylindrical code by initialising the cylinder's remaining $d\times d$ data qubits in the basis of the logical operator to be extended around the periodic direction, as in \cref{sec:MagicStateCultiv}.
    \State Torise the two cylinders into a $2d\times 2d$ rotated toric code ancilla block.
    \State Follow \cref{alg:ParRotToric}.
\end{algorithmic}
\end{algorithm}

\begin{algorithm}
\caption{\label{alg:ParUnrotToric}Parallel \textsc{T}-gate teleportation on the unrotated toric code from unrotated toric code \ensuremath{\ket{T}} states}
\begin{algorithmic}[1]
    \Statex \textbf{Input:} Two logical qubits encoded in a $d\times d$ unrotated toric code block $\ket{\Psi}^{\otimes 2}$, at end-cycle.
    \Statex \textbf{Input:} A $d\times d$ unrotated toric code block encoding $\ket{T}^{\otimes 2}$, at end-cycle.
    \Statex \textbf{Output:} Applies \textsc{T} to both logical qubits.
    \State Synchronise so that the data block and the ancilla block complete a round at the same time.
    \State Apply a transversal \textsc{Cnot} from the data block to the ancilla block.
    \State Measure the ancilla block in the $Z$ basis.
    \State Continue syndrome extraction on the data block while decoding the $Z$-basis outcomes.
    \State Apply the \textsc{S} correction of \cref{alg:SCorrection} to both logical qubits.
\end{algorithmic}
\end{algorithm}

\begin{algorithm}
\caption{\label{alg:AddrSurfaceCyl}Addressable \textsc{T}-gate teleportation on the unrotated toric code from surface code \ensuremath{\ket{T}} state---higher overhead, lower noise}
\begin{algorithmic}[1]
    \Statex \textbf{Input:} Two logical qubits encoded in a $d\times d$ unrotated toric code block $\ket{\Psi}^{\otimes 2}$, at end-cycle.
    \Statex \textbf{Input:} One RPC patch of size $d\times d$ encoding $\ket{T}$.
    \Statex \textbf{Output:} Applies \textsc{T} to one of the logical qubits.
    \State Extend the $d\times d$ patch into a $2d\times d$ rotated cylindrical code ancilla block, as in \cref{alg:ParSurface}.
    \State Synchronise so that the data block reaches mid-cycle, the $2d\times 2d$ ancilla-free rotated toric code, when a round of the ancilla block completes.
    \State Cylindrise the data block into two $2d\times d$ rotated cylindrical codes containing $\ket{\Psi}_1$ and $\ket{\Psi}_2$.
    \State Apply a transversal \textsc{Cnot} from the indicated data cylinder to the ancilla block.
    \State Measure the ancilla block in the $Z$ basis and decode for corrections.
    \State Apply the \textsc{S} correction of \cref{alg:SCorrection} to the indicated logical qubit.
\end{algorithmic}
\end{algorithm}

\begin{algorithm}
\caption{\label{alg:AddrSurfaceStab}Addressable \textsc{T}-gate teleportation on the unrotated toric code from surface code \ensuremath{\ket{T}} state---lower overhead, noisier circuit}
\begin{algorithmic}[1]
    \Statex \textbf{Input:} Two logical qubits encoded in a $d\times d$ unrotated toric code block $\ket{\Psi}^{\otimes 2}$, at end-cycle.
    \Statex \textbf{Input:} One RPC patch of size $d\times d$ encoding $\ket{T}$, at end-cycle.
    \Statex \textbf{Output:} Applies \textsc{T} to one of the logical qubits.
    \State Synchronise so that the data block reaches mid-cycle, the $2d\times 2d$ ancilla-free rotated toric code, when a round of the ancilla patch completes.
    \State Cylindrise the data block into two $2d\times d$ rotated cylindrical codes containing $\ket{\Psi}_1$ and $\ket{\Psi}_2$.
    \State Split the indicated data cylinder into an RPC patch and a stability patch, each of size $d\times d$.
    \State Apply a transversal \textsc{Cnot} from the data surface code patch to the ancilla patch.
    \State Measure the ancilla patch in the $Z$ basis and decode for corrections.
    \State Re-merge the data surface code patch and the stability patch into the $2d\times d$ rotated cylindrical code.
    \State Apply the \textsc{S} correction of \cref{alg:SCorrection} to the indicated logical qubit.
\end{algorithmic}
\end{algorithm}

\begin{algorithm}
\caption{\label{alg:AddrRotToric}Addressable \textsc{T}-gate teleportation on the unrotated toric code from rotated toric code \ensuremath{\ket{T}} state}
\begin{algorithmic}[1]
    \Statex \textbf{Input:} Two logical qubits encoded in a $d\times d$ unrotated toric code block $\ket{\Psi}^{\otimes 2}$, at end-cycle.
    \Statex \textbf{Input:} A $2d\times 2d$ rotated toric code block encoding $\ket{T}^{\otimes 2}$, at end-cycle.
    \Statex \textbf{Output:} Applies \textsc{T} to one of the logical qubits.
    \State Synchronise so that the data block reaches mid-cycle, the $2d\times 2d$ ancilla-free rotated toric code, when a round of the ancilla block completes.
    \State Cylindrise the data block into two $2d\times d$ rotated cylindrical codes containing $\ket{\Psi}_1$ and $\ket{\Psi}_2$.
    \State Cylindrise the ancilla block into two $2d\times d$ rotated cylindrical codes containing $\ket{T}_1$ and $\ket{T}_2$.
    \State Apply a transversal \textsc{Cnot} from the indicated data cylinder to one of the ancilla cylinders.
    \State Measure that ancilla cylinder in the $Z$ basis and decode for corrections.
    \State Apply the \textsc{S} correction of \cref{alg:SCorrection} to the indicated logical qubit.
\end{algorithmic}
\end{algorithm}

\begin{algorithm}
\caption{\label{alg:AddrUnrotToric}Addressable \textsc{T}-gate teleportation on the unrotated toric code from unrotated toric code \ensuremath{\ket{T}} state}
\begin{algorithmic}[1]
    \Statex \textbf{Input:} Two logical qubits encoded in a $d\times d$ unrotated toric code block $\ket{\Psi}^{\otimes 2}$, at end-cycle.
    \Statex \textbf{Input:} A $d\times d$ unrotated toric code block encoding $\ket{T}^{\otimes 2}$, at end-cycle.
    \Statex \textbf{Output:} Applies \textsc{T} to one of the logical qubits.
    \State Perform two layers of syndrome extraction on both the data and ancilla blocks to reach mid-cycle, where both are $2d\times 2d$ ancilla-free rotated toric codes.
    \State Cylindrise the data block into two $2d\times d$ rotated cylindrical codes containing $\ket{\Psi}_1$ and $\ket{\Psi}_2$.
    \State Cylindrise the ancilla block into two $2d\times d$ rotated cylindrical codes containing $\ket{T}_1$ and $\ket{T}_2$.
    \State Apply a transversal \textsc{Cnot} from the indicated data cylinder to one of the ancilla cylinders.
    \State Measure that ancilla cylinder in the $Z$ basis and decode for corrections.
    \State Apply the \textsc{S} correction of \cref{alg:SCorrection} to the indicated logical qubit.
\end{algorithmic}
\end{algorithm}
\clearpage
\section{\label{app:cultivation_sim_details}Cultivation simulation details}
This appendix details the circuit construction and other relevant details used in the magic state cultivation simulations of \cref{sec:MagicStateCultiv} (\cref{fig:cultivation_results}).

\subsubsection{Noise model}
We used a uniform circuit-level depolarising noise model (SD6)~\cite{Gidney2021e}: every one- and two-qubit gate is followed by a one- or two-qubit depolarising channel of strength $p$, idling qubits undergo single-qubit depolarising noise of strength $p$ in every layer, and every reset and measurement is flipped with probability $p$.
We simulated $p \in \{5 \times 10^{-4}, 10^{-3}, 2 \times 10^{-3}\}$ for the $f = 3$ schemes, and $p = 10^{-3}$ for the $f = 5$ scheme.
The fold-transversal cultivation data of Ref.~\cite{Sahay2026b} that we compare against uses the same noise model.

\subsubsection{Circuits and experiment structure}
As is standard for simulating cultivation~\cite{gidney2024magicstatecultivationgrowing, Sahay2026b}, the non-Clifford check is replaced by its Clifford counterpart, so that the circuit cultivates the Y-basis eigenstate $\ket{i}$ rather than $\ket{T}$ and can be simulated with a stabiliser simulator~\cite{Gidney2021d}.
Each simulated shot proceeds as follows:
\begin{enumerate}
    \item Hook-inject~\cite{Gidney2023b} a Y-basis eigenstate into each of the two $d = 3$ RPC patches and cultivate them simultaneously, as described in \cref{sec:MagicStateCultiv}; for $f = 5$, grow both patches to $d = 5$ and cultivate again.
    \item Escape both patches into the final code: a $d_2 = 9$ ($f = 3$) or $d_2 = 11$ ($f = 5$) unrotated toric code, or a $10 \times 10$ rotated toric code.
    \item Measure the stabilisers of the final code for three noisy rounds.
    \item Perfectly measure the stabilisers of the final code and the logical $Y$ operator of each of its two logical qubits, using noiseless multi-Pauli product measurements.
\end{enumerate}
The shot is discarded if any detector before the escape stage fires.
In the rotated toric code scheme with a stability patch, the two $5 \times 5$ stability patches are measured for $2 d_{\textrm{UnRot}} = 10$ rounds in parallel with cultivation; their detectors are decoded rather than postselected, but their qubits are included in the spacetime volume.
The two logical $Y$ measurements give one observable per output state, and a shot is recorded as a logical error if the decoder predicts either observable incorrectly.

\subsubsection{Decoder}
All shots that pass postselection are decoded with PyMatching~\cite{Higgott2022d}, and the complementary gap is calculated.
Each curve in \cref{fig:cultivation_results} is obtained by sweeping the complementary-gap threshold, below which shots are discarded, over a single set of samples.

\subsubsection{Cost and statistics}
The expected spacetime volume of one attempt is computed from the circuit by summing the number of qubits in use in each layer, weighted by the probability of surviving postselection up to that layer.
Using $q_\ell$ for the number of qubits in use at layer $\ell$ and $S_\ell$ for the chance of surviving up to that layer, and 
following Ref.~\cite{Gidney2023c}, the expected volume of one attempt is
\begin{equation}
  \bar{V} = \sum_{\ell} q_\ell S_\ell = V_{\mathrm{pre}} + s V_{\mathrm{esc}}.
    \label{eq:volume_per_kept_1}
\end{equation}
Here $V_{\mathrm{pre}}$ is the expected volume spent before the escape stage, $V_{\mathrm{esc}}$ is the volume of the escape stage, and $s$ is the chance of surviving postselection up to the escape stage.
Of the attempts that reach the escape stage, a fraction $g$ pass the complementary-gap threshold, so a fraction $sg$ of all attempts are kept.
Dividing by this fraction, and by the number $k$ of output states each kept attempt yields ($k = 2$ for toric cultivation and $k = 1$ for fold-transversal cultivation), gives the expected volume per output state,
\begin{equation}
  V_{\mathrm{state}} = \frac{\bar{V}}{k s g} = \frac{V_{\mathrm{pre}}}{k s g} + \frac{V_{\mathrm{esc}}}{k g}.
  \label{eq:volume_per_state}
\end{equation}
The per-state logical error probability $r$ of toric cultivation is obtained from the per-shot logical error probability $e$ assuming independent errors, $e = 1 - (1 - r)^2$.
For a like-for-like comparison, we recompute the expected volume of the fold-transversal cultivation of Ref.~\cite{Sahay2026b} with the same method, from their published circuits and samples.
We sampled between $\num{7e7}$ and $\num{2.5e10}$ shots per curve.
Shaded regions contain the hypotheses whose likelihood is within a factor of 1000 of the best fit.

\section{Postselection cost of toric cultivation}
\label{app:postselection_cost_toric_msc}
\begin{table*}[t]
  \centering
  \begin{tabular}{l c c c c c}
    \toprule
    Scheme & Fault distance & $|\mathcal{P}|$  & $\Lambda$  & $s$ & $s_1^2$ \\
    \midrule
    Unrotated toric ($d_2 = 9$)                    & 3 & 36 (18)   & 0.57 (0.28) & 0.57  & 0.40  \\
    Rotated toric, no stability patch ($d_2 = 10$) & 3 & 40 (20)   & 0.65 (0.32) & 0.52  & 0.40  \\
    Rotated toric, stability patch ($d_2 = 10$)    & 3 & 40 (20)   & 0.64 (0.32) & 0.53  & 0.40  \\
    Fold-transversal ($d = 13$)~\cite{Sahay2026b} & 3 & 30        & 0.46        & 0.63  & 0.40  \\
    \midrule
    Unrotated toric ($d_2 = 11$)                   & 5 & 152 (76)  & 1.97 (0.99) & 0.14  & 0.089 \\
    Fold-transversal ($d = 13$)~\cite{Sahay2026b} & 5 & 78        & 1.21        & 0.30  & 0.089 \\
    \bottomrule
  \end{tabular}
  \caption{Postselection at $p = 10^{-3}$ with no gap threshold.
    $|\mathcal{P}|$ is the number of postselected    detectors, $\Lambda$ the discard weight of \cref{eq:survival_2} and $s$ the chance of reaching the escape stage; for our two-patch schemes the per-patch values are in brackets.
    $s_1^2$ is the square of the single-patch survival for the same number of cultivation rounds, i.e., the joint survival if each of our patches follows the fold-transversal method exactly, same number of rounds and same final distance.} \label{tab:discard_weight}
\end{table*}

As we are cultivating two magic states at the same time, an error in either triggers the discard of both states.
As the success of each patch is now jointly conditioned, the probability of success diminishes multiplicatively.
However, comparing with Ref.~\cite{Sahay2026b}, we do not observe such a large decrease in success probability, which can be explained when considering the toric code advantage in achieving the same LER at a lower distance (see also the discussion in \cref{app: Entropic arguments}).
Let $\mathcal{P}$ denote the set of postselected detectors and $\mathcal{E}$ denote the error mechanisms of the DEM, where the mechanism $e$ occurs with probability $p_e$, independently of the others.
An attempt survives to the escape stage only if no mechanism that flips a detector in $\mathcal{P}$ occurs.
Then the survival fraction $s$ is given by:
\begin{equation}
  s = \prod_{e \in \mathcal{E}_{\mathcal{P}}} (1 - p_e) = e^{-\Lambda},
  \label{eq:survival_1}
\end{equation}
\begin{equation}
  \Lambda = -\sum_{e \in \mathcal{E}_{\mathcal{P}}} \ln(1 - p_e),
  \label{eq:survival_2}
\end{equation}
where $\mathcal{E}_{\mathcal{P}} \subseteq \mathcal{E}$ are the mechanisms that flip at least one detector in $\mathcal{P}$, and $\Lambda$ is the discard weight.
Considering two independent cultivated patches, each attempt has its own discard weight $\Lambda_1$ and survives with $s_1 = e^{-\Lambda_1}$.
When two patches must be cultivated at the same time, the mechanisms of the two patches are summed into one discard weight,
\begin{equation}
  s_{\mathrm{J}} = e^{-\Lambda_{\mathrm{J}}},
  \label{eq:joint_survival_1}
\end{equation}
\begin{equation}
  \Lambda_{\mathrm{J}} = \Lambda_A + \Lambda_B,
  \label{eq:joint_survival_2}
\end{equation}
with a mechanism that flips detectors of both patches counted once.
If each of the input patches for toric cultivation were subject to the same number of postselection detectors as a single fold-transversal patch, $\Lambda_A = \Lambda_B = \Lambda_1$ and
$s_{\mathrm{J}} = s_1^2$.

However, as we escape directly into a toric code, the final distance is lower, so there are fewer postselected detectors than in the scheme of Ref.~\cite{Sahay2026b}; the growth from the cultivated patches to the escape stage also differs between the two schemes, which changes which detectors are postselected.
This is shown in \cref{tab:discard_weight}.
Considering the $f = 3$, unrotated toric cultivation at $p = 10^{-3}$, the joint attempts survive to the escape stage with probability $s_{\mathrm{J}} = 0.57$, against $s_1 = 0.63$ for a single
patch; for the equal fold-transversal method this would be $s_1^2 \approx 0.40$.

Additionally, the most important metric is not attempts per kept state but quantum volume.
When comparing quantum volume of both schemes, most attempts are thrown away early, when the patches are small, so the available reduction in the escape-stage distance has a larger effect on the overall volume.
With no gap threshold ($g = 1$), as in \cref{tab:discard_weight}, \cref{eq:volume_per_state} splits the volume of a kept state into the pre-escape and escape stage volumes:
\begin{equation}
  V_{\mathrm{kept}} = \frac{\bar{V}}{k s} = \frac{V_{\mathrm{pre}}}{k s} + \frac{V_{\mathrm{esc}}}{k},
  \label{eq:volume_per_kept_2}
\end{equation}
with $\bar{V}$, $V_{\mathrm{pre}}$, $V_{\mathrm{esc}}$ and $k$ as in \cref{eq:volume_per_kept_1,eq:volume_per_state}.
The discard rate then enters only through the first term: the escape stage costs the same per kept state whatever the survival rate, and only $V_{\mathrm{pre}}$, the small early part, is multiplied by $1/s$.
Discarding both patches together raises the volume spent before the escape stage from 182 to 274 qubit-rounds per kept state, which is small next to the escape stage itself.

\end{document}